\documentclass[a4paper,onecolumn,11pt,unpublished]{quantumarticle}
\pdfoutput=1
\usepackage[utf8]{inputenc}
\usepackage[english]{babel}
\usepackage[T1]{fontenc}
\usepackage{amsmath,amssymb}
\usepackage{graphicx}
\usepackage[numbers,sort&compress]{natbib}
\usepackage{booktabs}
\usepackage{multirow}
\usepackage{array}
\usepackage{amsthm}
\usepackage{etoolbox}
\newcounter{pstep}
\AtBeginEnvironment{proof}{\setcounter{pstep}{0}}
\newcommand{\pstep}[1]{\par\smallskip\noindent\stepcounter{pstep}\textbf{Step~\thepstep:}~\textit{#1.}\ }
\usepackage{algorithm}
\usepackage{algpseudocode}
\usepackage{xcolor}
\usepackage{tikz}
\usetikzlibrary{arrows.meta,calc,patterns,decorations.pathreplacing}
\usepackage{placeins}
\usepackage{float}
\usepackage{hyperref}
\newcommand{\fref}[1]{\ref*{#1}}
\usepackage[export]{adjustbox}
\newtheorem{theorem}{Theorem}
\newtheorem{proposition}{Proposition}
\newtheorem{lemma}{Lemma}
\newtheorem{corollary}{Corollary}

\theoremstyle{remark}

\newcolumntype{L}[1]{>{\raggedright\arraybackslash}p{#1}}
\newcommand{\kM}{\kappa_M}
\newcommand{\Ot}{\widetilde{O}}
\newcommand{\Pitop}{\Pi_{\mathrm{top}}}
\newcommand{\range}{\operatorname{range}}
\newcommand{\Rtop}{R_{\mathrm{top}}}

\makeatletter\let\QPSVT@printtitle\@printtitle\def\@printtitle{{\raggedright\QPSVT@printtitle\par}}\makeatother
\begin{document}

\title{QPSVT: Quantum Pairwise Singular Value Transformation}

\author{\texorpdfstring{Mejbah Ahammad\,\raisebox{-0.1ex}{\includegraphics[height=1.7ex]{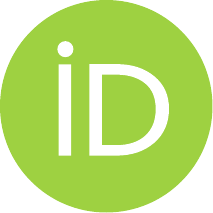}}}{Mejbah Ahammad}}
\email{ahammadmejbah@aiub.edu}
\orcid{0000-0002-8759-0589}
\affiliation{Department of Computer Science, American International University-Bangladesh, Dhaka-1229, Bangladesh}

\maketitle

\begin{abstract}
Many ways of comparing two quantum states $\rho$ and $\sigma$ depend only on the generalized eigenvalues of the pair: the max-relative entropy, the Hilbert projective metric and the maximal $f$-divergences, which include the geometric R\'enyi divergences. Existing quantum algorithms for these measures invert $\sigma$, so they need full-rank, well-conditioned states. We prove three main results. First, these measures reduce exactly to the generalized singular values of a pair of stacked factors of $\rho$ and $\sigma$. This gives estimators that invert neither state and allow a singular $\sigma$ and states with different supports; the geometric R\'enyi estimator uses $\widetilde O(\kappa_{\rm eff}(\Lambda+\Lambda')/\epsilon)$ queries, and with square-root factors or copies its cost does not depend on the dimension. Second, this cost is optimal in $\kappa_{\rm eff}$ and $\epsilon$ when the purifying register is small, and with copies $\Omega(1/(\lambda_+\epsilon^2))$ are necessary, where $\lambda_+$ is the smallest nonzero eigenvalue of $\rho+\sigma$: because the measures are discontinuous at singular pairs, some price for conditioning is unavoidable. Conversely, on $n$-qubit instances where our copy-based estimator needs $O(1)$ copies, any strategy that measures copies of the two states separately needs $\Omega(2^{n/2})$. Third, for any matrix pair $(A,B)$, with $B$ possibly singular or rectangular, applying a degree-$d$ polynomial to the generalized singular values costs $\widetilde\Theta(\kappa_Md)$ queries and estimating them to precision $\eta$ costs $\widetilde\Theta(\kappa_M/\eta)$, where $\kappa_M$ is the condition number of $M=[A;B]$. The upper bounds use a quantum pairwise singular value transformation (QPSVT): generalized singular values are cotangents of principal angles, so QSVT on a pair of projectors transforms them. A known polar-decomposition route reaches the same upper bound for matrix pairs; the lower bounds and all results for states are new. Exact simulations check every reduction and bound. In three diagnostic tasks on quantum data, QPSVT matched a dedicated baseline once and lost twice; we claim no practical quantum advantage.
\end{abstract}

\section{Introduction}\label{sec:intro}

Deciding how different two quantum states are is a basic task in quantum information. It underlies the verification of state preparation, the benchmarking of devices, hypothesis testing and the analysis of channels. The two standard measures, the Uhlmann fidelity and the trace distance, are well served by quantum algorithms that work with the circuits that prepare the states. For mixed states of rank $r$, the fidelity costs a number of queries polynomial in $r$~\cite{wang2023fidelity,gilyen2022fidelity}. When one state is pure, the query and sample complexities of both measures are known up to constants~\cite{wang2024pure,fang2025purefidelity,wang2026samplizer}.

Many questions need measures that see more of the pair. The max-relative entropy
\begin{equation}
D_{\max}(\rho\|\sigma)=\log\min\{\lambda:\rho\le\lambda\sigma\}
\end{equation}
is the basic quantity of one-shot quantum information theory and gives an entanglement monotone~\cite{datta2009maxrel}. The Hilbert projective metric measures distance in the cone of positive operators and controls how strongly channels contract~\cite{reeb2011hilbert}. The maximal $f$-divergences are the largest quantum extensions of the classical $f$-divergences that stay monotone under channels~\cite{matsumoto2018fdiv}. Among them, the geometric R\'enyi divergences give efficiently computable converse bounds on channel capacities~\cite{fang2021geometric}. All these measures depend on the states only through the generalized eigenvalues of the pair $(\rho,\sigma)$. When $\sigma$ is invertible, these are the eigenvalues of $\sigma^{-1/2}\rho\,\sigma^{-1/2}$.

Invertibility of $\sigma$ is where existing methods struggle. The quantum singular value transformation (QSVT)~\cite{gilyen2019qsvt,low2017uniform} applies a polynomial to the singular values of one block-encoded matrix. It unifies most quantum linear algebra~\cite{martyn2021grand,tang2023csguide}, and its generalized forms relax the constraints on the polynomial~\cite{sunderhauf2023gqsvt,liu2025gqsvt}. A function of two matrices, however, needs a product such as $\sigma^{-1/2}\rho\,\sigma^{-1/2}$, and therefore an inverse. Recent algorithms for matrix geometric means and geometric R\'enyi divergences~\cite{liu2025geomean}, and for maximal $f$-divergences and Kubo--Ando means~\cite{dinh2025maxfdiv}, take this route and assume that $\sigma$ is invertible; the first also assumes this for $\rho$. For $n$ qubits this forces condition numbers of at least $2^n$ and excludes the low-rank states that experiments usually prepare. Divergences built from $p$-power means avoid condition numbers for low-rank states~\cite{bao2026powermean}, but the maximal divergences are not of this kind.

The same difficulty appears for matrix pairs in general. The generalized singular value decomposition (GSVD) of a pair $(A,B)$~\cite{vanloan1976gsvd,paige1981towards} is the standard tool for regularized inverse problems~\cite{hansen1998rank}, discriminant analysis~\cite{howland2004lda}, comparative analysis of data sets~\cite{alter2003gsvd} and contrastive learning~\cite{abid2018contrastive}. In each setting the second matrix is often singular or rectangular. Quantum methods for matrix pairs estimate single generalized eigenvalues when $B$ is positive definite~\cite{low2026mqsp}, require $B$ to be invertible~\cite{shao2020gep,parker2020qpe}, or search for one eigenvalue at a cost that grows with the dimension~\cite{rajchel2026gep}. To our knowledge, no quantum algorithm transforms the whole generalized spectrum when $B$ may be singular.

\paragraph{Why avoid the inverse?} The measures are discontinuous at singular pairs. $D_{\max}(\rho\|\sigma)$ is infinite exactly when the support of $\rho$ is not inside that of $\sigma$, and it grows without bound as $\sigma$ approaches such a pair. To invert $\sigma$, an algorithm must first make it full rank, for example by mixing in the maximally mixed state. This changes the quantity being estimated, and for $n$ qubits it costs a factor exponential in $n$. So two questions arise: how to avoid the inverse, and what price for conditioning remains unavoidable once the inverse is gone.

\paragraph{Our approach.} We transform the generalized singular values directly, without inverting either matrix. The idea is geometric. The generalized singular values $\mu_i$ of $(A,B)$ are the cotangents of the principal angles between the range of the stacked matrix $M=[A;B]$ and the coordinate subspace that carries $A$. QSVT applies to any pair of projectors, so it applies to this one, at a cost set by the conditioning of $M$, which stays finite when $B$ is singular. We call the method the \emph{quantum pairwise singular value transformation} (QPSVT). Each component is known: the CS decomposition, threshold projectors and the quantum polar decomposition~\cite{lloyd2020polar,quek2022polar}. What is new is a tight analysis of how they combine, and what follows for quantum states. For states, we stack the one-query factors of the two purified density operators~\cite{gilyen2020distributional,wang2024renyi}. Figure~\ref{fig:roadmap} in Section~\ref{sec:methods} maps the method and the results.

\paragraph{Main results.} We ask whether measures that depend on the generalized spectrum of two states can be estimated without inverting either state, and what any such estimator must pay. The paper rests on three results. The algorithm behind them is assembled from known parts; what is new is what we prove about it.
\begin{enumerate}
\item \textbf{Inverse-free reductions and estimators for singular states} (Lemma~\ref{lem:reduce}; Theorems~\ref{thm:states}, \ref{thm:dimfree} and~\ref{thm:copies}(i)). The max-relative entropy, the Hilbert metric and every maximal $f$-divergence are exact functions of the generalized spectrum of the stacked factors of $\rho$ and $\sigma$, singular pairs included. For the geometric R\'enyi quasi-entropies this gives $\widetilde O(\kappa_{\rm eff}(\Lambda+\Lambda')/\epsilon)$ queries, where $\kappa_{\rm eff}$ depends only on the joint support of $\rho$ and $\sigma$. Square-root factors remove the dependence on the purifying register, so for rank-$r$ states on $n$ qubits the cost is polynomial in $r$ and independent of $n$. With copies instead of circuits, the samplizer~\cite{wang2024samplizer} gives an estimator whose number of copies is independent of the dimension. \emph{Why it matters:} earlier estimators need $\sigma$, and in Ref.~\cite{liu2025geomean} also $\rho$, to be invertible, which for $n$ qubits forces condition numbers of at least $2^n$. Ours apply to the low-rank and nearly pure states that experiments prepare, and they detect $D_{\max}=\infty$ directly.
\item \textbf{Matching lower bounds for states} (Theorems~\ref{thm:tight} and~\ref{thm:copies}(ii)--(iv); Propositions~\ref{prop:access} and~\ref{prop:bqp}). The estimator is optimal in $\kappa_{\rm eff}$ and $\epsilon$ when the purifying register is small, and a polynomial dependence on $\Lambda$ is necessary. With copies, $\Omega(1/(\lambda_+\epsilon^2))$ are necessary; to our knowledge, earlier copy lower bounds held only at constant conditioning~\cite{liu2025geomean}. For $D_{\max}$, block encodings of the states cost quadratically more in $1/\lambda_+$ than purifications, and all these problems are $\mathsf{BQP}$-complete already for one-qubit states. \emph{Why it matters:} the bounds show that the price for conditioning is a property of the problem, not of the method. The maximal divergences are discontinuous at singular pairs, unlike the power-mean divergences of Ref.~\cite{bao2026powermean}, which avoid condition numbers.
\item \textbf{The complexity of transforming a matrix pair} (Theorems~\ref{thm:main}, \ref{thm:robust} and~\ref{thm:gsve}; Propositions~\ref{prop:lower} and~\ref{prop:gsvelower}). For any pair $(A,B)$, with $B$ singular or rectangular, a degree-$d$ polynomial of the generalized singular values costs $\widetilde\Theta(\kappa_Md)$ queries, and estimating them to precision $\eta$ costs $\widetilde\Theta(\kappa_M/\eta)$. With $\eta$-inexact block encodings the output degrades by at most $O(d\kappa_M\eta)$, and this is tight. \emph{Why it matters:} the upper bounds also follow from the polar factor of $M$~\cite{quek2022polar,gilyen2019qsvt}. The matching lower bounds are new: no algorithm with the same access does better for any $B$, and the inversion route, at $\widetilde O(\kappa_M^2d)$, is suboptimal.
\end{enumerate}

\paragraph{Further results.} Discriminant analysis with fewer samples than features, where earlier quantum algorithms with cost bounds must invert a singular scatter matrix~\cite{cong2016lda,yu2023lda}, becomes a degree-two pair transformation (Theorem~\ref{thm:lda}). Exact simulations confirm every reduction and bound. On quantum data, our copy-based estimator needs a number of copies independent of the dimension, while any strategy that measures copies of the two states separately needs exponentially many (Proposition~\ref{prop:sep}). A swap test is equally good on these instances, so the advantage belongs to coherent quantum processing, not to QPSVT over other quantum methods. Three diagnostic tasks on quantum data test when the generalized spectrum is worth its cost. They are compared with baselines at equal query cost, and they include a pre-registered phase-recognition study on cluster-Ising ground states~\cite{cong2019qcnn}. QPSVT matched a dedicated baseline once and lost twice, as the lower bounds predict when the pair is badly conditioned (Section~\ref{sec:results}). Section~\ref{sec:resources} estimates fault-tolerant resources beyond query counts.

Table~\ref{tab:novelty} separates the known components from the new results. The name QPSVT labels a construction; the case for this paper rests on the theorems in the table.

\begin{table}[!htbp]
\centering
\small
\caption{Known components and new results.}\label{tab:novelty}
\begin{tabular}{p{0.58\textwidth}p{0.36\textwidth}}
\toprule
Component or result & Status \\
\midrule
CS decomposition; generalized singular values as principal angles & known~\cite{vanloan1976gsvd,paige1981towards} \\
QSVT for a pair of projectors; Jordan's lemma & known~\cite{gilyen2019qsvt} \\
Threshold reflection; polar factor by QSVT & known~\cite{gilyen2019qsvt,quek2022polar} \\
$O(\kappa_Md\log(d/\epsilon))$ pair transformation & also reached by the polar route; explicit error analysis new (Theorem~\ref{thm:main}) \\
$\Omega(\kappa_Md)$ and $\widetilde\Theta(\kappa_M/\eta)$ lower bounds & new (Propositions~\ref{prop:lower}, \ref{prop:gsvelower}) \\
Tight $O(d\kappa_M\eta)$ robustness to inexact block encodings & new (Theorem~\ref{thm:robust}) \\
Exact reductions of $D_{\max}$, the Hilbert metric and maximal $f$-divergences, with singular $\sigma$ & new (Lemma~\ref{lem:reduce}) \\
Estimators for singular and low-rank states; purification-independent estimator & new (Theorems~\ref{thm:states}, \ref{thm:dimfree}) \\
Lower bounds in $\kappa_{\rm eff}$, $\Lambda$ and copies; access-model separation; $\mathsf{BQP}$-completeness & new (Theorems~\ref{thm:tight}, \ref{thm:copies}; Propositions~\ref{prop:bqp}, \ref{prop:access}) \\
Undersampled LDA as a degree-two pair transformation & new (Theorem~\ref{thm:lda}) \\
\bottomrule
\end{tabular}
\end{table}

\paragraph{Scope.} We do not claim a practical quantum advantage. Our bounds count queries to state-preparation circuits. For full-rank $n$-qubit states the effective condition number is still at least $2^n$, as for every known method, so the gain is for low-rank and nearly pure states. Normalized traces are the defining task of the one-clean-qubit model DQC1~\cite{knill1998dqc1,edenhofer2025spectral}, and quantum-inspired classical algorithms match many speedups for low-rank data given classically~\cite{tang2019quantum,chia2020sampling}. Any advantage therefore rests on inputs given as quantum state preparations.

\paragraph{Outline.} Section~2 reviews related work, and Section~3 fixes notation and the access model. Section~4 develops the method, its optimality and its use for quantum states. Section~5 reports numerical checks, a comparison with earlier algorithms in the same access model, and diagnostic tasks on quantum data. Section~6 discusses limitations, resource estimates beyond query counts, and open problems. Appendix~\ref{app:proofs} gives every proof in full, Appendix~\ref{app:lda} the application to discriminant analysis, and Appendix~\ref{app:repro} the code and how to reproduce every table and figure. Our implementation is the open-source Python package \texttt{qpsvt}~\cite{qpsvt2026software}, installable with \texttt{pip install qpsvt}; together with the research scripts archived on Zenodo~\cite{qpsvt2026zenodo}, it regenerates every table and figure from fixed seeds.

\section{Related work}\label{sec:related}

Our work joins two lines of research: quantum algorithms that transform matrices through their singular values, and quantum estimators of distances between states. Tables~\ref{tab:rw-matrix} and~\ref{tab:rw-states} compare the closest works.

\subsection{Singular value transformations}

Quantum signal processing (QSP) interleaves single-qubit rotations with a signal operator to implement polynomial transformations, and it gave optimal Hamiltonian simulation~\cite{low2017qsp}. Qubitization lifted the idea to any block-encoded operator~\cite{low2019qubitization}, and uniform spectral amplification extended it to operators of small norm~\cite{low2017uniform}. The quantum singular value transformation (QSVT)~\cite{gilyen2019qsvt} completed this line. It applies any bounded real polynomial of definite parity to the singular values of a block-encoded matrix, at one query per degree. Amplitude amplification, Hamiltonian simulation and linear-system solvers are special cases~\cite{martyn2021grand}; Tang and Tian give a self-contained account~\cite{tang2023csguide}.

Generalized QSVT allows complex polynomials without definite parity, possibly at a reduced normalization~\cite{sunderhauf2023gqsvt}, and a related construction applies them to least-squares problems~\cite{liu2025gqsvt}. All these methods transform \emph{one} matrix. Behind QSVT lies Jordan's lemma: two projectors split the space into invariant subspaces of dimension at most two. So the method applies to any pair of projectors. The original paper states this generality~\cite{gilyen2019qsvt}, but to our knowledge it has not been used for a pair of matrices.

\subsection{Quantum algorithms for matrix pairs}

Quantum algorithms usually reach functions of two matrices by inverting one of them. Linear-system algorithms~\cite{harrow2009hhl,childs2017linear,gilyen2019qsvt} apply $B^{-1}$ at a cost set by the condition number of $B$, and fail when $B$ is singular. Shao and Liu solve generalized eigenvalue problems through differential equations; they need $B$ invertible and $B^{-1}A$ diagonalizable with a real spectrum~\cite{shao2020gep}. They also prove that singular generalized eigenvalue problems need $\Omega(\sqrt n)$ queries with entry access; their hard instances have a common kernel $\ker A\cap\ker B$, which carries no generalized singular value (Section~\ref{sec:methods}), so the bound does not apply to our results. Phase estimation on $B^{-1/2}AB^{-1/2}$ needs $B$ positive definite, and its cost grows with the conditioning of $B$~\cite{parker2020qpe,shao2020gep}. Rajchel-Mieldzio\'c \emph{et al.} avoid inverting $B$ by scanning candidate values $\alpha$ for near-zero singular values of $A-\alpha B$; this allows singular and rectangular pencils, but returns one eigenvalue per run at a cost that grows as $\sqrt N$ in the dimension~\cite{rajchel2026gep}. Variational methods find one generalized eigenvalue on shallow circuits, without complexity guarantees~\cite{liang2022gep,sato2023vqgep}. Low's multivariate QSP handles functions of several non-commuting matrices and estimates single generalized eigenvalues when $B$ is positive definite~\cite{low2026mqsp}. Quantum algorithms for linear discriminant analysis~\cite{cong2016lda,yu2023lda} cut off the small eigenvalues of the within-class scatter or regularize the data so that it can be inverted.

The polar decomposition is a second tool. Lloyd \emph{et al.} gave a quantum algorithm for the isometric factor of a matrix~\cite{lloyd2020polar}, and Quek and Rebentrost implemented it with QSVT through the singular value sign function~\cite{quek2022polar}. The upper block of the polar factor of $M=[A;B]$ has the cosines of the generalized singular values as its singular values. This gives a second, equivalent route to our algorithm. Neither work considers matrix pairs, and none of the methods above transforms the whole generalized spectrum when $B$ is singular (Table~\ref{tab:rw-matrix}).

\begin{table}[!htbp]
\caption{Quantum algorithms that transform matrices or matrix pairs. ``Spectrum'' states whether all singular values or eigenvalues are transformed at once; GEP: generalized eigenvalue problem; $\kM=\kappa([A;B])$.}
\label{tab:rw-matrix}
\centering\small
\setlength{\tabcolsep}{2.5pt}
\begin{tabular}{@{}L{0.17\textwidth}L{0.25\textwidth}L{0.22\textwidth}L{0.12\textwidth}L{0.17\textwidth}@{}}
\toprule
Method & Object transformed & Requirement on $B$ & Spectrum & Cost parameter\\
\midrule
QSVT~\cite{gilyen2019qsvt} & singular values of one matrix & --- & all & degree $d$ (optimal)\\
Generalized QSVT~\cite{sunderhauf2023gqsvt,liu2025gqsvt} & complex or indefinite-parity polynomials of one matrix & --- & all & degree $d$, possibly downscaled\\
Linear systems~\cite{harrow2009hhl,childs2017linear} & $B^{-1}$ applied to a vector & $B$ invertible & --- & condition number of $B$\\
Multivariate QSP~\cite{low2026mqsp} & functions of several non-commuting matrices; GEP & $B\succeq\beta I$ (GEP) & one eigenvalue (GEP) & $1/\beta$\\
GEP via ODEs~\cite{shao2020gep} & eigenvalues of $B^{-1}A$ & $B$ invertible, $B^{-1}A$ diagonalizable with real spectrum & eigenvalues & conditioning of $B$\\
Eigenvalue scan~\cite{rajchel2026gep} & eigenvalues of the pencil $A-\alpha B$ & --- & one per run & $\sqrt N$ in the dimension\\
Polar decomposition~\cite{lloyd2020polar,quek2022polar} & isometric factor of one matrix & --- & all & conditioning of the matrix\\
Quantum LDA~\cite{cong2016lda,yu2023lda} & directions of $S_w^{-1}S_b$ & $S_w$ inverted after a cut-off or regularization & leading eigenvectors & $\kappa_{\rm eff}^{3.5}/\epsilon^3$ (Ref.~\cite{cong2016lda})\\
\textbf{QPSVT (this work)} & generalized singular values of $(A,B)$ & \textbf{any} $B$: singular or rectangular & all & $\Theta(\kM d)$ up to logarithms\\
\bottomrule
\end{tabular}
\end{table}

\subsection{The generalized singular value decomposition}

Van Loan introduced the GSVD~\cite{vanloan1976gsvd}, and Paige and Saunders gave its general form, which needs neither matrix to be square or invertible~\cite{paige1981towards}. Their construction rests on the CS decomposition, which is also the basis of our principal-angle picture. The GSVD is the standard tool for Tikhonov regularization and truncated solutions of ill-posed problems~\cite{hansen1998rank}. It underlies discriminant analysis with fewer samples than features, where the within-class scatter is singular~\cite{howland2004lda}. It compares genome-scale data sets~\cite{alter2003gsvd}, and the related contrastive principal component analysis finds directions enriched in one data set relative to another~\cite{abid2018contrastive}. In all these uses the second matrix is often singular, and the GSVD is preferred because it does not invert it.

\subsection{Estimating distances between quantum states}

In the purified query model, fidelity and trace distance are well understood (Table~\ref{tab:rw-states}). Wang \emph{et al.} gave the first fidelity algorithm for mixed states with a cost polynomial in the rank~\cite{wang2023fidelity}. Gily\'en and Poremba improved the dependence on rank and precision and needed only one state to be approximately low rank~\cite{gilyen2022fidelity}. For pure states, Wang obtained optimal $\Theta(1/\epsilon)$ algorithms for both measures~\cite{wang2024pure}, and Fang and Wang extended the fidelity bound to one pure state~\cite{fang2025purefidelity}. Wang and Zhang settled the pure-state sample complexity at $\Theta(1/\epsilon^2)$ with a samplizer that turns query algorithms into sample algorithms~\cite{wang2026samplizer}. Our access model, a unitary that prepares a purification, comes from quantum distribution testing~\cite{gilyen2020distributional}. There, and in work on R\'enyi entropy estimation~\cite{wang2024renyi}, one query to the purification block-encodes a square-root factor of the state; we stack two such factors into a pair.

\begin{table}[!htbp]
\caption{Quantum estimators of distances and divergences between quantum states. Costs are queries to the state-preparation unitaries or purifications unless samples are stated; $N$: dimension; $r$: rank; $\epsilon$: additive error; $\kappa_\rho,\kappa_\sigma$: inverse smallest eigenvalues.}
\label{tab:rw-states}
\centering\small
\setlength{\tabcolsep}{2.5pt}
\begin{tabular}{@{}L{0.14\textwidth}L{0.19\textwidth}L{0.18\textwidth}L{0.24\textwidth}L{0.18\textwidth}@{}}
\toprule
Work & Quantity & Assumption on the states & Cost & Lower bound\\
\midrule
Wang \emph{et al.}~\cite{wang2023fidelity} & Uhlmann fidelity & lower rank $r$ & $\mathrm{poly}(\log N,r,1/\epsilon)$ time & ---\\
Gily\'en, Poremba~\cite{gilyen2022fidelity} & Uhlmann fidelity & one state approximately low rank & $\mathrm{poly}(r,1/\epsilon)$ & ---\\
Wang~\cite{wang2024pure} & trace distance, fidelity & both pure & $\Theta(1/\epsilon)$ & matching\\
Fang and Wang~\cite{fang2025purefidelity} & fidelity & one state pure & $\Theta(1/\epsilon)$ & matching\\
Wang, Zhang~\cite{wang2026samplizer} & trace distance, fidelity & both pure & $\Theta(1/\epsilon^2)$ samples & matching\\
Bao \emph{et al.}~\cite{bao2026powermean} & power-mean divergences & ranks $\le r$ & $\mathrm{poly}(r,1/\epsilon)$, no condition number & ---\\
Liu \emph{et al.}~\cite{liu2025geomean} & geometric R\'enyi divergences, matrix geometric means & $\rho\succeq I/\kappa_\rho$, $\sigma\succeq I/\kappa_\sigma$ (full rank) & polynomial in $\kappa_\rho,\kappa_\sigma$ and $1/\epsilon$ & ---\\
Dinh, Nghiem~\cite{dinh2025maxfdiv} & maximal $f$-divergences, Kubo--Ando means & $\sigma$ invertible & polynomial in condition numbers & ---\\
Liu \emph{et al.}, copies~\cite{liu2025geomean} & geometric R\'enyi & full rank & $\mathrm{poly}(\kappa_\rho,\kappa_\sigma)\widetilde O(1/\epsilon^3)$ copies & $\Omega(1/\epsilon^2)$ copies at $\kappa=O(1)$\\
\textbf{This work, copies} & geometric R\'enyi, $D_{\max}$ & none & $\Ot\big((\Lambda+\Lambda')^2/(\lambda_*^2\lambda_+\epsilon^3)\big)$ copies & $\Omega((1-\alpha)^2/(\lambda_+\epsilon^2))$; $\Omega(1/(\lambda_+\delta^2))$ for $D_{\max}$\\
\textbf{This work} & $D_{\max}$, Hilbert metric, maximal $f$-divergences, geometric R\'enyi & \textbf{none}: singular $\sigma$, different supports & $\Ot(\kappa_{\rm eff}(\Lambda+\Lambda')/\epsilon)$ & $\Omega((1-\alpha)\kappa_{\rm eff}/\epsilon)$; $\Omega(\kappa_{\rm eff}/\delta)$ for $D_{\max}$\\
\bottomrule
\end{tabular}
\end{table}

\subsection{Divergences defined by matrix means}

Kubo and Ando characterized the means of positive operators axiomatically~\cite{kubo1980means}; the geometric mean is the main example. The max-relative entropy~\cite{datta2009maxrel} and the Hilbert metric~\cite{reeb2011hilbert} are set by the extreme generalized eigenvalues of the pair. Matsumoto defined the maximal $f$-divergence as the smallest classical $f$-divergence over classical pairs that map onto the given states~\cite{matsumoto2018fdiv}; it is the largest monotone quantum $f$-divergence. Hiai and Mosonyi showed that the standard and maximal versions differ for non-commuting states unless $f$ is a polynomial~\cite{hiai2017fdiv}. The geometric R\'enyi divergences are the maximal $f$-divergences of power functions, and Fang and Fawzi used them for efficiently computable converse bounds on channel capacities~\cite{fang2021geometric}.

Liu \emph{et al.} gave quantum algorithms for matrix geometric means and applied them to geometric R\'enyi divergences~\cite{liu2025geomean}; both states must be full rank. Dinh and Nghiem treated maximal $f$-divergences and Kubo--Ando means with $\sigma$ invertible~\cite{dinh2025maxfdiv}. For $n$ qubits both assumptions force condition numbers of at least $2^n$. Bao \emph{et al.} estimated $p$-power-mean divergences of low-rank states with no condition number~\cite{bao2026powermean}, and Lu and Fang estimate the Umegaki relative entropy and the Petz R\'enyi divergences~\cite{lu2026relent}; neither family is maximal. Our lower bounds explain the contrast: power means are continuous at singular pairs, maximal divergences are not, so conditioning must enter any estimator of the latter. To our knowledge, ours is the first estimator of maximal divergences that allows singular $\sigma$, and the first with a matching lower bound.

\subsection{Complexity and classical simulation}

Two results limit any algorithm here. Normalized traces define the one-clean-qubit model DQC1~\cite{knill1998dqc1}, and normalized traces of powers and inverses of log-local Hamiltonians are DQC1-complete~\cite{edenhofer2025spectral}. This is why costs for full-rank states, ours included, grow exponentially with the number of qubits. In the other direction, quantum-inspired classical algorithms with sampling access to low-rank matrices~\cite{tang2019quantum,chia2020sampling} match many quantum speedups. Any advantage for classical data must therefore be argued carefully; in our setting the inputs are quantum state preparations, to which these methods do not apply.

\section{Problem setting}\label{sec:setting}

\paragraph{Matrix pairs.} Let $A\in\mathbb{C}^{m\times n}$ and $B\in\mathbb{C}^{p\times n}$ have the same number of columns, and stack them into $M=[A;B]$. When $M$ has full column rank, its isometric factor $Q=M(M^*M)^{-1/2}$ splits into an upper block $Q_1$ and a lower block $Q_2$, and the CS decomposition writes them with common right singular vectors,
\begin{equation}\label{eq:cs}
Q_1=UCW^*,\qquad Q_2=VSW^*,\qquad C^2+S^2=I .
\end{equation}
The generalized singular values of the pair are $\mu_i=c_i/s_i$~\cite{vanloan1976gsvd,paige1981towards}; equivalently, the $\mu_i^2$ solve $A^*Ax=\mu^2B^*Bx$. A large $\mu_i$ marks a direction in which $A$ dominates $B$, and $\mu_i=\infty$ a direction that $B$ does not see at all. Because $c=\mu/\sqrt{1+\mu^2}$ is increasing, we work with the cosines $c_i$ throughout. If $M$ is rank-deficient, the pseudo-inverse replaces the inverse and everything below holds on the row space of $M$.

\paragraph{Access model.} We are given block encodings of $A$ and $B$ with $\|A\|,\|B\|\le1$~\cite{gilyen2019qsvt}, together with their inverses and controlled versions; one query to each gives a block encoding of $M=[A;B]/\sqrt2$. A quantum state $\rho$ on $\mathbb{C}^d$ is given by \emph{purified access}: a unitary $U_\rho$ on $\mathbb{C}^d\otimes\mathbb{C}^{d_E}$ that prepares a purification of $\rho$, with its inverse and controlled version~\cite{gilyen2020distributional,wang2023fidelity}. We measure cost by the number of queries to these unitaries. For matrices given as classical data, Lemma~\ref{lem:data} gives these block encodings at polylogarithmic cost per query, with $\kM$ at most $\sqrt2\,\|M\|_F/\sigma^+_{\min}(M)$.

\paragraph{Quantities on pairs of states.} Throughout, $\log$ is the natural logarithm. The max-relative entropy is $D_{\max}(\rho\|\sigma)=\log\min\{\lambda:\rho\le\lambda\sigma\}$~\cite{datta2009maxrel}, and the Hilbert projective metric is $D_{\max}(\rho\|\sigma)+D_{\max}(\sigma\|\rho)$~\cite{reeb2011hilbert}, which is finite only when $\rho$ and $\sigma$ have the same support. For a function $g$, the maximal $f$-divergence is~\cite{matsumoto2018fdiv,hiai2017fdiv}
\begin{equation}\label{eq:maxf}
\widehat D_g(\rho\|\sigma)=\mathrm{Tr}\big[\sigma^{1/2}g(\sigma^{-1/2}\rho\,\sigma^{-1/2})\sigma^{1/2}\big],
\end{equation}
extended by continuity to singular $\sigma$. For $g(t)=t^\alpha$ with $0<\alpha<1$ it is the geometric R\'enyi quasi-entropy $Q_\alpha(\rho\|\sigma)$, from which the geometric R\'enyi divergence is $\frac{1}{\alpha-1}\log Q_\alpha$~\cite{fang2021geometric}.

\paragraph{Parameters.} For matrices, the cost depends on the effective condition number $\kM=\sigma_{\max}(M)/\sigma^{+}_{\min}(M)$, where $\sigma^+_{\min}$ is the smallest nonzero singular value. It is finite whenever $M\ne0$, even if $B$ is singular. Because the algorithms block-encode $M/\sqrt2$, they use $\kM$ for $1/\sigma^+_{\min}(M/\sqrt2)$; this equals $\sigma_{\max}/\sigma^+_{\min}$ when $\|M\|=\sqrt2$ and bounds it otherwise. For states we use
\begin{equation}\label{eq:keff}
\kappa_{\rm eff}=\sqrt{2d_E/\lambda^+_{\min}(\rho+\sigma)},
\end{equation}
which depends only on the joint support of $\rho$ and $\sigma$. Table~\ref{tab:notation} lists all parameters.

\begin{table}[!htbp]
\caption{Notation. The last column gives where each symbol is defined.}
\label{tab:notation}
\centering\small
\setlength{\tabcolsep}{4pt}
\begin{tabular}{@{}L{0.17\textwidth}L{0.62\textwidth}L{0.12\textwidth}@{}}
\toprule
Symbol & Meaning & Defined\\
\midrule
$M=[A;B]$ & stacked matrix; $Q$ its isometric factor with blocks $Q_1=UCW^*$, $Q_2=VSW^*$ & Eq.~\eqref{eq:cs}\\
$\mu_i$, $c_i$, $s_i$, $\theta_i$ & generalized singular values $\mu_i=c_i/s_i=\cot\theta_i$; cosines, sines, principal angles & Sec.~\ref{sec:angles}\\
$\kM$ & effective condition number of $M$ & this section\\
$d$, $D$ & degree of the transformation; degree of the reflection about $\mathrm{range}(M)$ & Sec.~\ref{sec:reflection}\\
$\epsilon$, $\delta$, $\eta$, $\gamma$ & additive error; error of $D_{\max}$ or of one reflection; angle precision; failure probability & where used\\
$d_E$ & dimension of the purifying register & Sec.~\ref{sec:setting}\\
$\lambda_+$, $\lambda_*$ & smallest nonzero eigenvalue of $\rho+\sigma$; of $\rho$ and of $\sigma$ & Sec.~\ref{sec:dimfree}\\
$\kappa_{\rm eff}$ & effective condition number for states, $\sqrt{2d_E/\lambda_+}$ & Eq.~\eqref{eq:keff}\\
$\Lambda$, $\Lambda'$ & bounds $\ge1$ on the finite $\mu_i$ and on $1/\mu_i$ for the nonzero $\mu_i$ & this section\\
$Q_\alpha$, $\widehat D_g$ & geometric R\'enyi quasi-entropy; maximal $f$-divergence & Eq.~\eqref{eq:maxf}\\
\bottomrule
\end{tabular}
\end{table}

\paragraph{Goals.} We want (1) a block encoding of $Uf(C)W^*$ for odd $f$, or $Wf(C)W^*$ for even $f$, for a bounded polynomial $f$ of degree $d$; and (2) estimates of $D_{\max}$, the Hilbert metric and $\widehat D_g$ from purified access, with no assumption that $\sigma$ is invertible or that the support of $\rho$ lies in that of $\sigma$. The bounds $\Lambda,\Lambda'$ enter only the estimators for states.

\section{Methodology}\label{sec:methods}

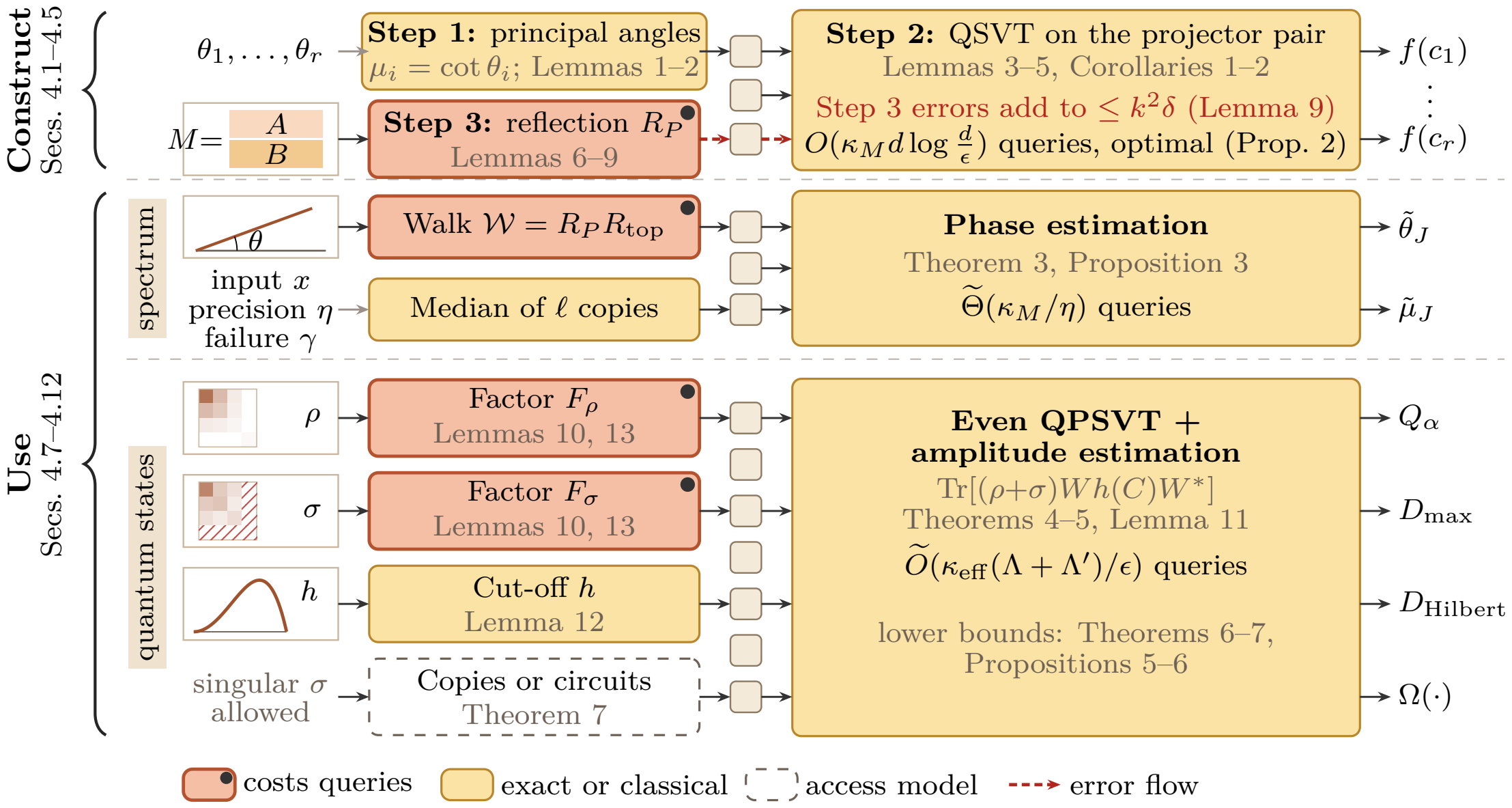
\begin{figure}[!htbp]
\centering
\definecolor{rmY}{HTML}{FBE3A6}\definecolor{rmYd}{HTML}{B9862B}%
\definecolor{rmP}{HTML}{F5BFA6}\definecolor{rmPd}{HTML}{B5532F}%
\definecolor{rmTok}{HTML}{F4EADA}\definecolor{rmTokd}{HTML}{8C7A63}%
\definecolor{rmHdr}{HTML}{EFE3CF}\definecolor{rmErr}{HTML}{B3261E}%
\definecolor{rmLine}{HTML}{A0522D}\definecolor{rmGrey}{HTML}{6E6257}%
\definecolor{rmCard}{HTML}{C9B89F}\definecolor{rmA}{HTML}{FAD9C1}\definecolor{rmB}{HTML}{F2C98E}%
\providecommand{\rmheat}[3]{%
  \foreach \v [count=\k from 0] in {#2} {%
    \pgfmathtruncatemacro{\r}{int(\k/4)}\pgfmathtruncatemacro{\c}{mod(\k,4)}%
    \fill[rmLine!\v!white] ($(#1)+(\c*#3,-\r*#3)$) rectangle ++(#3,-#3);}%
  \draw[rmCard, line width=0.3pt] (#1) rectangle ++(4*#3,-4*#3);}%
\begin{tikzpicture}[
  font=\scriptsize, >={Stealth[length=3.6pt,width=2.8pt]},
  box/.style={rounded corners=2.5pt, line width=0.6pt, align=center, inner sep=1.5pt, minimum width=3.2cm, minimum height=0.74cm},
  yb/.style={box, draw=rmYd, fill=rmY},
  pb/.style={box, draw=rmPd, fill=rmP, line width=0.9pt},
  ab/.style={box, draw=rmGrey, dashed, fill=white},
  qmark/.style={fill=black!80, circle, inner sep=0pt, minimum size=4pt},
  tk/.style={draw=rmTokd, fill=rmTok, rounded corners=1.5pt, line width=0.45pt, minimum width=0.3cm, minimum height=0.3cm, inner sep=0pt},
  ar/.style={->, draw=black!80, line width=0.55pt},
  gar/.style={->, draw=rmGrey!70, line width=0.55pt},
  err/.style={->, draw=rmErr, line width=0.9pt, dash pattern=on 2.2pt off 1.3pt},
  card/.style={draw=rmCard, fill=white, line width=0.45pt, inner sep=0pt, minimum width=1.5cm, minimum height=0.7cm},
  lbl/.style={fill=rmHdr, inner sep=2pt},
  ref/.style={text=rmGrey},
]
\def\tx{2.35}\def\bx{5.0}\def\kx{7.05}\def\mx{10.25}
\newcommand{\rmrow}[1]{\draw[ar] (3.1,#1) -- (3.4,#1); \draw[ar] (6.6,#1) -- (6.9,#1); \draw[ar] (7.2,#1) -- (7.5,#1);}
\newcommand{\rmout}[2]{\draw[ar] (13.0,#1) -- (13.3,#1); \node[anchor=west, inner sep=1pt] at (13.33,#1) {$#2$};}
\newcommand{\rmq}[1]{\node[qmark] at ($(#1.north east)+(-0.13,-0.13)$) {};}

\draw[rmGrey!45, dashed, line width=0.4pt] (1.05,5.86) -- (14.4,5.86);
\draw[rmGrey!45, dashed, line width=0.4pt] (1.05,4.12) -- (14.4,4.12);

\node[yb, minimum width=5.5cm, minimum height=1.55cm] (s2) at (\mx,6.725) {};
\node at (\mx,7.25) {\textbf{Step 2:} QSVT on the projector pair};
\node[ref] at (\mx,6.93) {Lemmas~\fref{lem:jordan}--\fref{lem:even}, Corollaries~\fref{cor:walk}--\fref{cor:real}};
\node[text=rmErr] at (\mx,6.55) {Step 3 errors add to $\le k^2\delta$ (Lemma~\fref{lem:leak})};
\node at (\mx,6.2) {$O(\kappa_Md\log\frac d\epsilon)$ queries, optimal (Prop.~\fref{prop:lower})};
\node[yb] at (\bx,7.1) {\textbf{Step 1:} principal angles\\ {\color{rmGrey}$\mu_i=\cot\theta_i$; Lemmas~\fref{lem:cs}--\fref{lem:angles}}};
\node[pb] (s3) at (\bx,6.25) {\textbf{Step 3:} reflection $R_P$\\ {\color{rmGrey}Lemmas~\fref{lem:threshold}--\fref{lem:leak}}}; \rmq{s3}
\foreach \y in {7.1,6.675,6.25} \node[tk] at (\kx,\y) {};
\node at (\tx,7.1) {$\theta_1,\dots,\theta_r$};
\node[card] at (\tx,6.25) {};
\fill[rmA] (2.05,6.53) rectangle (2.95,6.26); \fill[rmB] (2.05,6.24) rectangle (2.95,5.97);
\node at (2.5,6.395) {$A$}; \node at (2.5,6.105) {$B$};
\node[anchor=east, inner sep=1pt] at (2.03,6.25) {$M{=}$};
\draw[gar] (3.1,7.1) -- (3.4,7.1); \draw[ar] (6.6,7.1) -- (6.9,7.1); \draw[ar] (7.2,7.1) -- (7.5,7.1);
\draw[ar] (7.2,6.675) -- (7.5,6.675);
\draw[ar] (3.1,6.25) -- (3.4,6.25); \draw[err] (6.6,6.25) -- (6.9,6.25); \draw[err] (7.2,6.25) -- (7.5,6.25);
\rmout{7.1}{f(c_1)} \node at (13.68,6.72) {$\vdots$}; \rmout{6.25}{f(c_r)}

\node[yb, minimum width=5.5cm, minimum height=1.5cm] at (\mx,5.0) {\textbf{Phase estimation}\\[1pt] {\color{rmGrey}Theorem~\fref{thm:gsve}, Proposition~\fref{prop:gsvelower}}\\[1pt] $\widetilde\Theta(\kappa_M/\eta)$ queries};
\node[pb, minimum height=0.6cm] (wk) at (\bx,5.4) {Walk $\mathcal W=R_PR_{\rm top}$}; \rmq{wk}
\node[yb, minimum height=0.6cm] at (\bx,4.6) {Median of $\ell$ copies};
\foreach \y in {5.4,5.0,4.6} \node[tk] at (\kx,\y) {};
\node[card, minimum height=0.6cm] at (\tx,5.4) {};
\draw[rmGrey, line width=0.5pt] (1.72,5.17) -- (2.98,5.17);
\draw[rmLine, line width=0.8pt] (1.72,5.17) -- ++(20:1.2);
\draw[line width=0.35pt] (2.12,5.17) arc[start angle=0, end angle=20, radius=0.4];
\node at (2.3,5.27) {$\theta$};
\node[align=center, inner sep=0pt] at (\tx,4.58) {input $x$\\[-1.5pt] precision $\eta$\\[-1.5pt] failure $\gamma$};
\draw[ar] (3.1,5.4) -- (3.4,5.4); \draw[gar] (3.1,4.6) -- (3.4,4.6);
\draw[ar] (6.6,5.4) -- (6.9,5.4); \draw[ar] (7.2,5.4) -- (7.5,5.4);
\draw[ar] (6.6,4.6) -- (6.9,4.6); \draw[ar] (7.2,4.6) -- (7.5,4.6); \draw[ar] (7.2,5.0) -- (7.5,5.0);
\rmout{5.4}{\tilde\theta_J} \rmout{4.6}{\tilde\mu_J}

\node[yb, minimum width=5.5cm, minimum height=3.46cm] at (\mx,2.2) {};
\node at (\mx,3.5) {\textbf{Even QPSVT +}};
\node at (\mx,3.2) {\textbf{amplitude estimation}};
\node[ref] at (\mx,2.85) {$\mathrm{Tr}[(\rho{+}\sigma)Wh(C)W^*]$};
\node[ref] at (\mx,2.55) {Theorems~\fref{thm:states}--\fref{thm:dimfree}, Lemma~\fref{lem:reduce}};
\node at (\mx,2.15) {$\widetilde O(\kappa_{\rm eff}(\Lambda+\Lambda')/\epsilon)$ queries};
\node[ref] at (\mx,1.45) {lower bounds: Theorems~\fref{thm:tight}--\fref{thm:copies},};
\node[ref] at (\mx,1.15) {Propositions~\fref{prop:bqp}--\fref{prop:access}};
\node[pb] (fr) at (\bx,3.55) {Factor $F_\rho$\\ {\color{rmGrey}Lemmas~\fref{lem:factor}, \fref{lem:sqrtfactor}}}; \rmq{fr}
\node[pb] (fs) at (\bx,2.65) {Factor $F_\sigma$\\ {\color{rmGrey}Lemmas~\fref{lem:factor}, \fref{lem:sqrtfactor}}}; \rmq{fs}
\node[yb] at (\bx,1.75) {Cut-off $h$\\ {\color{rmGrey}Lemma~\fref{lem:degree}}};
\node[ab] at (\bx,0.85) {Copies or circuits\\ {\color{rmGrey}Theorem~\fref{thm:copies}}};
\foreach \i in {0,...,6} \node[tk] at (\kx,{3.55-0.45*\i}) {};
\node[card] at (\tx,3.55) {}; \rmheat{1.75,3.83}{82,40,12,0,40,30,10,0,12,10,6,0,0,0,0,4}{0.14}
\node at (2.85,3.55) {$\rho$};
\node[card] at (\tx,2.65) {}; \rmheat{1.75,2.93}{70,30,18,0,30,34,12,0,18,12,20,0,0,0,0,0}{0.14}
\fill[pattern=north east lines, pattern color=rmErr!80] (1.75,2.51) rectangle (2.31,2.37);
\fill[pattern=north east lines, pattern color=rmErr!80] (2.17,2.93) rectangle (2.31,2.51);
\node at (2.85,2.65) {$\sigma$};
\node[card] at (\tx,1.75) {};
\begin{scope}[shift={(1.7,1.48)}]
  \draw[rmGrey, line width=0.35pt] (0,0) -- (0.9,0);
  \draw[rmLine, line width=0.9pt, domain=0:1, samples=30, smooth] plot ({0.9*\x}, {2.0*\x*\x*(1-\x*\x)});
\end{scope}
\node at (2.82,1.88) {$h$};
\node[ref, align=center, inner sep=0pt] at (\tx,0.85) {singular $\sigma$\\[-1.5pt] allowed};
\rmrow{3.55} \rmrow{2.65} \rmrow{1.75} \rmrow{0.85}
\rmout{3.55}{Q_\alpha} \rmout{2.65}{D_{\max}} \rmout{1.75}{D_{\rm Hilbert}} \rmout{0.85}{\Omega(\cdot)}

\node[lbl, rotate=90] at (1.25,5.0) {spectrum};
\node[lbl, rotate=90] at (1.25,2.2) {quantum states};
\draw[decorate, decoration={brace, amplitude=6pt}, line width=0.8pt, draw=black!85] (0.85,5.97) -- (0.85,7.48);
\draw[decorate, decoration={brace, amplitude=6pt}, line width=0.8pt, draw=black!85] (0.85,0.48) -- (0.85,5.73);
\node[rotate=90, anchor=south, align=center] at (0.55,6.725) {\footnotesize\bfseries Construct\\[-1pt] Secs.~\fref{sec:angles}--\fref{sec:optimality}};
\node[rotate=90, anchor=south, align=center] at (0.55,3.1) {\footnotesize\bfseries Use\\[-1pt] Secs.~\fref{sec:gsve}--\fref{sec:copies}};
\node[pb, minimum width=0.5cm, minimum height=0.3cm] (kq) at (1.85,0.0) {}; \node[qmark, minimum size=3.4pt] at ($(kq.north east)+(-0.1,-0.1)$) {};
\node[anchor=west, inner sep=1.5pt] at (2.12,0.0) {costs queries};
\node[yb, minimum width=0.5cm, minimum height=0.3cm] at (4.35,0.0) {};
\node[anchor=west, inner sep=1.5pt] at (4.62,0.0) {exact or classical};
\node[ab, minimum width=0.5cm, minimum height=0.3cm] at (7.3,0.0) {};
\node[anchor=west, inner sep=1.5pt] at (7.57,0.0) {access model};
\draw[err] (9.6,0.0) -- (10.1,0.0);
\node[anchor=west, inner sep=1.5pt] at (10.13,0.0) {error flow};
\pgfresetboundingbox\path (-0.22,-0.24) rectangle (14.45,7.58);
\end{tikzpicture}%
\caption{How the results fit together, from inputs (left) to outputs (right). Terracotta blocks with a dot cost queries; amber blocks are exact or classical; red dashed arrows show how errors flow. Steps~1--3 give Theorem~\ref{thm:main}, optimal by Proposition~\ref{prop:lower}; phase estimation gives Theorem~\ref{thm:gsve}; factors of $\rho$ and $\sigma$ give the state results (Theorems~\ref{thm:states}--\ref{thm:copies}).}
\label{fig:roadmap}
\end{figure}

\begin{figure}[!htbp]
\centering
\includegraphics[width=\linewidth]{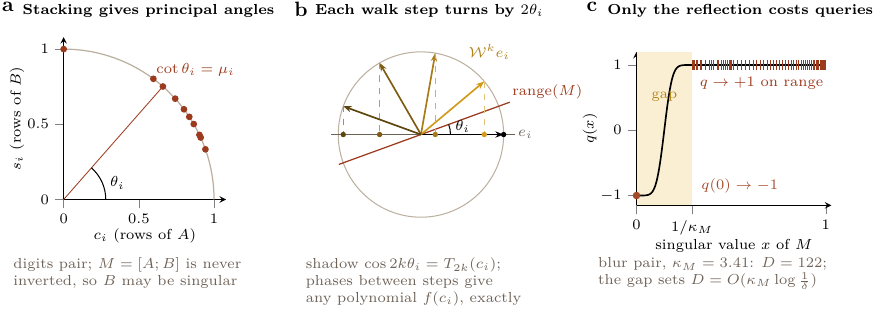}
\caption{Why QPSVT works. (a) Stacking $A$ and $B$ gives two subspaces with $\cot\theta_i=\mu_i$ (Lemma~\ref{lem:angles}; digits pair); nothing is inverted, so $B$ may be singular. (b) The walk $\mathcal W=R_P\Rtop$ turns each plane by $2\theta_i$, so its powers give Chebyshev polynomials of $c_i$, and phases give any bounded polynomial of definite parity (Corollary~\ref{cor:walk}). (c) Only the reflection about $\range(M)$ costs queries; the gap below $1/\kM$ sets its degree $O(\kM\log\frac1\delta)$ (Lemma~\ref{lem:threshold}).}
\label{fig:why}
\end{figure}

The method has three steps, summarized in Fig.~\ref{fig:roadmap}; Figure~\ref{fig:why} shows the idea behind each step on data. Step~1 reads the generalized singular values as principal angles between two subspaces (Sec.~\ref{sec:angles}). Step~2 transforms these angles by QSVT for the corresponding pair of projectors (Sec.~\ref{sec:transform}). Step~3 builds the one reflection that costs queries from $M$ itself and controls its errors (Sec.~\ref{sec:reflection}). Sections~\ref{sec:algorithm}--\ref{sec:lower} then give the algorithm, its cost and optimality (Fig.~\ref{fig:lower}), and its use for quantum states (Fig.~\ref{fig:states}). Each result is stated with the idea of its proof. The full proofs, and figures that check each step numerically (Figs.~\ref{fig:step2} and~\ref{fig:step3}), are in Appendix~\ref{app:proofs}.

\paragraph{Notation.} $P=QQ^*$ is the orthogonal projector onto $\range(M)$ and $\Pitop=I_m\oplus0_p$ the projector onto the coordinates that carry $A$; $\Rtop=2\Pitop-I$ and $R_P=2P-I$ are the reflections about them. From Eq.~\eqref{eq:cs} we write $e_i=(u_i;0)$, $v_i=Qw_i$, $s_i=\sqrt{1-c_i^2}$ and $\theta_i=\arccos c_i\in[0,\pi/2]$. The reflection signal operator is
\begin{equation}\label{eq:Rx}
R(x)=\begin{pmatrix}x&\sqrt{1-x^2}\\ \sqrt{1-x^2}&-x\end{pmatrix},\qquad x\in[-1,1],
\end{equation}
which is real, symmetric and satisfies $R(x)^2=I$. When $M$ is rank-deficient, $Q=M(M^*M)^{+1/2}$ is a partial isometry onto $\range(M)$, the index $i$ runs over $1,\dots,\mathrm{rank}(M)$, and directions in $\ker M=\ker A\cap\ker B$ carry no generalized singular value.

\paragraph{Proof map.} Figure~\ref{fig:roadmap} shows how the results depend on each other. Two chains meet in Theorem~\ref{thm:main}. The exact chain (Steps~1 and~2) shows that alternating reflections apply a polynomial to the cosines with no error. The approximate chain (Step~3) builds the expensive reflection and bounds how its errors add up. A lower bound shows that the result cannot be improved. Applied to factors of two density matrices, the same machinery gives the estimator for states, again with a matching lower bound.

\paragraph{What is new beyond the polar route and projector-pair QSVT.} The core for matrix pairs combines known parts. QSVT transforms the singular values of $\Pi_1\Pi_2$ for any two projectors, given both reflections~\cite{gilyen2019qsvt}. The reflection about $\range(M)$ comes from a threshold QSVT on $M$. Equivalently, the polar factor $Q=\mathrm{sgn}^{(SV)}(M)$~\cite{quek2022polar} block-encodes $Q_1=UCW^*$, and ordinary QSVT on it reaches the same $O(\kM d\log\frac d\epsilon)$. That generalized singular values are principal angles is classical~\cite{paige1981towards}. We therefore claim no new upper bound for transforming a matrix pair. Table~\ref{tab:whatnew} lists what the two known routes already give and what this paper adds. The upper bound for matrix pairs is the only point of overlap. Everything about quantum states is new, and there the matrix-pair theorem is a tool.

\begin{table}[!htbp]
\caption{What the known routes give and what this paper adds. ``Known'': follows by combining Refs.~\cite{gilyen2019qsvt,quek2022polar} with the CS decomposition~\cite{paige1981towards}, although neither reference states it for matrix pairs.}
\label{tab:whatnew}
\centering\small
\setlength{\tabcolsep}{4pt}
\begin{tabular}{@{}L{0.46\textwidth}L{0.20\textwidth}L{0.28\textwidth}@{}}
\toprule
Result & Polar route or projector-pair QSVT & This paper\\
\midrule
$O(\kM d\log\frac d\epsilon)$ transformation of a pair, any $B$ & known & explicit error budget (Theorem~\ref{thm:main}, Algorithm~\ref{alg:qpsvt})\\
$\Omega(\kM d)$ and $\Omega(\kM/\eta)$ lower bounds for pairs & --- & Propositions~\ref{prop:lower}, \ref{prop:gsvelower}\\
Tight $O(d\kM\eta)$ robustness to inexact block encodings & --- & Theorem~\ref{thm:robust}\\
Estimation with $\log\frac1\gamma$ dependence on the failure probability & --- & Theorem~\ref{thm:gsve}\\
Exact reduction of $D_{\max}$, Hilbert metric and maximal $f$-divergences to a pair spectrum, singular $\sigma$ included & --- & Lemma~\ref{lem:reduce}\\
Cost parameter for states set by the joint support ($\kappa_{\rm eff}$) & --- & Lemma~\ref{lem:factor}, Eq.~\eqref{eq:keff}, Theorem~\ref{thm:states}\\
Dimension-free estimators: square-root factors, copies & --- & Theorems~\ref{thm:dimfree}, \ref{thm:copies}(i)\\
Lower bounds for states in $\kappa_{\rm eff}$, $\Lambda$ and copies; access-model separation; $\mathsf{BQP}$-completeness & --- & Theorems~\ref{thm:tight}, \ref{thm:copies}(ii)--(iv); Propositions~\ref{prop:access}, \ref{prop:bqp}\\
\bottomrule
\end{tabular}
\end{table}

\subsection{Step 1: generalized singular values are principal angles}\label{sec:angles}\label{sec:qpsvt}

We first prove the decomposition~\eqref{eq:cs} on which everything rests, including the rank-deficient case.

\begin{lemma}[CS decomposition]\label{lem:cs}
Let $M=[A;B]$ have rank $r$, $R=(M^*M)^{1/2}$ and $Q=MR^{+}=[Q_1;Q_2]$. Then $Q^*Q=\Pi_{\rm row}$, the projector onto the row space of $M$, and there are an orthonormal basis $w_1,\dots,w_r$ of the row space and numbers $c_i,s_i\ge0$ with $c_i^2+s_i^2=1$ such that
\begin{equation}\label{eq:cs-cols}
Q_1w_i=c_iu_i,\qquad Q_2w_i=s_iv_i ,
\end{equation}
where the $u_i$ with $c_i>0$ are orthonormal and the $v_i$ with $s_i>0$ are orthonormal. In matrix form $Q_1=UCW^*$ and $Q_2=VSW^*$. Moreover $x_i=R^{+}w_i$ solves $s_i^2A^*Ax_i=c_i^2B^*Bx_i$, so $\mu_i=c_i/s_i$ are the generalized singular values of $(A,B)$.
\end{lemma}
\begin{proof}[Proof idea]
Diagonalize the top block on the row space and show that the bottom block is then automatically diagonal. The full proof is in Appendix~\ref{app:lem-cs}.
\end{proof}

\begin{lemma}[Principal angles]\label{lem:angles}
The nonzero singular values of $\Pitop P$ are the generalized cosines $c_i$, with left singular vectors $e_i$ and right singular vectors $v_i$:
\begin{equation}\label{eq:angles}
\Pitop P=\sum_ic_i\,e_iv_i^* .
\end{equation}
Hence $\theta_i$ are the principal angles between $\range(M)$ and $\mathbb{C}^m\oplus0$, and $\mu_i=c_i/s_i=\cot\theta_i$.
\end{lemma}
\begin{proof}[Proof idea]
Write $\Pitop P$ as a product of three factors and recognize a singular value decomposition. The full proof is in Appendix~\ref{app:lem-angles}.
\end{proof}

\subsection{Step 2: QSVT for the projector pair}\label{sec:transform}

\begin{lemma}[Invariant planes]\label{lem:jordan}
For each $i$ with $0<c_i<1$, the plane $H_i=\mathrm{span}\{e_i,v_i\}$ is invariant under $\Pitop$ and $P$. In the orthonormal basis $\{e_i,e_i^\perp\}$ of $H_i$, where $v_i=c_ie_i+s_ie_i^\perp$,
\begin{equation}\label{eq:planes}
\Rtop|_{H_i}=Z,\qquad R_P|_{H_i}=R(c_i)\,Z\,R(c_i),\qquad R_P\Rtop|_{H_i}=\begin{pmatrix}\cos2\theta_i&-\sin2\theta_i\\ \sin2\theta_i&\cos2\theta_i\end{pmatrix},
\end{equation}
so the walk operator $R_P\Rtop$ has eigenvalues $e^{\pm2\mathrm{i}\theta_i}$ on $H_i$. The orthogonal complement of $\bigoplus_iH_i$ splits into one-dimensional subspaces on which both reflections act as $\pm1$.
\end{lemma}
\begin{proof}[Proof idea]
Show that each plane is mapped into itself, write both reflections as $2\times2$ matrices, and multiply. The full proof is in Appendix~\ref{app:lem-jordan}.
\end{proof}

The rotation structure already explains where polynomials of the cosines come from.

\begin{corollary}[Walk powers]\label{cor:walk}
For every $k\ge0$ and every $i$, $e_i^*(R_P\Rtop)^ke_i=T_{2k}(c_i)$, where $T_n$ is the Chebyshev polynomial, $T_n(\cos\theta)=\cos n\theta$.
\end{corollary}
\begin{proof}[Proof idea]
Read the $(1,1)$ entry of a power of a rotation. The full proof is in Appendix~\ref{app:cor-walk}.
\end{proof}

Lemma~\ref{lem:jordan} is Jordan's lemma for our pair, with the planes and their angles named explicitly. QSVT applies to any such pair~\cite{gilyen2019qsvt}; we now prove what it gives here. For phases $\psi=(\psi_1,\dots,\psi_d)$ let
\begin{equation}\label{eq:Ppsi}
P_\psi(x)=\langle0|\prod_{j=1}^{d}\big(e^{\mathrm{i}\psi_jZ}R(x)\big)|0\rangle ,
\end{equation}
a polynomial of degree at most $d$ and parity $d\bmod2$. For every real polynomial $f$ of degree $d$ and parity $d\bmod2$ with $|f|\le1$ on $[-1,1]$ there are phases with $\mathrm{Re}\,P_\psi=f$~\cite{gilyen2019qsvt}. For odd $d$ let $O(\psi)=e^{\mathrm{i}\psi_1\Rtop}e^{\mathrm{i}\psi_2R_P}e^{\mathrm{i}\psi_3\Rtop}\cdots e^{\mathrm{i}\psi_d\Rtop}$, which starts and ends with $\Rtop$; for even $d$ let $O'(\psi)=e^{\mathrm{i}\psi_1R_P}e^{\mathrm{i}\psi_2\Rtop}\cdots e^{\mathrm{i}\psi_d\Rtop}$.

\begin{lemma}[Odd degree]\label{lem:qsvt}
For odd $d$, $\Pitop\,O(\psi)\,P=\sum_iP_\psi(c_i)\,e_iv_i^*=P_\psi^{(SV)}(\Pitop P)$.
\end{lemma}
\begin{proof}[Proof idea]
Reduce to one plane at a time, where the sequence becomes the $2\times2$ product that defines $P_\psi$. The full proof is in Appendix~\ref{app:lem-qsvt}.
\end{proof}

\begin{lemma}[Even degree]\label{lem:even}
For even $d$, $P\,O'(\psi)\,P=\sum_iP_\psi(c_i)\,v_iv_i^*$, where the sum runs over an orthonormal basis $\{v_i\}$ of $\range(M)$ that includes the directions with $c_i\in\{0,1\}$. Consequently $Q^*P\,O'(\psi)\,PQ=W\,P_\psi(C)\,W^*$.
\end{lemma}
\begin{proof}[Proof idea]
The same as for odd degree, in the basis adapted to $\range(M)$ instead of to $\Pitop$. The full proof is in Appendix~\ref{app:lem-even}.
\end{proof}

\begin{corollary}[Real part]\label{cor:real}
If $\mathrm{Re}\,P_\psi=f$ for a real $f$, then $\tfrac12\Pitop\big(O(\psi)+O(-\psi)\big)P=f^{(SV)}(\Pitop P)$ for odd $d$, and likewise $\tfrac12P\big(O'(\psi)+O'(-\psi)\big)P=\sum_if(c_i)v_iv_i^*$ for even $d$. One extra qubit realizes the average as a linear combination of two unitaries.
\end{corollary}
\begin{proof}[Proof idea]
Negating the phases conjugates the polynomial, so the average keeps its real part. The full proof is in Appendix~\ref{app:cor-real}.
\end{proof}

\subsection{Step 3: the reflection about range(M)}\label{sec:reflection}

The phases about $\Pitop$ cost no query: $e^{\mathrm{i}\psi\Rtop}$ only compares the row index with $m$. The phases about $\range(M)$ need the reflection $R_P$, which we build by QSVT on $M$ itself.

\begin{lemma}[Threshold polynomial]\label{lem:threshold}
Let $\|M\|\le1$ and $\sigma^+_{\min}(M)\ge1/\kM$. For every $\delta\in(0,1)$ there is an even real polynomial $q$ of degree $O(\kM\log(1/\delta))$ with $|q|\le1$ on $[-1,1]$, $|q(0)+1|\le\delta$ and $|q(x)-1|\le\delta$ for $1/\kM\le|x|\le1$. Its singular value transformation on the left singular space of $M$, with $q(0)$ on $\range(M)^\perp$,
\begin{equation}\label{eq:qMM}
q^{(SV)}(M)=\sum_iq(\sigma_i)\,u_iu_i^*+q(0)\,(I-P),
\end{equation}
is within $\delta$ of $2P-I$ in operator norm.
\end{lemma}
\begin{proof}[Proof idea]
Turn a rectangle function into a step from $-1$ to $+1$ whose transition lies inside the spectral gap of $M$. The full proof is in Appendix~\ref{app:lem-threshold}.
\end{proof}

\begin{lemma}[Controlled reflection]\label{lem:cp}
Let $W_q$ be a unitary whose block is $\widetilde R=q^{(SV)}(M)$ of Lemma~\ref{lem:threshold}, made from $D=\deg q$ queries to $M$, and let $a$ be one more qubit. Then
\begin{equation}\label{eq:CP}
\widetilde C_P=X_aH_a\big(|0\rangle\langle0|_a\otimes I+|1\rangle\langle1|_a\otimes W_q\big)H_a
\end{equation}
is within $\delta$ of $C_P=X\otimes P+I\otimes(I-P)$ on the block of $W_q$, and $e^{\mathrm{i}\phi(2P-I)}$ is obtained as the block of $\widetilde C_P^{\dagger}\,R_Z(2\phi)_a\,\widetilde C_P$ to accuracy $4\delta$, with $2D$ queries.
\end{lemma}
\begin{proof}[Proof idea]
Check the exact circuit on $\range(P)$ and on its complement, then bound the effect of replacing $R_P$ by $W_q$. The full proof is in Appendix~\ref{app:lem-cp}.
\end{proof}

Two sources of error remain: each approximate phase differs from the exact one, and amplitude can leak out of the ancilla block between uses. The next two lemmas show that both grow at most quadratically in the number of uses.

\begin{lemma}[Accumulation]\label{lem:err}
Let $R$ be a reflection and $\widetilde R$ a matrix with $\|\widetilde R-R\|\le\delta\le1$, and let $E(\psi)=\cos\psi\,I+\mathrm{i}\sin\psi\,\widetilde R$. Then $\|E(\psi)-e^{\mathrm{i}\psi R}\|\le\delta$, and for a product of $d$ factors of which $k$ use $\widetilde R$,
\[
\Big\|\prod_jE_j-\prod_je^{\mathrm{i}\psi_jR_j}\Big\|\le k\,\delta\,(1+\delta)^k .
\]
\end{lemma}
\begin{proof}[Proof idea]
Bound one factor, then telescope. The full proof is in Appendix~\ref{app:lem-err}.
\end{proof}

\begin{lemma}[Leakage]\label{lem:leak}
Let $G_1,\dots,G_k$ be unitaries on $\mathcal{H}_{\rm anc}\otimes\mathcal{H}$, $\Pi_0=|0\rangle\langle0|_{\rm anc}\otimes I$, and $\widehat G_j$ unitaries on $\mathcal{H}$ with $\|\Pi_0G_j\Pi_0-|0\rangle\langle0|\otimes\widehat G_j\|\le\delta\le1$. Then
\[
\Big\|\Pi_0\Big(\prod_jG_j\Big)\Pi_0-|0\rangle\langle0|\otimes\prod_j\widehat G_j\Big\|\le k\delta+k(k-1)\delta\le k^2\delta .
\]
\end{lemma}
\begin{proof}[Proof idea]
Expand the product into paths through the ancilla block (Fig.~\ref{fig:leak}) and pay only for paths that leave and come back. The full proof is in Appendix~\ref{app:lem-leak}.
\end{proof}

\subsection{Algorithm and cost}\label{sec:algorithm}

Algorithm~\ref{alg:qpsvt} assembles the three steps. Every query is made inside \textsc{Reflect}, the phases about $\Pitop$ are free, and the reflection degree $D$ depends only on $\kM$.

\begin{algorithm}[!htbp]
\caption{QPSVT: transforming the generalized singular values of $(A,B)$ without inverses}\label{alg:qpsvt}
\begin{algorithmic}[1]
\Require block encodings $U_A,U_B$ with $\|A\|,\|B\|\le1$; a bound $\sigma^{+}_{\min}(M)\ge1/\kM$ for $M=[A;B]/\sqrt2$; a real polynomial $f$ of degree $d$, parity $d\bmod2$ and $|f|\le1$ on $[-1,1]$; accuracy $\epsilon$
\Ensure a block encoding of $U\!f(C)W^*$ ($d$ odd) or $W\!f(C)W^*$ ($d$ even), accurate to $\epsilon$
\Statex \textit{Classical preprocessing (no queries)}
\State find phases $\psi_1,\dots,\psi_d$ with $\mathrm{Re}\,P_\psi=f$ \Comment{Eq.~\eqref{eq:Ppsi}}
\State $\delta\gets\epsilon/(8d^2)$ \Comment{reflection accuracy}
\State find an even threshold polynomial $q$ of degree $D=O(\kM\log\frac1\delta)$ \Comment{Lemma~\ref{lem:threshold}}
\Statex \textit{Quantum circuit}
\State $U_M\gets$ block encoding of $M=[A;B]/\sqrt2$ \Comment{1 query to each of $A,B$}
\State $\widetilde C_P\gets\textsc{Reflect}(U_M,q)$ \Comment{Lemmas~\ref{lem:threshold}, \ref{lem:cp}}
\For{$\pm$ in parallel, controlled by one LCU qubit} \Comment{Corollary~\ref{cor:real}}
\For{$k=1$ to $d$}
\If{factor $k$ is about $\Pitop$}
\State apply $e^{\pm\mathrm{i}\psi_k\Rtop}$ \Comment{0 queries}
\Else
\State apply $\widetilde C_P^{\dagger}\,R_Z(\pm2\psi_k)_a\,\widetilde C_P$ \Comment{$\approx e^{\pm\mathrm{i}\psi_kR_P}$; $2D$ queries}
\EndIf
\EndFor
\EndFor
\State $F\gets$ the block with all ancillas in $|0\rangle$ \Comment{$\approx\Pitop f^{(SV)}(\Pitop P)$ or $Pf^{(SV)}(\Pitop P)P$}
\State \Return $\textsc{MapBack}(F,U_M,d\bmod2)$ \Comment{$O(\kM\log\frac1\epsilon)$ queries, once}
\Statex
\Procedure{Reflect}{$U_M,q$} \Comment{controlled reflection about $\range(M)$}
\State $W_q\gets$ even QSVT on $U_M$ with $q$ (real part) \Comment{$D$ queries; $\approx2P-I$}
\State \Return $\widetilde C_P=X_aH_a\big(|0\rangle\langle0|_a\otimes I+|1\rangle\langle1|_a\otimes W_q\big)H_a$ \Comment{Eq.~\eqref{eq:CP}}
\EndProcedure
\Statex
\Procedure{MapBack}{$F,U_M,\pi$} \Comment{from $\Pitop P$ to the CS factors}
\State $\widetilde Q\gets$ odd QSVT on $U_M$ with a sign polynomial \Comment{$\|\widetilde Q-Q\|\le\frac\epsilon4$; $O(\kM\log\frac1\epsilon)$ queries}
\If{$\pi=1$}
\State \Return the first $m$ rows of $F\widetilde Q$ \Comment{$=U\!f(C)W^*$}
\Else
\State \Return $\widetilde Q^{\dagger}F\widetilde Q$ \Comment{$=W\!f(C)W^*$}
\EndIf
\EndProcedure
\Statex
\Statex \textbf{Order.} Factor $k$ is about $\Pitop$ when $k$ is odd (odd $d$) or even (even $d$); the sequence ends with $\Rtop$ in both cases.
\Statex \textbf{Cost.} Phases about $\range(M)$: $\lfloor d/2\rfloor$, at $2D$ queries each, so $2\lfloor d/2\rfloor D+O(\kM\log\frac1\epsilon)=O(\kM d\log\frac d\epsilon)$ queries in total. Error: at most $4\lfloor d/2\rfloor^2\delta\le\epsilon/8$ from the reflections (Lemmas~\ref{lem:cp}, \ref{lem:leak}) and at most $\epsilon/2$ from \textsc{MapBack}. Ancillas: four qubits ($a$, the two of $W_q$, and the outer LCU qubit) besides those of $U_M$. The polar route has the same cost; the inversion route costs $O(\kM^2d\log^2\frac{\kM d}\epsilon)$ (Proposition~\ref{prop:inverse}).
\end{algorithmic}
\end{algorithm}

\begin{figure}[!htbp]
\centering
\includegraphics{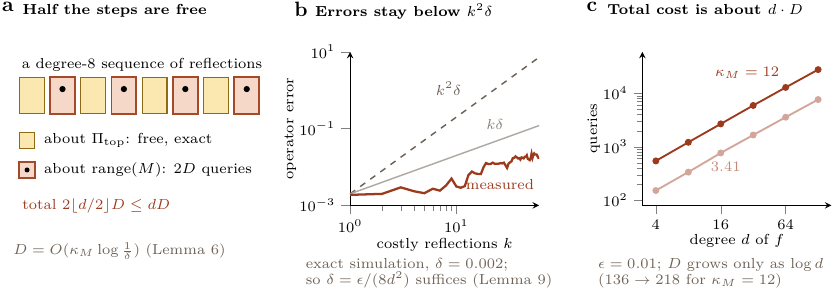}
\caption{Proof map of Theorem~\ref{thm:main}. (a) Only the $\lfloor d/2\rfloor$ reflections about $\range(M)$ cost queries, $2D$ each. (b) Their errors add to $O(k^2\delta)$ (Lemmas~\ref{lem:err} and~\ref{lem:leak}); the simulated error ($\delta=0.002$) stays below both $k\delta$ and $k^2\delta$. (c) At $\epsilon=0.01$, $D$ grows only as $\log d$ (136 to 218 for $\kM=12$), so the cost is about $dD$.}
\label{fig:pm-main}
\end{figure}

\begin{theorem}[Main result]\label{thm:main}
Suppose every nonzero singular value of $M=[A;B]/\sqrt2$ is at least $1/\kM$, where $M$ may be rank-deficient, and let $f$ be a real polynomial of degree $d$ and definite parity with $|f|\le1$ on $[-1,1]$. The sequence built in lines 6--15 of Algorithm~\ref{alg:qpsvt} is a block encoding of $f^{(SV)}(\Pitop P)$ to accuracy $\epsilon$ with
\[
O\big(\kM\,d\,\log(d/\epsilon)\big)
\]
queries to $A$ and $B$ and $O(1)$ extra qubits. Mapping it to $Uf(C)W^*$ or $Wf(C)W^*$ costs a further $O(\kM\log(1/\epsilon))$ queries, once.
\end{theorem}
\begin{proof}
\emph{Strategy} (Fig.~\ref{fig:pm-main})\emph{:} the exact chain gives the right operator; the error chain fixes the reflection accuracy; mapping back is one more QSVT.
\pstep{exact algebra} By Lemma~\ref{lem:angles}, the singular values of $\Pitop P$ are the $c_i$. By Lemmas~\ref{lem:qsvt} and~\ref{lem:even} and Corollary~\ref{cor:real}, the alternating sequence with exact reflections is exactly $f^{(SV)}(\Pitop P)$. It contains $\lfloor d/2\rfloor$ phases about $\range(M)$; the phases about $\Pitop$ cost nothing.
\pstep{one approximate reflection} By Lemmas~\ref{lem:threshold} and~\ref{lem:cp}, each phase about $\range(M)$ is a unitary whose block is within $4\delta$ of the ideal phase, with $2D$ queries, where $D=O(\kM\log(1/\delta))$. Only the nonzero singular values of $M$ enter, and $\ker M$ is sent to $q(0)\approx-1$, outside $\range(M)$. The phases about $\Pitop$ act exactly on the block.
\pstep{error budget} The sequence contains $k=\lfloor d/2\rfloor$ phases about $\range(M)$. Lemma~\ref{lem:leak}, applied with accuracy $4\delta$ to all factors, bounds the error of the compressed product by
\[
4k\delta+4k(k-1)\delta=4k^2\delta\le d^2\delta .
\]
Choosing $\delta=\epsilon/(8d^2)$ makes this at most $\epsilon/8$, and then $D=O(\kM\log(d/\epsilon))$. The average of Corollary~\ref{cor:real} does not increase the error.
\pstep{query count}
\[
2\lfloor d/2\rfloor\,D\le d\,D=O\big(\kM\,d\,\log(d/\epsilon)\big).
\]
\pstep{mapping back} $Q=M(M^*M)^{+1/2}=\mathrm{sgn}^{(SV)}(M)$. Odd QSVT with the sign polynomial of Lemma~25 of Ref.~\cite{gilyen2019qsvt}, of degree $O(\kM\log(1/\epsilon))$, block-encodes $\widetilde Q$ with $\|\widetilde Q-Q\|\le\epsilon/4$, and $\widetilde Q$ vanishes on $\ker M$ because the polynomial is odd~\cite{quek2022polar}. For operators of norm at most $1$,
\[
\|\widetilde F\widetilde Q-FQ\|\le\|\widetilde F-F\|+\|\widetilde Q-Q\|,\qquad
\|\widetilde Q^*\widetilde F\widetilde Q-Q^*FQ\|\le\|\widetilde F-F\|+2\|\widetilde Q-Q\| .
\]
For odd $f$, $F=f^{(SV)}(\Pitop P)$ gives $FQ=\sum_if(c_i)e_iw_i^*$, whose top block is $Uf(C)W^*$. For even $f$, $Q^*FQ=Wf(C)W^*$ by Lemma~\ref{lem:even}. In both cases \textsc{MapBack} adds at most $2\cdot\epsilon/4=\epsilon/2$, the budget of Algorithm~\ref{alg:qpsvt}, at the same $O(\kM\log\frac1\epsilon)$ cost.
\end{proof}

The polar route of Ref.~\cite{quek2022polar}, a sign QSVT for $Q$ followed by ordinary QSVT on its top block, has the same cost as Theorem~\ref{thm:main}. The route through an inverse costs more:

\begin{proposition}[Inversion route]\label{prop:inverse}
Forming $Q_1=AR^{+}$ by an inverse-type QSVT and then applying a degree-$d$ QSVT to $Q_1$ uses $O\big(\kM^2d\log^2(\kM d/\epsilon)\big)$ queries.
\end{proposition}
\begin{proof}[Proof idea]
Count the queries of each stage of the route. The full proof is in Appendix~\ref{app:prop-inverse}.
\end{proof}

\begin{figure}[!htbp]
\centering
\includegraphics[width=\linewidth]{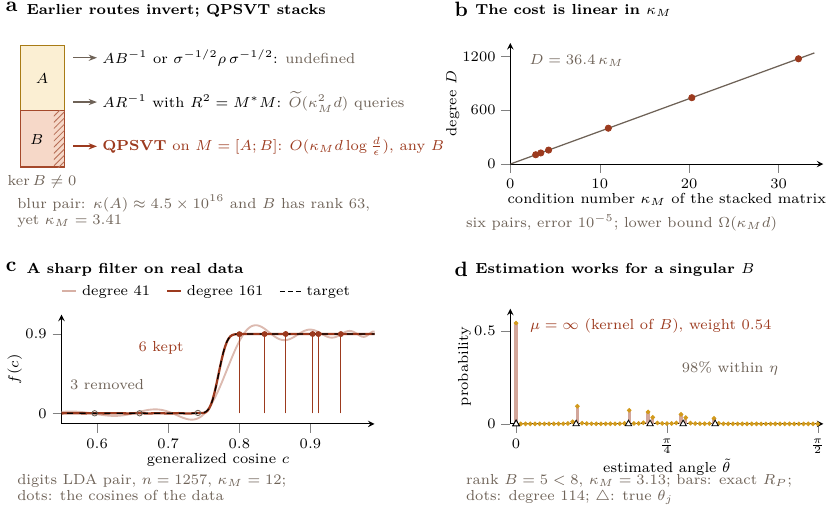}
\caption{What QPSVT gains. (a) Earlier routes form $AB^{-1}$ or $AR^{-1}$, at $\widetilde O(\kM^2d)$ queries (Proposition~\ref{prop:inverse}); QPSVT works on $M$ at $O(\kM d\log\frac d\epsilon)$ for any $B$. (b) The measured reflection degree grows linearly in $\kM$. (c) On the digits LDA pair, a degree-161 filter keeps the six largest cosines; degree 41 still leaks. (d) 7-bit phase estimation on a pair with singular $B$: 98\% of the probability lies within $\eta$ of a true angle, and the kernel of $B$ appears at $\tilde\theta=0$ with its full weight.}
\label{fig:buys}
\end{figure}

The extra factor comes from rescaling: an inverse can only be block-encoded with norm $1/\kM$, and recovering that factor costs another $\kM$ uses. QPSVT forms no inverse, so $\kM$ enters only through the spectral gap of Fig.~\ref{fig:step3}(a); Figure~\ref{fig:buys}(a,b) compares the routes and shows the measured cost.

\subsection{Optimality}\label{sec:optimality}

\begin{proposition}[Lower bound]\label{prop:lower}
Let $f=T_d$ with $d\ge3$ odd, and let $\kM\ge\sqrt2$. Every algorithm that block-encodes the pair transformation to accuracy $\epsilon<1/2$ for all pairs with effective condition number at most $\kM$ uses at least $(1-2\epsilon)\sqrt{\kM^2-1}\,d/\pi$ queries to $A$, even if $B$ is known. Moreover, $\Omega(\kM)$ queries to $A$ and $B$ are needed already for $d=1$, and $\Omega(d)$ already for $\kM=1$. Queries are to the block encodings of Section~\ref{sec:setting} with their inverses and controlled versions; the algorithm knows $\kM$ and must succeed on every pair.
\end{proposition}
\begin{proof}[Proof idea]
Three instances, one for each factor and one for the product; the first two use the hybrid argument, the third the polynomial method. The full proof is in Appendix~\ref{app:prop-lower}.
\end{proof}

\begin{figure}[!htbp]
\centering
\includegraphics{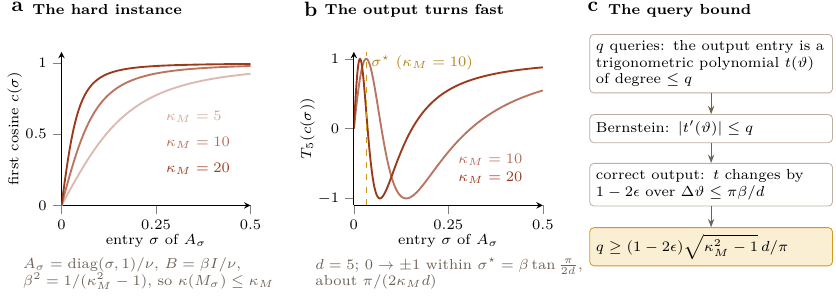}
\caption{Lower bound (Proposition~\ref{prop:lower}). (a) On the hard instance every $M_\sigma$ has condition number at most $\kM$, but the first cosine rises with slope about $\kM$. (b) So $T_d(c(\sigma))$ reaches $\pm1$ within $\sigma^\star\approx\pi/(2\kM d)$ ($\kM=10$, $d=5$). (c) Bernstein's inequality caps the slope of a $q$-query output at $q$, hence $q=\Omega(\kM d)$.}
\label{fig:lower}
\end{figure}

\subsection{Robustness to inexact block encodings}\label{sec:robust}

In practice $U_A$ and $U_B$ block-encode nearby matrices $\widetilde A$ and $\widetilde B$. Singular values of $\widetilde M$ below the error cannot be told apart from zero, so the algorithm treats them as the kernel. The next theorem bounds the effect on the output and shows that the bound cannot be improved.

\begin{theorem}[Robustness]\label{thm:robust}
Let $M=[A;B]/\sqrt2$ satisfy the hypothesis of Theorem~\ref{thm:main}, and let $U_{\widetilde A},U_{\widetilde B}$ be block encodings of $\widetilde A,\widetilde B$ with $\|\widetilde A\|,\|\widetilde B\|\le1$ and $\eta=\|\widetilde M-M\|\le1/(4\kM)$, where $\widetilde M=[\widetilde A;\widetilde B]/\sqrt2$; in particular $\eta\le\big((\|\widetilde A-A\|^2+\|\widetilde B-B\|^2)/2\big)^{1/2}$. Run Algorithm~\ref{alg:qpsvt} on $U_{\widetilde A},U_{\widetilde B}$ with the threshold window $(\frac1{4\kM},\frac3{4\kM})$ in place of $(0,\frac1\kM)$. Then the output is a block encoding of the transformation of the exact pair, $Uf(C)W^*$ or $Wf(C)W^*$, to accuracy
\[
\epsilon+\tfrac43\,(d+4)\,\kM\,\eta,
\]
with $O(\kM d\log(d/\epsilon))$ queries. The term $d\kM\eta$ is necessary: on the hard instance of Proposition~\ref{prop:lower}, two pairs at distance $\eta$ with $d\kM\eta\le1$ have values of $T_d$ that differ by at least $\frac{\sqrt2}{\pi}\,d\kM\eta$, so no algorithm that sees only $(\widetilde A,\widetilde B)$ is accurate to better than $\frac1{\sqrt2\pi}\,d\kM\eta$ on both.
\end{theorem}
\begin{proof}[Proof idea]
The singular values of $\widetilde M$ split into those below $\eta$ and those above $\frac1\kM-\eta$, so the reflection and the polar factor computed from $\widetilde M$ are those of its top singular subspace. Wedin's and Davis and Kahan's theorems bound how far this subspace and the polar factor move, and each of the $\lfloor d/2\rfloor$ reflections and the map-back adds its share. The full proof is in Appendix~\ref{app:thm-robust}.
\end{proof}

\subsection{Estimating the generalized singular values}\label{sec:gsve}

The walk of Lemma~\ref{lem:jordan} has eigenphases $\pm2\theta_i$, so phase estimation reads off the generalized singular values without any polynomial. This is singular value estimation~\cite{kerenidis2017recommendation} on the block encoding of $Q_1$ from the polar factor. The new part is the matching lower bound (Proposition~\ref{prop:gsvelower}), and no assumption on $B$ is needed.

\begin{theorem}[Generalized singular value estimation]\label{thm:gsve}
Let $U_x$ prepare a unit vector $x=\sum_j\alpha_jw_j$ in the row space of $M$, and let $\eta,\gamma\in(0,1)$. There is an algorithm that outputs $\tilde\theta$ such that, with $J$ drawn with probability $|\alpha_J|^2$, $|\tilde\theta-\theta_J|\le\eta$ except with probability $\gamma$. It uses one call to $U_x$ and
\[
O\Big(\frac{\kM}{\eta}\log\frac1\gamma\,\log\frac{\log(1/\gamma)}{\eta\gamma}\Big)
\]
queries to $A$ and $B$, and $O(\log\frac1\gamma\log\frac1\eta)$ ancilla qubits for the phase registers. Directions with $\mu_J=\infty$ ($B$ blind) give $\theta_J=0$, and directions with $\mu_J=0$ give $\theta_J=\pi/2$.
\end{theorem}
\begin{proof}[Proof idea]
Move the input into the invariant planes, where it is an equal mixture of the two walk eigenvectors, run $\ell=O(\log\frac1\gamma)$ coherent copies of constant-confidence phase estimation on the walk, and take the median. The copies share the input register, so in each eigenvector branch they are independent. The full proof is in Appendix~\ref{app:thm-gsve}.
\end{proof}

\begin{proposition}[Lower bound for estimation]\label{prop:gsvelower}
Let $\kM\ge\sqrt2$ and $\eta\le\pi/12$. Every algorithm that, for all pairs with effective condition number at most $\kM$ and an input $x$ that is a generalized direction, outputs $\tilde\theta$ with $|\tilde\theta-\theta|\le\eta$ with probability at least $2/3$, uses $\Omega\big(\sqrt{\kM^2-1}/\eta\big)$ queries to $A$, even if $B$ is known. Queries are to the block encodings of Section~\ref{sec:setting} with their inverses and controlled versions; the algorithm knows $\kM$ and must succeed on every pair.
\end{proposition}
\begin{proof}[Proof idea]
The hard family of Proposition~\ref{prop:lower} moves the first angle by $3\eta$ while the oracle moves by $O(\eta/\kM)$. The full proof is in Appendix~\ref{app:prop-gsvelower}.
\end{proof}

Together, Theorem~\ref{thm:gsve} and Proposition~\ref{prop:gsvelower} settle the cost of generalized singular value estimation at $\widetilde\Theta(\kM/\eta)$ for constant confidence and any $B$. The dependence on the failure probability is $\log\frac1\gamma$, not $\frac1\gamma$. Repeating the whole algorithm would not achieve this, because each run samples a new index $J$; the copies must share the input register. By comparison, the inversion route costs $\widetilde O(\kM^2/\eta)$ (Proposition~\ref{prop:inverse}), and methods for generalized eigenvalue problems need $B\succeq\beta I$~\cite{low2026mqsp,shao2020gep} or pay $\sqrt N$ in the dimension~\cite{rajchel2026gep}.

\begin{corollary}[Relative precision and infinite values]\label{cor:gsve}
Suppose every finite, nonzero $\mu_j$ lies in $[1/\Lambda',\Lambda]$ and let $L=\max(\Lambda,\Lambda')$. (i) With $\eta=\epsilon_r/(8L)$, the estimate $\tilde\mu=\cot\tilde\theta$ satisfies $|\log\tilde\mu-\log\mu_J|\le\epsilon_r$, at a cost of $\widetilde O(\kM L/\epsilon_r)$ queries. (ii) With $\eta<\pi/(8\Lambda)$, the test $\tilde\theta\le\eta$ decides whether $\mu_J=\infty$, that is, whether the direction is invisible to $B$.
\end{corollary}
\begin{proof}[Proof idea]
Direct computation. The full proof is in Appendix~\ref{app:cor-gsve}.
\end{proof}

\subsection{Application: discriminant analysis}\label{sec:lda}

The pair view also applies outside quantum information. In Fisher's linear discriminant analysis with fewer samples than features, the within-class scatter $S_w$ is singular. Existing quantum algorithms with cost bounds invert it after a cut-off or a regularization~\cite{cong2016lda,yu2023lda}. Appendix~\ref{app:lda} shows that the LDA/GSVD of Howland and Park~\cite{howland2004lda} is the pair transformation $\Pi_+R^+$ of $(H_b^*,H_w^*)$. In this regime its cosine filter has degree two (Lemma~\ref{lem:lda}), and it costs $\Ot(\kM/c_*)$ queries with no assumption on $S_w$ (Theorem~\ref{thm:lda}).

\subsection{Comparing two quantum states}\label{sec:states}

To apply QPSVT to states we need a pair whose generalized singular values encode $\rho$ and $\sigma$. Any factors with $F_\rho^*F_\rho=\rho$ and $F_\sigma^*F_\sigma=\sigma$ will do, since $\rho x=\mu^2\sigma x$ is the generalized singular value equation of $(F_\rho,F_\sigma)$.

\begin{lemma}[Factors from purifications~\cite{gilyen2020distributional,wang2024renyi}]\label{lem:factor}
Write $U_\rho|0\rangle|0\rangle=\sum_{a,e}\psi_{ae}|a\rangle|e\rangle$. The circuit that maps $|a\rangle|0\rangle_E|0\rangle_{E'}$ by a Hadamard transform on $E$, a copy $E\to E'$ and $U_\rho^\dagger$ on the first two registers, and then projects them onto $|00\rangle$, is a block encoding of $F_\rho=\psi^\dagger$ with normalization $\sqrt{d_E}$ and $F_\rho^*F_\rho=\rho$. It makes one query to $U_\rho^\dagger$.
\end{lemma}
\begin{proof}[Proof idea]
Follow the state through the circuit and read off the block. The full proof is in Appendix~\ref{app:lem-factor}.
\end{proof}

We stack the two factors into a pair. No square root or inverse of either state is formed.

\begin{lemma}[Exact reductions]\label{lem:reduce}
Let $c_i$ and $W$ come from the CS decomposition of $(F_\rho,F_\sigma)$, and $\mu_i=c_i/s_i$. Then (i) $D_{\max}(\rho\|\sigma)=2\log\mu_{\max}$, which is infinite exactly when $\mathrm{supp}\,\rho\not\subseteq\mathrm{supp}\,\sigma$; (ii) the Hilbert projective metric is $2\log(\mu_{\max}/\mu_{\min})$, where $\mu_{\min}$ is the smallest $\mu_i$ over all directions of $\mathrm{supp}(\rho+\sigma)$, including zeros, so that it is infinite exactly when the supports differ; and (iii) every maximal $f$-divergence is
\begin{equation}\label{eq:reduce}
\widehat D_g(\rho\|\sigma)=\mathrm{Tr}\big[(\rho+\sigma)\,Wh(C)W^*\big],\qquad h(c)=(1-c^2)\,g\!\left(\tfrac{c^2}{1-c^2}\right),
\end{equation}
where for singular $\sigma$ the right side is the natural extension of Eq.~\eqref{eq:maxf}.
\end{lemma}
\begin{proof}[Proof idea]
Write both states in one congruence with diagonal middle factors, then use that perspectives respect congruence. The full proof is in Appendix~\ref{app:lem-reduce}.
\end{proof}

Equation~\eqref{eq:reduce} splits estimation into two familiar tasks. QPSVT applies the even function $h$ to the cosines, and amplitude estimation~\cite{brassard2002amplitude} reads a trace against $\rho+\sigma$. The first task costs more when the angles come close to $0$ or $\pi/2$, that is, when $\Lambda$ or $\Lambda'$ is large.

\begin{lemma}[Degree of the cut-off target]\label{lem:degree}
Let $0<\theta_{\min}<\theta_{\max}<\pi/2$, $w=\min(\theta_{\min},\pi/2-\theta_{\max})$, and let $H(\theta)=h(\cos\theta)$ extend analytically to the complex $w/4$-neighbourhood of $I=[\theta_{\min}/2,(\theta_{\max}+\pi/2)/2]$, with $|H|\le K_0$ there. For every $\epsilon\in(0,1/2)$ there is an even polynomial $p$ of degree $O\big(w^{-1}\log^2(K_0/(w\epsilon))\big)$ with $|p(\cos\theta)-h(\cos\theta)|\le\epsilon$ on $[\theta_{\min},\theta_{\max}]$, $|p(\cos\theta)|\le\epsilon$ outside $I$, and $|p|\le K_0+\epsilon$ on $[-1,1]$.
\end{lemma}
\begin{proof}[Proof idea]
Multiply $H$ by a smooth bump that removes its singular ends, then truncate the cosine series (Fig.~\ref{fig:cutoff}). The full proof is in Appendix~\ref{app:lem-degree}.
\end{proof}

Algorithm~\ref{alg:states} turns Lemma~\ref{lem:reduce} into an estimator by one call to Algorithm~\ref{alg:qpsvt} on the stacked factors.

\begin{algorithm}[!htbp]
\caption{Estimating $\widehat D_g(\rho\|\sigma)$, $D_{\max}$ or $Q_\alpha$ from purified access}\label{alg:states}
\begin{algorithmic}[1]
\Require purifications $U_\rho,U_\sigma$ on $\mathbb{C}^d\otimes\mathbb{C}^{d_E}$ with inverses and controlled versions; $g$ (for $Q_\alpha$: $g(t)=t^\alpha$); bounds $\kappa_{\rm eff}$, $\Lambda$, $\Lambda'$; accuracy $\epsilon$
\Ensure an estimate of $\widehat D_g(\rho\|\sigma)$ to additive error $\epsilon$ with probability $\ge2/3$; $\sigma$ may be singular
\Statex \textit{Classical preprocessing (no queries)}
\State $h(c)\gets(1-c^2)\,g\big(c^2/(1-c^2)\big)$ \Comment{Eq.~\eqref{eq:reduce}}
\State $[\theta_{\min},\theta_{\max}]\gets[\arctan\frac1\Lambda,\ \frac\pi2-\arctan\frac1{\Lambda'}]$ \Comment{window of possible angles}
\State $p\gets$ even cut-off of $h$ on the window, accuracy $\frac\epsilon4$, divided by $1+\epsilon$ \Comment{Lemma~\ref{lem:degree}}
\Statex \textit{Quantum circuit}
\State $U_{F_\rho},U_{F_\sigma}\gets$ factor block encodings from $U_\rho^\dagger,U_\sigma^\dagger$ \Comment{Lemma~\ref{lem:factor}; 1 query each}
\State $U_M\gets$ block encoding of $[F_\rho;F_\sigma]/\sqrt{2d_E}$ \Comment{$\sigma^+_{\min}\ge1/\kappa_{\rm eff}$}
\State $U_E\gets$ Algorithm~\ref{alg:qpsvt} on $U_M$ with $f=p$ (even) \Comment{$E\approx Wp(C)W^*$; $\Ot(\kappa_{\rm eff}\deg p)$ queries}
\For{$\tau\in\{\rho,\sigma\}$}
\State $t_\tau\gets$ estimate of $\mathrm{Tr}[\tau E]$ by a Hadamard test and amplitude estimation \Comment{$O(\frac1\epsilon)$ uses}
\EndFor
\State \Return $(1+\epsilon)(t_\rho+t_\sigma)$ \Comment{$\approx\mathrm{Tr}[(\rho+\sigma)Wh(C)W^*]$}
\Statex
\Statex \textbf{Variants.} $D_{\max}$: replace $p$ by a smoothed step at $c=1/\sqrt2$ after rescaling $F_\sigma\to\tau F_\sigma$ and bisect over $\tau$ (Proposition~\ref{prop:dmaxub}). Hilbert metric: the same for $\mu_{\max}$ and for $\mu_{\min}$. \textbf{Cost.} $\Ot\big(\kappa_{\rm eff}(\Lambda+\Lambda')/\epsilon\big)$ queries (Theorem~\ref{thm:states}); no inverse or square root of $\rho$ or $\sigma$ is formed.
\end{algorithmic}
\end{algorithm}

\begin{theorem}[Estimator]\label{thm:states}
For $g(t)=t^\alpha$ with $0<\alpha<1$, the geometric R\'enyi quasi-entropy $Q_\alpha(\rho\|\sigma)$ can be estimated to additive error $\epsilon$ with
\[
\Ot\big(\kappa_{\rm eff}\,(\Lambda+\Lambda')/\epsilon\big)
\]
queries to $U_\rho$, $U_\sigma$ and their inverses, where $\Ot$ hides factors polylogarithmic in $1/\epsilon$ and $\Lambda+\Lambda'$ (the cut-off degree contributes $\log^2$ and Algorithm~\ref{alg:qpsvt} one more logarithm). Neither invertibility of $\sigma$ nor $\mathrm{supp}\,\rho\subseteq\mathrm{supp}\,\sigma$ is needed.
\end{theorem}
\begin{proof}[Proof idea]
Bound the window of angles, approximate $h$ on it, run the even QPSVT on the stacked factors, and estimate a trace. The full proof is in Appendix~\ref{app:thm-states}.
\end{proof}

\begin{figure}[!htbp]
\centering
\includegraphics{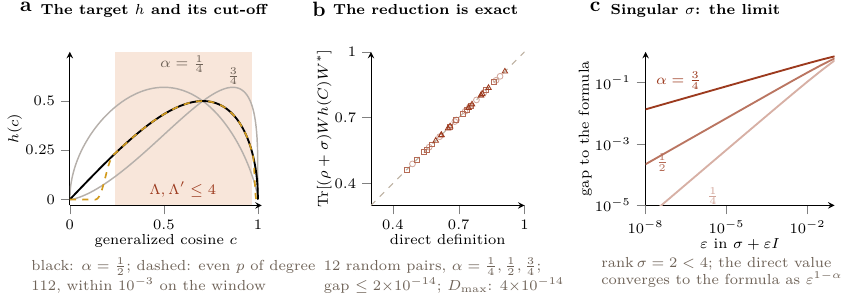}
\caption{Quantum states. (a) The targets $h$ of Eq.~\eqref{eq:reduce} for $\alpha=\frac14,\frac12,\frac34$, and the degree-112 cut-off polynomial of Lemma~\ref{lem:degree} (dashed), accurate to $10^{-3}$ on the window of possible cosines (shaded). (b) On 12 random pairs the trace formula matches the definition to $2\times10^{-14}$. (c) For singular $\sigma$, the definition at $\sigma+\varepsilon I$ converges to it as $\varepsilon^{1-\alpha}$.}
\label{fig:states}
\end{figure}

\begin{corollary}[Low-rank states]\label{cor:lowrank}
For $n$-qubit states of rank at most $r$, purified on $\lceil\log_2r\rceil$ qubits, with $\lambda^+_{\min}(\rho+\sigma)\ge1/(\kappa r)$ and $\Lambda,\Lambda'\le\Lambda_0$, the cost is $\Ot(r\sqrt\kappa\,\Lambda_0/\epsilon)$, independent of $2^n$.
\end{corollary}
\begin{proof}
Since $d_E\le2r$,
\[
\kappa_{\rm eff}^2=\frac{2d_E}{\lambda^+_{\min}(\rho+\sigma)}\le4r^2\kappa ,
\]
and Theorem~\ref{thm:states} gives the bound.
\end{proof}

An inversion-based method must first make a rank-$r$ state invertible, for instance by mixing in $\delta I/2^n$. It then pays condition numbers of at least $2^n(1-\delta)/(r\delta)$.

\begin{proposition}[Deciding $D_{\max}$]\label{prop:dmaxub}
If every generalized direction with $\mu_i>\tau$ carries weight at least $w$ in $\rho+\sigma$, deciding whether $\mu_{\max}\ge\tau e^{\delta}$ or $\mu_{\max}\le\tau e^{-\delta}$ takes, for any accuracy $\epsilon<w/2$ of the step polynomial, $\Ot\big(\kappa_{\rm eff}\max(\tau,1/\tau)\,\delta^{-1}w^{-1/2}\big)$ queries. The step polynomial is taken as $p=s^2$ with $s$ even, so that $\mathrm{Tr}[(\rho+\sigma)E]$ is a success probability.
\end{proposition}
\begin{proof}[Proof idea]
Move the threshold to $\mu=1$, apply a step there, and decide by amplitude estimation. The full proof is in Appendix~\ref{app:prop-dmaxub}.
\end{proof}

\subsection{Removing the dependence on the purification}\label{sec:dimfree}

The parameter $\kappa_{\rm eff}$ contains the dimension $d_E$ of the purifying register, because the factor of Lemma~\ref{lem:factor} carries normalization $\sqrt{d_E}$. Corollary~\ref{cor:lowrank} therefore assumes a purification on about $\log_2r$ qubits. A state prepared by an $n$-qubit circuit has $d_E=2^n$, and then $\kappa_{\rm eff}\ge2^{n/2}$ even for rank one. A different factor removes $d_E$ altogether.

Let $\lambda_*$ be a lower bound on every nonzero eigenvalue of $\rho$ and of $\sigma$, and $\lambda_+=\lambda^+_{\min}(\rho+\sigma)$.

\begin{lemma}[Square-root factor]\label{lem:sqrtfactor}
For every $\delta\in(0,\frac12)$ there is an odd real polynomial $p$ of degree $O\big(\lambda_*^{-1}\log^2\frac1{\lambda_*\delta}\big)$ with $|p|\le1$ on $[-1,1]$ and
\[
(1-\delta)\,\tfrac12\sqrt x\ \le\ p(x)\ \le\ (1+\delta)\,\tfrac12\sqrt x\qquad(\lambda_*\le x\le1).
\]
The factor $F_\rho=2p(\rho)$ is Hermitian, has the same kernel as $\rho$, and $\rho'=F_\rho^*F_\rho$ satisfies $(1-\delta)^2\rho\le\rho'\le(1+\delta)^2\rho$. A block encoding of $p(\rho)$ uses $O(\deg p)$ queries to $U_\rho$ and $U_\rho^\dagger$, and none of them depends on $d_E$.
\end{lemma}
\begin{proof}[Proof idea]
Approximate a smooth odd version of $\sqrt x$, then use functional calculus on $\rho$. The full proof is in Appendix~\ref{app:lem-sqrtfactor}.
\end{proof}

\begin{lemma}[Stability]\label{lem:stab}
If $(1-\delta)^2\rho\le\rho'\le(1+\delta)^2\rho$ and $(1-\delta)^2\sigma\le\sigma'\le(1+\delta)^2\sigma$, then
\[
|Q_\alpha(\rho'\|\sigma')-Q_\alpha(\rho\|\sigma)|\le3\delta\,Q_\alpha(\rho\|\sigma),\qquad |D_{\max}(\rho'\|\sigma')-D_{\max}(\rho\|\sigma)|\le5\delta ,
\]
and the Hilbert projective metric changes by at most $10\delta$.
\end{lemma}
\begin{proof}[Proof idea]
Direct computation. The full proof is in Appendix~\ref{app:lem-stab}.
\end{proof}

\begin{theorem}[Purification-independent estimator]\label{thm:dimfree}
For $g(t)=t^\alpha$ with $0<\alpha<1$, $Q_\alpha(\rho\|\sigma)$ can be estimated to additive error $\epsilon$ with
\[
\Ot\Big(\frac{\Lambda+\Lambda'}{\lambda_*\sqrt{\lambda_+}\;\epsilon}\Big)
\]
queries, with no dependence on $d_E$ or on the number of qubits. Together with Theorem~\ref{thm:states}, the cost is $\Ot\big(\min\{\sqrt{d_E},\,\lambda_*^{-1}\}\cdot(\Lambda+\Lambda')/(\sqrt{\lambda_+}\,\epsilon)\big)$; $\sigma$ may be singular, and the same holds for $D_{\max}$ and the Hilbert metric.
\end{theorem}
\begin{proof}[Proof idea]
Run Algorithm~\ref{alg:states} on the square-root factors instead of the purification factors, and pay for the change of pair with Lemma~\ref{lem:stab}. The full proof is in Appendix~\ref{app:thm-dimfree}.
\end{proof}

\begin{corollary}[Circuit-prepared states]\label{cor:circuit}
For $n$-qubit states prepared by circuits, so that $d_E=2^n$, of rank at most $r$, with every nonzero eigenvalue at least $1/(\kappa r)$, $\lambda_+\ge1/(\kappa r)$ and $\Lambda,\Lambda'\le\Lambda_0$, the cost is $\Ot\big((\kappa r)^{3/2}\Lambda_0/\epsilon\big)$, polynomial in $r$ and independent of $n$; the purification route of Theorem~\ref{thm:states} costs $\Ot(2^{n/2}\sqrt{\kappa r}\,\Lambda_0/\epsilon)$.
\end{corollary}
\begin{proof}
Insert $\lambda_*\ge1/(\kappa r)$ and $\lambda_+\ge1/(\kappa r)$ into Theorem~\ref{thm:dimfree}, and $d_E=2^n$ into Theorem~\ref{thm:states}.
\end{proof}

\subsection{Lower bounds for quantum states}\label{sec:lower}

The factor $\kappa_{\rm eff}$ is not an artifact of the method.

\begin{theorem}[Tightness]\label{thm:tight}
Queries are to purifications $U_\rho,U_\sigma$ with their inverses and controlled versions (Section~\ref{sec:setting}); the algorithm knows $\kappa$, $\Lambda$ and $\Lambda'$, and must succeed with probability $2/3$ on every pair of the family.
\begin{enumerate}
\item[(i)] For every $\alpha\in(0,1)$, $\kappa\ge4$ and $\epsilon\le(1-\alpha)/34$ there are qubit states with $d_E=2$, $\kappa_{\rm eff}\le\kappa$, $\Lambda<2$ and $\Lambda'=1$ for which estimating $Q_\alpha(\rho\|\sigma)$ to additive error $\epsilon$ with probability $2/3$ needs $\Omega((1-\alpha)\kappa/\epsilon)$ queries.
\item[(ii)] For every $\kappa\ge6$, $\Lambda\ge1$ and $\delta<1/4$ there are qubit states with $\kappa_{\rm eff}\le\kappa$ and $\mu_{\max}\ge\Lambda$ for which estimating $D_{\max}(\rho\|\sigma)$ to additive error $\delta$ needs $\Omega(\kappa/\delta)$ queries, even with $\sigma$ known.
\item[(iii)] For every $\alpha\in(\frac12,1)$, $\Lambda$ with $\Lambda^{2\alpha}\ge4$ and $\epsilon\le(1-\alpha)\Lambda^{2\alpha-2}/24$ there are commuting qubit states with $\kappa_{\rm eff}\le2\sqrt2$, $\Lambda'\le\sqrt2$ and $\mu_{\max}\le\Lambda$ for which estimating $Q_\alpha(\rho\|\sigma)$ to additive error $\epsilon$ needs $\Omega\big((1-\alpha)\Lambda^{2\alpha-1}/\epsilon\big)$ queries, even with $\rho$ known. By $Q_\alpha(\rho\|\sigma)=Q_{1-\alpha}(\sigma\|\rho)$, the same holds for $\alpha\in(0,\frac12)$ with $\Lambda'^{\,1-2\alpha}$ in place of $\Lambda^{2\alpha-1}$.
\end{enumerate}
\end{theorem}
\begin{proof}[Proof idea]
A one-parameter family of qubit pairs whose quantity changes fast while the oracles move slowly (Fig.~\ref{fig:limits}a). The full proof is in Appendix~\ref{app:thm-tight}.
\end{proof}

Parts~(i) and~(ii) share one idea, drawn in Fig.~\ref{fig:limits}(a). Take $\rho$ pure and $\sigma$ nearly pure, with weight $\zeta=4/\kappa^2$ outside its main direction, and rotate $\sigma$ by a small angle. Near a rotation of $\sqrt\zeta$, an angle change of order $\epsilon\sqrt\zeta$ moves the quantity by order $\epsilon$, while the purifications move by no more than the angle. At $\zeta=0$ the quantity jumps; this discontinuity is why conditioning must enter.

So Theorem~\ref{thm:states} is optimal in $\kappa_{\rm eff}$ and $\epsilon$, up to logarithms, when $\Lambda$, $\Lambda'$ and $1/(1-\alpha)$ are bounded. Part~(iii) shows that a polynomial dependence on $\Lambda$ is also unavoidable for $\alpha\ne\frac12$, though only at small $\epsilon$. At larger $\epsilon$ the dependence on $\Lambda$ is a trade-off: $h$ is H\"older continuous and vanishes at $c=0$ and $c=1$, so a uniform approximation of degree $\mathrm{poly}(1/\epsilon)$ gives a $\Lambda$-free bound with a worse dependence on $\epsilon$. The hard instances have $d_E=2$. For large $d_E$, Theorem~\ref{thm:dimfree} caps the cost at $\Ot\big((\Lambda+\Lambda')/(\lambda_*\sqrt{\lambda_+}\epsilon)\big)$; whether $\Ot\big((\Lambda+\Lambda')/(\sqrt{\lambda_+}\epsilon)\big)$ is reachable for every $d_E$ is open.

No efficient classical algorithm can replace these estimators, even for one-qubit states, unless $\mathsf{BPP}=\mathsf{BQP}$.

\begin{proposition}[BQP-completeness]\label{prop:bqp}
Given circuits that prepare purifications of one-qubit states $\rho$ and $\sigma$, deciding whether $D_{\max}(\rho\|\sigma)\ge0.84$ or $D_{\max}(\rho\|\sigma)\le0.52$ is $\mathsf{BQP}$-complete, and so is deciding whether $Q_{1/2}(\rho\|\sigma)\le0.95$ or $Q_{1/2}(\rho\|\sigma)\ge0.98$. This holds already for instances with $\lambda_*,\lambda_+\ge\frac14$ and $\Lambda,\Lambda'\le\sqrt3$.
\end{proposition}
\begin{proof}
\emph{Strategy}\emph{:} copy the output bit of a $\mathsf{BQP}$ circuit into a fresh qubit, whose state is then diagonal and records the acceptance probability.
\pstep{membership} With $\lambda_*,\lambda_+,\Lambda,\Lambda'$ bounded by constants and constant precision, Theorem~\ref{thm:dimfree} and its $D_{\max}$ variant use a constant number of queries and polynomially many gates.
\pstep{the instance} Let $C$ accept with probability $p\ge\frac23$ or $p\le\frac13$. With probability $\frac12$ run $C$ and copy its output qubit into a fresh qubit by a CNOT, and otherwise set the fresh qubit to a uniformly random bit. The fresh qubit is in the state $\rho=\mathrm{diag}(1-p',p')$ with $p'=\frac14+\frac p2\in[\frac14,\frac34]$, and we take $\sigma=\mathrm{diag}(\frac34,\frac14)$.
\pstep{the values separate} For commuting states, $D_{\max}=\log\max\{\frac43(1-p'),4p'\}$ and $Q_{1/2}=\sqrt{\frac34(1-p')}+\sqrt{\frac14p'}$. The first increases and the second decreases on $[\frac14,\frac34]$. At $p=\frac23$ they equal $0.847$ and $0.941$, and at $p=\frac13$ they equal $0.511$ and $0.984$.
\pstep{parameters} The eigenvalues of $\rho$ and $\sigma$ are at least $\frac14$, those of $\rho+\sigma$ at least $\frac12$, and $\mu_i^2\in\{\frac43(1-p'),4p'\}\subseteq[\frac13,3]$.
\end{proof}

The reduction is elementary. We state it to rule out dequantization: for inputs given as circuits, classical sampling methods~\cite{tang2019quantum,chia2020sampling} cannot match these estimators unless $\mathsf{BPP}=\mathsf{BQP}$. Bao \emph{et al.} prove the analogue for power-mean divergences~\cite{bao2026powermean}.

Theorem~\ref{thm:dimfree}, like every algorithm built from copies through the samplizer, uses the states only through block encodings of $\rho$ and $\sigma$. For $D_{\max}$ this weaker access provably costs more.

\begin{proposition}[Block encodings versus purifications]\label{prop:access}
For every $\lambda\le\frac19$, $\Lambda\ge1.1$ and $\delta<\frac14$ there are pairs of three-level states with $\lambda_+\in[\lambda,2.2\lambda]$ and $\mu_{\max}\in[\Lambda,1.5\Lambda]$ such that estimating $D_{\max}(\rho\|\sigma)$ to error $\delta$ with probability $2/3$ needs at least $1/(23\,\delta\lambda)$ queries to block encodings of $\rho$, even with $\sigma$ known. On the same instances, purification access needs only $\widetilde\Theta\big(1/(\sqrt{\lambda}\,\delta)\big)$ queries.
\end{proposition}
\begin{proof}
\emph{Strategy}\emph{:} an eigenvalue $t$ appears in a block encoding as an amplitude of size $t$, but in a purification as an amplitude of size $\sqrt t$.
\pstep{the instances} Let $s=\lambda/(1+\Lambda^2)$, $t=\Lambda^2s$ and $t'=te^{3\delta}$, and set $\sigma=\mathrm{diag}(\frac{1-s}2,\frac{1-s}2,s)$, $\rho_0=\mathrm{diag}(\frac12,\frac12-t,t)$ and $\rho_1=\mathrm{diag}(\frac12,\frac12-t',t')$. Since $s<0.051$ and $\Lambda^2\ge1.21>1/(1-s)$, the largest ratio $\rho_i/\sigma_i$ is the third, so $D_{\max}(\rho_k\|\sigma)=\log(t/s)$ and $\log(t'/s)$, which differ by $3\delta$; an estimate within $\delta$ tells the two apart. Also $\lambda_+=t+s=\lambda$ for $\rho_0$, at most $e^{3\delta}\lambda<2.2\lambda$ for $\rho_1$, and $\mu_{\max}=\Lambda$ and $\Lambda e^{3\delta/2}<1.5\Lambda$.
\pstep{close block encodings} Block-encode $\mathrm{diag}(x_1,x_2,x_3)$ by the direct sum of the rotations $R(x)=\begin{pmatrix}x&-\sqrt{1-x^2}\\\sqrt{1-x^2}&x\end{pmatrix}$ on one ancilla. With $x=\cos\theta$, $\|R(x)-R(x')\|=2\sin\frac{|\theta-\theta'|}2\le|x-x'|\max_y(1-y^2)^{-1/2}$. Only $x_2$ and $x_3$ change, each by $t'-t\le(e^{3\delta}-1)t\le6.35\,\delta t$, and they stay in $[0.26,0.5]$ and $[0,0.24]$, where $(1-y^2)^{-1/2}\le1.155$. Hence $\|U_0-U_1\|\le7.35\,\delta t$.
\pstep{hybrid argument} $T$ queries, controlled or inverted, move the final state by at most $T\|U_0-U_1\|$, and success $2/3$ needs a distance of at least $\frac13$. So $T\ge1/(22.1\,\delta t)\ge1/(23\,\delta\lambda)$, since $t<\lambda$.
\pstep{purifications} With $\sigma$ known, $t$ is the probability of the third basis state in the purification $\sum_i\sqrt{\rho_i}\,|ii\rangle$, so amplitude estimation finds $t$ to relative error $\delta/3$ with $O(1/(\sqrt t\,\delta))$ queries. Conversely, the purifications of $\rho_0$ and $\rho_1$ differ by at most $\sqrt{t'}-\sqrt t+O(t'-t)=O(\delta\sqrt\lambda)$, so the hybrid argument gives $\Omega(1/(\sqrt\lambda\,\delta))$.
\end{proof}

So for $D_{\max}$, no method that uses only block encodings, square-root factors and samplized algorithms included, can reach the $\lambda_+^{-1/2}$ scaling of purifications (Fig.~\ref{fig:limits}c). For $Q_\alpha$ with additive error the question stays open: changing a small eigenvalue by a factor $1+\delta$ moves $Q_\alpha$ by only $O(\lambda\delta)$. On these instances $w=\lambda$, so the cost $1/(\lambda\delta)$ of Proposition~\ref{prop:dmaxub} exceeds what purifications need but matches what block encodings need.

\subsection{Copies instead of purifications}\label{sec:copies}

Experiments often provide copies of the states rather than circuits. Wang and Zhang's samplizer~\cite{wang2024samplizer} turns $Q$ queries to a block encoding of $\rho/2$ into $\widetilde O(Q^2/\xi)$ copies of $\rho$, at diamond-norm error $\xi$. Liu \emph{et al.} used it for geometric R\'enyi divergences of full-rank states, with $\mathrm{poly}(\kappa_\rho,\kappa_\sigma)\,\widetilde O(1/\epsilon^3)$ copies and a lower bound $\Omega(1/\epsilon^2)$ at constant conditioning~\cite{liu2025geomean}. Full rank forces $\kappa_\rho,\kappa_\sigma\ge d$, so these bounds grow with the dimension. Theorem~\ref{thm:dimfree} uses only block encodings, so it can be samplized, and the lower bounds of Theorem~\ref{thm:tight} carry over to copies.

\begin{lemma}[From oracle distance to copies]\label{lem:copylower}
Let two hypotheses give states $\tau_0,\tau_1$ with purifications $|a\rangle,|b\rangle$ such that $|\langle a|b\rangle|\ge\cos\Delta$ for some $\Delta\in[0,\pi/2]$. Any procedure that tells the hypotheses apart with probability at least $2/3$ from $n$ copies needs $n\ge1/(9\Delta^2)$.
\end{lemma}
\begin{proof}[Proof idea]
Uhlmann's theorem, multiplicativity of fidelity and the Helstrom bound. The full proof is in Appendix~\ref{app:lem-copylower}.
\end{proof}

\begin{theorem}[Copy complexity]\label{thm:copies}
Let $\rho$ and $\sigma$ be given by independent copies, and let $\lambda_*$ and $\lambda_+$ be as in Section~\ref{sec:dimfree}.
\begin{enumerate}
\item[(i)] For $0<\alpha<1$, $Q_\alpha(\rho\|\sigma)$ can be estimated to additive error $\epsilon$ with probability $2/3$ from
\[
\widetilde O\Big(\frac{(\Lambda+\Lambda')^2}{\lambda_*^2\,\lambda_+\,\epsilon^3}\Big)
\]
copies. The bound does not depend on the ambient dimension, only on the ranks through $\lambda_*$ and $\lambda_+$; $\sigma$ may be singular and the supports may differ.
\item[(ii)] For every $\alpha\in(0,1)$, $\zeta\le\frac14$ and $\epsilon\le(1-\alpha)/34$ there are qubit states with $\lambda_*=\zeta\le\lambda_+\le4\zeta$, $\Lambda<2$ and $\Lambda'=1$ for which estimating $Q_\alpha(\rho\|\sigma)$ to error $\epsilon$ needs at least $(1-\alpha)^2/(5300\,\lambda_+\epsilon^2)$ copies of $\sigma$, even with $\rho$ known.
\item[(iii)] For every $\lambda\le\frac19$, $\Lambda\ge1$ and $\delta<\frac14$ there are pairs of qubit states with $\lambda_+\in[\lambda,2.2\lambda]$ and $\mu_{\max}\in[\Lambda,1.5\Lambda]$ for which estimating $D_{\max}(\rho\|\sigma)$ to error $\delta$ needs at least $1/(81\,\delta^2\lambda)$ copies of $\rho$, even with $\sigma$ known.
\item[(iv)] Under the conditions of Theorem~\ref{thm:tight}(iii), estimating $Q_\alpha$ needs at least $(1-\alpha)^2\Lambda^{4\alpha-2}/(1296\,\epsilon^2)$ copies of $\sigma$; for $\alpha<\frac12$ the same holds with $\Lambda'^{\,2-4\alpha}$ and copies of $\rho$.
\end{enumerate}
\end{theorem}
\begin{proof}[Proof idea]
Samplize the purification-independent estimator for (i), and feed the hard families of Theorem~\ref{thm:tight} into Lemma~\ref{lem:copylower} for (ii)--(iv). The full proof is in Appendix~\ref{app:thm-copies}.
\end{proof}

With copies, conditioning enters as $1/\lambda_+$, the square of the query-model $\kappa_{\rm eff}\propto\lambda_+^{-1/2}$. Parts (ii) and (iii) show that this factor is necessary; the further factors $(\Lambda+\Lambda')^2/(\lambda_*^2\epsilon)$ of part (i) are not known to be. For full-rank states $\lambda_*,\lambda_+\le2/d$, so the gain over Ref.~\cite{liu2025geomean} is for low-rank and singular states.

\begin{figure}[!htbp]
\centering
\includegraphics[width=\linewidth]{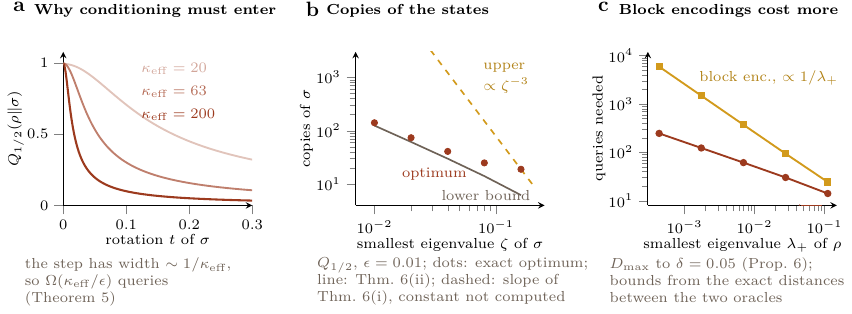}
\caption{Limits. (a) Theorem~\ref{thm:tight}: $Q_{1/2}$ changes over a rotation of width about $1/\kappa_{\rm eff}$, so $\Omega(\kappa_{\rm eff}/\epsilon)$ queries are needed. (b) Theorem~\ref{thm:copies}: exact optimal copy counts (dots) approach the lower bound (line); the upper bound of part~(i) grows as $\zeta^{-3}$ (dashed, slope only). (c) Proposition~\ref{prop:access}: block encodings need $\propto1/\lambda_+$ queries, purifications $\propto1/\sqrt{\lambda_+}$.}
\label{fig:limits}
\end{figure}

The lower bounds are close to the truth on their instances. We computed the optimal success probability exactly, by splitting $\sigma^{\otimes n}$ into spin-$j$ blocks. On the family of part (ii), at $\alpha=\frac12$ and $\epsilon=0.01$, the optimal number of copies times $\zeta$ falls from $3.0$ to $1.4$ as $\zeta$ goes from $0.16$ to $0.01$; at $\zeta=0.01$ it is within a factor $1.13$ of Lemma~\ref{lem:copylower} (Fig.~\ref{fig:limits}b). On the family of part (iii) the optimum is $38/\lambda_+$ at $\delta=0.05$, a factor $7.8$ above the bound (Table~\ref{tab:checks}). The upper bound is not tight: on the family of part (ii) it is $\widetilde O(\zeta^{-3}\epsilon^{-3})$, against $\Omega(\zeta^{-1}\epsilon^{-2})$. Closing this gap is open problem (v) in Section~\ref{sec:discussion}.

\paragraph{An exponential separation on quantum data.} The copy bound of Theorem~\ref{thm:copies}(i) does not depend on the dimension. Strategies that never let copies of $\rho$ and copies of $\sigma$ interact cannot match this. Such strategies include every protocol that measures one copy at a time, adaptively or not, followed by classical post-processing, as well as separate tomography of the two states and randomized-measurement or classical-shadow methods. The next proposition makes this precise by reduction from distributed inner-product estimation~\cite{anshu2022distributed}.

\begin{proposition}[Coherent versus separate access]\label{prop:sep}
Let $\rho=|\psi\rangle\langle\psi|$ and $\sigma=|\phi\rangle\langle\phi|$ be pure states on $\mathbb{C}^d$, given by independent copies, with either $\psi=\phi$ or $|\langle\psi|\phi\rangle|\le\frac12$. Fix $\alpha\in(0,1)$.
\begin{enumerate}
\item[(i)] If $\psi=\phi$, then $Q_\alpha(\rho\|\sigma)=1$ and $D_{\max}(\rho\|\sigma)=0$. Otherwise $Q_\alpha(\rho\|\sigma)=0$ and $D_{\max}(\rho\|\sigma)=\infty$. In both cases $\lambda_*=1$, $\lambda_+\ge\frac12$ and $\Lambda=\Lambda'=1$.
\item[(ii)] The estimator of Theorem~\ref{thm:copies}(i), run with error $\epsilon=\frac14$, decides which case holds with probability $2/3$ from $O(1)$ copies, independent of $d$.
\item[(iii)] Any protocol in which every operation acts either on copies of $\rho$ alone or on copies of $\sigma$ alone, coordinated by classical communication, needs $\Omega(\sqrt d)$ copies to estimate $Q_\alpha(\rho\|\sigma)$ to error $\frac14$ with probability $2/3$, or to decide whether $D_{\max}(\rho\|\sigma)$ or the Hilbert projective metric is finite. This holds even when operations on many copies of one state at once are allowed. For $n$ qubits, $\sqrt d=2^{n/2}$.
\end{enumerate}
\end{proposition}
\begin{proof}
(i) If $\psi=\phi$, then $\rho=\sigma$, so every generalized eigenvalue equals $1$, $Q_\alpha=1$, $D_{\max}=0$ and $\rho+\sigma=2\rho$ has $\lambda_+=2$. If $\psi\neq\phi$, then $\rho+\sigma$ has rank two. Its support contains a unit vector orthogonal to $\phi$, on which $\sigma$ vanishes and $\rho$ does not, and a unit vector orthogonal to $\psi$, on which the reverse holds. So the generalized eigenvalues of the pair are $\infty$ and $0$ only. The maximal divergences give weight zero to both for $0<\alpha<1$, so $Q_\alpha=0$, while $\mu_{\max}=\infty$ gives $D_{\max}=\infty$ and an infinite Hilbert metric. The nonzero eigenvalues of $\rho+\sigma$ are $1\pm|\langle\psi|\phi\rangle|$, so $\lambda_+=1-|\langle\psi|\phi\rangle|\ge\frac12$. The nonzero eigenvalues of $\rho$ and $\sigma$ equal $1$, so $\lambda_*=1$. There is no finite nonzero $\mu_i$, so $\Lambda=\Lambda'=1$.
(ii) By (i), the bound of Theorem~\ref{thm:copies}(i) is $\widetilde O\big(4/(\frac12\cdot4^{-3})\big)=O(1)$ copies, and an estimate within $\frac14$ of $Q_\alpha\in\{0,1\}$ identifies the case.
(iii) Consider the decisional problem of Ref.~\cite{anshu2022distributed}. Alice holds copies of a Haar-random $\psi$, and Bob holds copies of either the same $\psi$ or an independent Haar-random $\phi$. Anshu, Landau and Liu show that any protocol of local operations and classical communication, with multi-copy operations allowed on each side, needs $\Omega(\sqrt d)$ copies to decide which case holds with probability $2/3$~\cite[Theorem~4]{anshu2022distributed}. For independent Haar-random states, $\Pr[|\langle\psi|\phi\rangle|^2>\frac14]=(\frac34)^{d-1}$. So, except with probability $(\frac34)^{d-1}$, the instance satisfies the promise of the proposition. By (i), a protocol of the stated form that solves any of the three tasks therefore solves the decisional problem with success probability $2/3-(\frac34)^{d-1}$. Constant-factor repetition restores $2/3$ for $d\ge16$, and smaller $d$ is absorbed in the constant.
\end{proof}

Proposition~\ref{prop:sep} is a separation between coherent and separate access to two quantum states. It is not a separation from other coherent algorithms: on these instances a swap test also succeeds with $O(1)$ copies. What it shows is that the measures our estimators compute are, in the worst case, exponentially cheaper to estimate with a quantum processor that holds copies of both states than with any experiment that measures them separately and computes classically. This includes every method based on tomography or classical shadows. Theorem~\ref{thm:copies}(i) attains the coherent side for all states with $\lambda_*$, $\lambda_+$, $\Lambda$ and $\Lambda'$ bounded, singular and mixed pairs included, not only for the pure instances used here. Exact values of $Q_{1/2}$, $D_{\max}$ and $\lambda_+$ on random instances with $d=4$ to $256$ agree with part~(i) (Appendix~\ref{app:repro}). Distributed inner-product estimation is a known example of separations of this kind between learning with and without quantum memory~\cite{chen2022exponential}.

\section{Numerical validation and diagnostic tasks on quantum data}\label{sec:results}\label{sec:experiments}

All checks are exact matrix computations or exact simulations of outcome distributions, regenerated from fixed seeds. Table~\ref{tab:checks} lists them, with the figures that show them.

\begin{table}[!htbp]
\caption{Numerical checks of the results of Section~\ref{sec:methods}. ``Blur pair'': a $64\times64$ Gaussian blur $A$ with $\kappa(A)\approx4.5\times10^{16}$ and a rank-63 difference operator $B$, so that $AB^{-1}$ does not exist, while $\kM=3.41$.}
\label{tab:checks}
\centering\small
\setlength{\tabcolsep}{4pt}
\begin{tabular}{@{}L{0.30\textwidth}L{0.40\textwidth}L{0.22\textwidth}@{}}
\toprule
Result & Check & Outcome\\
\midrule
Lemma~\ref{lem:angles} (angles) & singular values of $\Pitop P$ vs $c_i$, blur pair & $2\times10^{-15}$\\
Lemma~\ref{lem:jordan} (planes) & walk eigenphases vs $2\arccos c_i$, 36 planes & $6\times10^{-15}$ (Fig.~\ref{fig:step2}b)\\
Lemmas~\ref{lem:qsvt}, \ref{lem:even} (sequences) & entries of the $22\times22$ sequence vs $P_\psi(c_i)$ & $10^{-14}$ (Fig.~\ref{fig:step2}c)\\
Theorem~\ref{thm:main} (phases) & sequence vs $Uf(C)W^*$, degree 151 & $10^{-7}$\\
Theorem~\ref{thm:main} (circuit) & Qiskit circuit vs matrix algorithm, 5 qubits & $10^{-10}$\\
Theorem~\ref{thm:main} (map-back) & $\widetilde Q$ at accuracy $\epsilon/4$, random $F$ with error $\epsilon/8$, both parities & within $\epsilon/8+\epsilon/2$\\
Theorem~\ref{thm:robust} (robustness) & 300 random pairs, a third rank-deficient, $\eta\le1/(4\kM)$, $d\le40$ & $\|\widetilde P-P\|\le0.89\kM\eta$, $\|\widetilde Q-Q\|\le1.00\kM\eta$, output within bound; hard instance $=d\kM\eta$\\
Lemma~\ref{lem:threshold} (reflection) & degree $D$ at error $10^{-5}$, six pairs & $D\approx36.4\,\kM$ (Fig.~\ref{fig:buys}b)\\
Lemmas~\ref{lem:err}, \ref{lem:leak} (errors) & full ancilla stack, $k\le60$ uses & below $k\delta$ (Fig.~\ref{fig:step3}c)\\
Theorem~\ref{thm:gsve} (estimation) & singular $B$, 7-bit phase estimation & 98\% within $\eta$ (Fig.~\ref{fig:buys}d)\\
Theorem~\ref{thm:gsve} (confidence) & median of $\ell$ copies, $T=192$, worst of 800 phases & failure $1.6\times10^{-2}$ ($\ell=1$), $1.2\times10^{-7}$ ($\ell=9$), $2.5\times10^{-11}$ ($\ell=15$)\\
Proposition~\ref{prop:gsvelower} (optimality) & cost over lower bound, $\kM=3,10,30$ & independent of $\kM$ (Fig.~\ref{fig:gsve}c)\\
Lemma~\ref{lem:data} (classical data) & data-structure block encodings and common normalization, 200 random pairs, a third with $B$ singular & encodings exact to $10^{-16}$; generalized singular values kept to $2\times10^{-10}$\\
Lemma~\ref{lem:factor} (factors) & circuit block vs $\psi^\dagger/\sqrt{d_E}$; stacked $\sigma^+_{\min}$ vs $1/\kappa_{\rm eff}$; $d,d_E\le4$ & $10^{-12}$\\
Lemma~\ref{lem:reduce} (reductions) & trace formula vs definition, 12 pairs & $2\times10^{-14}$ (Fig.~\ref{fig:states}b)\\
Lemma~\ref{lem:reduce}, singular $\sigma$ & limit $\sigma+\varepsilon I$ & rate $\varepsilon^{1-\alpha}$ (Fig.~\ref{fig:states}c)\\
Lemma~\ref{lem:lda}(ii) (undersampled LDA) & $\Pi_+R^+$ vs $R^+S_bS_t^+$, 20 undersampled digit sets & $2\times10^{-13}$\\
Theorem~\ref{thm:lda} (LDA) & polynomial route vs exact LDA/GSVD, error $10^{-6}$ per polynomial & $\le2.5\times10^{-8}$; same predictions\\
Theorem~\ref{thm:copies}(ii) (copies) & exact optimal copies via spin-$j$ blocks, $\zeta=0.16\dots0.01$, $\epsilon=0.01$ & $n^\star\zeta\to1.4$; $n^\star/$bound $=1.13$ at $\zeta=0.01$\\
Theorem~\ref{thm:copies}(iii) (copies, $D_{\max}$) & exact optimal copies (binomial), $\lambda_+=0.11\dots6\times10^{-4}$, $\delta=0.05$ & $n^\star\lambda_+\to38$; bound $4.9/\lambda_+$\\
Proposition~\ref{prop:access} (access models) & hybrid bounds on its instances, $\lambda=1/9\dots1/2304$, $\delta=0.05$, $\Lambda=1.5$ & block encodings $\propto\lambda^{-0.99}$, purifications $\propto\lambda^{-0.51}$\\
Lemmas~\ref{lem:sqrtfactor}, \ref{lem:stab} (square-root factor, stability) & $|Q_\alpha'-Q_\alpha|$ at $\delta=0.1$ & $0.005\le3\delta Q_\alpha=0.12$ (Fig.~\ref{fig:dimfree}b)\\
\bottomrule
\end{tabular}
\end{table}

\paragraph{Filters and conditioning.} On the between-class and within-class pair of the digits data~\cite{alpaydin1998digits} ($n=1257$, 60 features, $\kM=12.0$), a degree-161 filter keeps the six largest cosines at $0.9$ and pushes the other three below $0.005$; degree 41 still leaks (Fig.~\ref{fig:buys}c). The reflection degree grows linearly in $\kM$, with slope 36.4 at error $10^{-5}$, so the cost of Theorem~\ref{thm:main} shows in the measured degrees, not only in the bound.

\paragraph{Discriminant analysis.} On 20 undersampled training sets from the digits data, the polynomial route of Theorem~\ref{thm:lda} reproduced exact LDA/GSVD to relative error $2.5\times10^{-8}$ with identical predictions; details are in Appendix~\ref{app:lda}.

\paragraph{LDA on 20 benchmarks.} We repeated the test on 20 standard classification datasets from PMLB~\cite{olson2017pmlb}, each with a standard split (70\% training, at most 3000 rows) and a few-shot split (five samples per class), over five random splits. $S_w$ was singular in some split of 13 few-shot settings and 2 standard ones. The QPSVT directions matched classical GSVD-LDA to a largest principal-angle sine of $1.1\times10^{-9}$, and on a stacked pair that encodes scikit-learn's Ledoit--Wolf shrinkage, QPSVT with LDA's decision rule reproduced scikit-learn's shrinkage-LDA predictions in every test. The median $\kM$ was $12.7$ (standard) and $13.5$ (few-shot), and $7.3$ and $6.6$ for the shrinkage pair. Table~\ref{tab:lda20} gives the accuracies. Nearest-centroid GSVD-LDA is not competitive, and on singular few-shot pairs LDA's rule in the QPSVT subspace differs from scikit-learn's SVD solver, which handles the null space of $S_w$ differently. On the shrinkage pair, QPSVT matches shrinkage LDA, which is within $0.02$ of logistic regression in both regimes.

\begin{table}[!htbp]
\centering\small
\caption{Mean test accuracy over 20 PMLB datasets (five splits each). ``Shrinkage pair'': the stacked pair that encodes scikit-learn's Ledoit--Wolf shrinkage; QPSVT and LDA give identical predictions on it.}\label{tab:lda20}
\setlength{\tabcolsep}{4pt}
\begin{tabular}{@{}lcccccc@{}}
\toprule
& \multicolumn{3}{c}{QPSVT directions} & \multicolumn{3}{c}{classical} \\
\cmidrule(lr){2-4}\cmidrule(lr){5-7}
Regime & nearest centroid & LDA rule & shrinkage pair & LDA (SVD) & shrinkage LDA & logistic regr. \\
\midrule
Standard & $0.784$ & $0.828$ & $0.836$ & $0.835$ & $0.836$ & $0.856$ \\
Few-shot & $0.635$ & $0.578$ & $0.719$ & $0.652$ & $0.719$ & $0.713$ \\
\bottomrule
\end{tabular}
\end{table}

\paragraph{Noise and finite shots.} Random Gaussian errors of size $\sigma$ on every QSP phase changed the output by $(1.1\text{--}2.1)\,\sigma\sqrt d$ on average for $\sigma\le10^{-2}$, on the blur pair ($d=21$) and on a digits filter ($d=161$); a systematic shift of all phases by $\sigma$ changed it by at most $0.8\,\sigma d$. Inexact block encodings are covered by Theorem~\ref{thm:robust}. For finite shots, we classified the digits test set from estimated projected distances, each a probability read with $S$ samples. Agreement with exact LDA reached $93\%$ at $S=300$ and $99\%$ at $S=10^4$; even with amplitude estimation this costs about $4\times10^7$ queries per test point at $S=300$, against $1.3\times10^3$ classical operations. Like the tasks below, this shows where a quantum route is and is not worth its cost.

\paragraph{Comparison in the same access model.} Table~\ref{tab:sameaccess} compares our estimators with the two earlier algorithms for maximal divergences in the access model all three share: queries to unitaries that prepare purifications of $\rho$ and $\sigma$. The exponents are those stated in the cited theorems. For full-rank states with $\rho,\sigma\succeq I/\kappa$, every generalized eigenvalue of $(\rho,\sigma)$ lies in $[1/\kappa,\kappa]$, so $\Lambda,\Lambda'\le\sqrt\kappa$, $\lambda_+\ge2/\kappa$ and $\lambda_*\ge1/\kappa$. Theorem~\ref{thm:states} with $d_E=d$ then gives $\Ot(\sqrt d\,\kappa/\epsilon)$ and Theorem~\ref{thm:dimfree} gives $\Ot(\kappa^2/\epsilon)$. Since $\kappa\ge d$ for full-rank states, both are at most $\Ot(\kappa^{3/2}/\epsilon)$. At $\alpha=\frac12$, Ref.~\cite{liu2025geomean} needs $\Ot(\kappa^{7/2}/\epsilon)$ queries. So even where both apply, our bound is smaller by a factor of order $\kappa^2$; for singular or low-rank states only ours applies. For matrix pairs, every method in Table~\ref{tab:rw-matrix} uses block encodings of $A$ and $B$. Within that model the polar route matches Theorem~\ref{thm:main}, the inversion route costs $\Ot(\kM^2d)$ (Proposition~\ref{prop:inverse}), and Proposition~\ref{prop:lower} shows that no method needs fewer than $\Omega(\kM d)$ queries.

\begin{table}[!htbp]
\caption{Estimators of maximal divergences in the purified query model: queries to $U_\rho$, $U_\sigma$, their inverses and controlled versions. For Ref.~\cite{dinh2025maxfdiv}, $\kappa_\gamma$ is the condition number of $\sigma^{-1/2}\rho\,\sigma^{-1/2}$, at most $\kappa^2$; its bound is circuit size divided by the cost of one state preparation. Full-rank column: $\rho,\sigma\succeq I/\kappa$ on $\mathbb{C}^d$. Rank-$r$ column: $\lambda_+,\lambda_*\ge1/(\kappa r)$ and $\Lambda,\Lambda'\le\Lambda_0$. Upper bounds with constants and logarithms dropped.}
\label{tab:sameaccess}
\centering\small
\setlength{\tabcolsep}{3pt}
\begin{tabular}{@{}L{0.17\textwidth}L{0.15\textwidth}L{0.24\textwidth}L{0.20\textwidth}L{0.17\textwidth}@{}}
\toprule
Method & Assumption & Full-rank states & Rank-$r$ states & Lower bound\\
\midrule
Liu \emph{et al.}~\cite{liu2025geomean}, $Q_\alpha$ & $\rho$, $\sigma$ full rank & $\kappa^{2+\min(1+\alpha,2-\alpha)}/\epsilon$; $\kappa^{7/2}/\epsilon$ at $\alpha=\frac12$ & not applicable & $\Omega(1/\epsilon)$ at $\kappa=O(1)$\\
Dinh, Nghiem~\cite{dinh2025maxfdiv}, $\widehat D_g$ & $\rho$, $\sigma$ invertible & $\kappa_\sigma^2\kappa_\gamma^2/\epsilon\le\kappa^6/\epsilon$ & not applicable & ---\\
This work, $Q_\alpha$ (Theorems~\ref{thm:states}, \ref{thm:dimfree}) & none & $\min\{\sqrt d,\kappa\}\,\kappa/\epsilon\le\kappa^{3/2}/\epsilon$ & $r\sqrt\kappa\,\Lambda_0/\epsilon$ (purified on $\log_2r$ qubits); $(\kappa r)^{3/2}\Lambda_0/\epsilon$ (any circuit) & $\Omega((1-\alpha)\kappa_{\rm eff}/\epsilon)$\\
\bottomrule
\end{tabular}
\end{table}

\paragraph{Explicit bounds.} For two rank-2 $n$-qubit states purified on two qubits, the bound of Theorem~\ref{thm:states} stays flat in $n$. The bound of Liu \emph{et al.}~\cite{liu2025geomean}, after mixing in $\delta I/2^n$ to make the states full rank, grows at least as $2^{2n}$. On full-rank states $(I/2^n+\tau)/2$, where both apply, their bound is $0.3$ times ours for one qubit, comparable for two, and $9$ and $9\times10^3$ times ours for three and seven qubits. These are upper bounds with constants dropped, not run times.

\paragraph{Diagnostic tasks on quantum data.} The three tasks of Table~\ref{tab:tasks} are diagnostics, not evidence of a quantum advantage. Each tests a prediction of the theory. The generalized spectrum should detect changes of support at a cost set by the joint support (Lemma~\ref{lem:reduce}), and it should become expensive when the pair is badly conditioned (Theorem~\ref{thm:tight}). Baselines are compared at equal query cost, with constants dropped. The phase-recognition study was pre-registered: its hypotheses, sample sizes and decision rule were fixed before it was run (Appendix~\ref{app:repro}). The outcomes are mixed, and we report them as such.

\begin{table}[!htbp]
\caption{Diagnostic tasks on quantum data, with baselines at equal query cost (constants dropped). AUC: area under the ROC curve.}
\label{tab:tasks}
\centering\small
\setlength{\tabcolsep}{4pt}
\begin{tabular}{@{}L{0.20\textwidth}L{0.33\textwidth}L{0.20\textwidth}L{0.19\textwidth}@{}}
\toprule
Task & Setting & QPSVT & Best baseline\\
\midrule
Support anomalies & normal states in an unknown 4-dimensional subspace of $\mathbb{C}^{32}$; anomalies mix in weight $\eta$ of a random pure state & AUC $1.000$ for $\eta\ge0.003$ & support projector: equal; overlap, fidelity, trace distance $\le0.80$\\
Thermal anomalies & Gibbs states of the transverse-field Ising model, 1\% heating; $D_{\max}$ read to within a factor $e$ & perfect detection; cost $\times3.96$ per qubit & threshold projector on $\sigma$: $\times1.52$ per qubit, cheaper beyond a few qubits\\
Phase recognition (pre-registered) & cluster-Ising ground states, SPT or not~\cite{cong2019qcnn}; references averaged from 20 states & chance under reading error $10^{-4}$ ($\kappa_{\rm eff}$ up to $4.5\times10^5$) & plain overlap: 90\% with about 20 queries\\
\bottomrule
\end{tabular}
\end{table}

QPSVT matched a dedicated support projector, lost to a cheaper projector on thermal states, and lost to plain overlap on ground states, whose averages are nearly singular. Both pre-registered hypotheses that favoured QPSVT failed. This agrees with Theorem~\ref{thm:tight}: the conditioning that makes maximal divergences sensitive is also what they cost. We read the tasks as a map of where the generalized spectrum is worth its cost, not as a benchmark of performance.

\FloatBarrier
\section{Discussion and limitations}\label{sec:discussion}

\subsection{Where the generalized spectrum helps}\label{sec:helps} The generalized spectrum answers questions about supports, rare levels and directions that one matrix does not see, and its cost is set by the conditioning on the joint support. In the tasks of Table~\ref{tab:tasks}, that conditioning was either the quantity tested or the obstacle. QPSVT is the right tool when the generalized spectrum or a maximal divergence is itself the object of interest: one-shot information theory, channel converse bounds, inverse problems with singular regularizers, and discriminant analysis with few samples (Theorem~\ref{thm:lda}). It is not a general-purpose classifier. When the states are themselves quantum data, coherent access gives a provable advantage: Proposition~\ref{prop:sep} shows that any experiment that measures copies of $\rho$ and $\sigma$ separately needs $\Omega(2^{n/2})$ copies on instances where our estimator needs $O(1)$. The advantage comes from processing copies of both states coherently, and no data-loading cost arises. It does not extend to classical input data.

\subsection{Resource estimates beyond query counts}\label{sec:resources}

All bounds in this paper count queries, and the numerical checks are exact simulations at small size. A query is not a gate, so we separate the cost of one run into five parts: queries, logical qubits, gates outside the oracle, the oracle itself, and the error budget. Table~\ref{tab:resources} evaluates them for one run of Theorem~\ref{thm:lda} on an undersampled digits training set (Appendix~\ref{app:lda}): a $50\times64$ pair with $\kM=44$ and singular $S_w$. The numbers follow from the measured polynomial degrees; they are estimates, not a compiled circuit. Comparisons with earlier algorithms remain between upper bounds with constants dropped.

\paragraph{Queries.} The reflection about $\range(M)$ has degree $D\approx36.5\,\kM$, the measured slope of Table~\ref{tab:checks}. The map-back is one more threshold QSVT of degree about $D$, and the singular-value inverse of Theorem~\ref{thm:lda} an odd polynomial of degree about $63\kM$ (Appendix~\ref{app:lda}). One run therefore makes $Q\approx2D+D+63\kM\approx172\,\kM$ queries, about $7.6\times10^3$ at $\kM=44$. The $2D$ queries inside \textsc{Reflect} are made in controlled form (Eq.~\eqref{eq:CP}); the others are not.

\paragraph{Logical qubits.} Six qubits index the rows of $M$ and six its columns, two belong to the data-structure block encoding (Lemma~\ref{lem:data}), and four to Algorithm~\ref{alg:qpsvt}: the qubit $a$, the two of $W_q$ and the outer LCU qubit. That makes 18 logical qubits, plus up to seven work qubits for the multi-controlled phases below if they use the ancilla-assisted decomposition.

\paragraph{Gates outside the oracle.} Each query comes with one single-qubit QSP rotation and a reflection about the ancilla block, a phase controlled on eight qubits. With standard ancilla-assisted decompositions that phase costs about 14 Toffoli gates, or 56 $T$ gates at four $T$ gates per Toffoli~\cite{jones2013toffoli}. Each rotation must be synthesized from Clifford and $T$ gates, which costs about $3\log_2(1/\epsilon_{\rm rot})$ $T$ gates at accuracy $\epsilon_{\rm rot}$~\cite{ross2016gridsynth}. Spreading a synthesis budget $\epsilon_{\rm syn}=5\times10^{-4}$ over the $Q$ rotations gives $\epsilon_{\rm rot}\approx7\times10^{-8}$, so about $72$ $T$ gates per rotation. In total that is about $130$ $T$ gates per query, or $1.0\times10^6$ per run, outside the oracle.

\paragraph{Oracle and state preparation.} For classical data the oracle is the data structure of Lemma~\ref{lem:data}, and its cost depends on the memory model. This is the dominant open item. Without QRAM hardware, a table lookup over $N$ stored entries costs of order $N$ Toffoli gates per query with unary iteration~\cite{babbush2018encoding}. Here $N=3200$, and with the effective $\kM\approx105$ of Lemma~\ref{lem:data} a run makes $1.8\times10^4$ queries. Data access alone would then cost at least of order $6\times10^7$ Toffoli gates, far more than the $10^5$ outside the oracle. For quantum states, a query is one use of $U_\rho$ or $U_\sigma$, or of an inverse or controlled version. The gate cost is then $Q$ times the cost of the state-preparation circuit, and controlling every gate of that circuit raises it by at most a constant factor. The query bounds of Section~\ref{sec:methods} therefore translate directly into gate counts.

\paragraph{Error budget.} Four errors add in diamond norm: the algorithmic error $\epsilon_{\rm alg}$ of Theorem~\ref{thm:main} (polynomial approximation, reflections, map-back), the synthesis error $\epsilon_{\rm syn}$, a logical failure rate $p$ per query, which adds at most $Qp$, and the statistical error of reading the output. The query counts above use $\epsilon_{\rm alg}=10^{-6}$ per polynomial. Since the degrees grow only logarithmically in $1/\epsilon_{\rm alg}$, loosening it changes $Q$ little. For a total budget $\epsilon_{\rm tot}$, the logical failure rate must satisfy $p\le(\epsilon_{\rm tot}-\epsilon_{\rm alg}-\epsilon_{\rm syn})/Q$. That is $p\lesssim6\times10^{-6}$ for $\epsilon_{\rm tot}=0.05$ and $p\lesssim7\times10^{-8}$ for $\epsilon_{\rm tot}=10^{-3}$, so both need fault-tolerant hardware. Reading the output multiplies the totals by the cost of amplitude amplification of the output state, $O(\kM\|x\|/\|G^*x\|)$ for a test point $x$ with $G$ as in Lemma~\ref{lem:lda}, and by the number of test points. In the finite-shot experiment of Section~\ref{sec:results} this came to about $4\times10^7$ queries per test point.

\paragraph{Sensitivity to conditioning.} Every term above is linear in $\kM$, up to the slow growth of the per-rotation $T$ count (Table~\ref{tab:resources}, lower part). At $\kM=12$, the full digits LDA pair, a run needs about $2\times10^3$ queries. At $\kM=10^3$ it needs $1.7\times10^5$ queries and $2.4\times10^7$ $T$ gates. For states, the same linear dependence holds in $\kappa_{\rm eff}$. For full-rank $n$-qubit states $\lambda^+_{\min}(\rho+\sigma)\le2^{1-n}$, so our bounds, like all known ones, grow at least as $2^{n/2}$.

\begin{table}[!htbp]
\caption{Resource estimate for one run of Theorem~\ref{thm:lda} on an undersampled digits training set ($50\times64$ pair, $\kM=44$, $S_w$ singular), from the measured degrees. $T$ counts assume four $T$ gates per Toffoli~\cite{jones2013toffoli}, rotation synthesis at $3\log_2(1/\epsilon_{\rm rot})$ $T$ gates~\cite{ross2016gridsynth} and $\epsilon_{\rm syn}=5\times10^{-4}$. The oracle cost is excluded except in the data-access row.}
\label{tab:resources}
\centering\small
\setlength{\tabcolsep}{4pt}
\begin{tabular}{@{}L{0.50\textwidth}L{0.20\textwidth}L{0.22\textwidth}@{}}
\toprule
Quantity & Value & Scaling\\
\midrule
Queries for the reflection about $\range(M)$, $2D$ (controlled) & $3{,}212$ & $\approx73\,\kM$\\
Queries for the map-back, $D$ & $1{,}606$ & $\approx36.5\,\kM$\\
Queries for the singular-value inverse & $2{,}772$ & $\approx63\,\kM$\\
\textbf{Total queries $Q$} & $\mathbf{\approx7.6\times10^3}$ & $\approx172\,\kM$\\
Logical qubits & 18, plus $\le7$ work qubits & $\lceil\log_2(m+p)\rceil+\lceil\log_2n\rceil+6$\\
Single-qubit rotations & $\approx7.6\times10^3$ & $Q$\\
Toffoli gates outside the oracle & $\approx1.1\times10^5$ & $\approx14\,Q$\\
$T$ gates outside the oracle & $\approx1.0\times10^6$ & $\approx130\,Q$\\
Logical failure rate per query for $\epsilon_{\rm tot}=10^{-3}$ & $\lesssim7\times10^{-8}$ & $(\epsilon_{\rm tot}-\epsilon_{\rm alg}-\epsilon_{\rm syn})/Q$\\
Data access by a lookup table ($\kM\approx105$, $Q\approx1.8\times10^4$, $N=3200$) & $\gtrsim6\times10^7$ Toffoli & $\gtrsim NQ$\\
\midrule
\multicolumn{3}{@{}l}{\emph{Sensitivity to conditioning}: queries $Q$ and $T$ gates outside the oracle}\\
$\kM=12$ & $2.1\times10^3$; $2.5\times10^5$ $T$ & \\
$\kM=44$ & $7.6\times10^3$; $9.7\times10^5$ $T$ & \\
$\kM=105$ & $1.8\times10^4$; $2.4\times10^6$ $T$ & \\
$\kM=10^3$ & $1.7\times10^5$; $2.4\times10^7$ $T$ & \\
$\kM=10^4$ & $1.7\times10^6$; $2.6\times10^8$ $T$ & \\
\bottomrule
\end{tabular}
\end{table}

\subsection{Open problems}\label{sec:open}

Each problem below would sharpen one of the three main results or the case for using them.
\begin{enumerate}
\item[(i)] \emph{Exact optimality for matrix pairs.} Can the logarithm in Theorem~\ref{thm:main} be removed, giving $\Theta(\kM d)$ exactly, as QSVT achieves for one matrix? On the hard instance, an analytic argument suggests $O(\kM(d+\log\frac1\epsilon))$. Building each reflection independently always pays $\log\frac d\epsilon$: errors of $d$ uses add (Lemma~\ref{lem:err}), and by Markov's inequality even an exact reflection about a subspace $\delta$-close to $\range(M)$ moves a degree-$d$ output by up to $d^2\delta$. Removing the logarithm needs reflection errors that cancel across the sequence.
\item[(ii)] \emph{The purification-free estimator.} Can it reach $\Ot\big((\Lambda+\Lambda')/(\sqrt{\lambda_+}\epsilon)\big)$, removing the factor $1/\lambda_*$ of Theorem~\ref{thm:dimfree}? For $D_{\max}$ the answer is no for any method that uses only block encodings (Proposition~\ref{prop:access}); for $Q_\alpha$ it is open. The factor matters for circuit-prepared states with small nonzero eigenvalues, where it dominates the cost. A factor built from $\rho+\sigma$ jointly, rather than from each state, might avoid it.
\item[(iii)] \emph{The dependence on $\Lambda$.} Theorem~\ref{thm:tight}(iii) shows that $\Lambda^{|2\alpha-1|}$ is necessary. Is the linear dependence on $\Lambda+\Lambda'$ necessary for $\alpha$ near $\frac12$?
\item[(iv)] \emph{Deciding $D_{\max}$.} Can the factor $w^{-1/2}$ of Proposition~\ref{prop:dmaxub} be removed? It comes from amplitude estimation of the weight $w$ of the directions above the threshold.
\item[(v)] \emph{Copies.} Can a direct copy algorithm close the gap in Theorem~\ref{thm:copies}? The samplized route pays $1/\epsilon^3$ because each run's simulation bias must be below $\epsilon$ and amplitude estimation needs a pure input. It pays $\lambda_*^{-2}$ because the square-root factor of Lemma~\ref{lem:sqrtfactor} has degree $\lambda_*^{-1}$. On the hard family of Theorem~\ref{thm:copies}(ii) the exact optimum is within a factor $1.13$ of the lower bound, so the gap lies in the algorithm.
\item[(vi)] \emph{Three or more matrices.} Jordan's lemma makes the two-projector picture exact, and it fails for three subspaces. Multivariate QSP~\cite{low2026mqsp} handles several matrices only under definiteness assumptions. Does any inverse-free transformation of this kind exist for three or more matrices? A negative answer would need a lower bound in an oracle model with three projectors.
\item[(vii)] \emph{End-to-end compilation.} Section~\ref{sec:resources} counts gates outside the oracle. A full fault-tolerant compilation that includes the data structure or the state-preparation circuits, the controlled queries and the overhead of error correction is open. For classical data it decides whether any advantage survives data loading.
\item[(viii)] \emph{A task where the generalized spectrum provably pays off.} In our diagnostic tasks the generalized spectrum matched or lost to single-state quantities at equal cost. Is there a natural task on quantum data, for instance a one-shot hypothesis-testing or channel-coding problem in which a maximal divergence is the operational quantity, where our estimators are provably cheaper than any method based on fidelity, overlap or support projectors? Proposition~\ref{prop:sep} separates coherent from separate access, but on its instances a swap test is equally good, so it does not answer this question.
\end{enumerate}

\section{Conclusion}\label{sec:conclusion}

Measures that depend on the generalized spectrum of two quantum states, namely the max-relative entropy, the Hilbert projective metric and the maximal $f$-divergences, can be estimated without inverting either state, at singular and low-rank pairs included. We have also determined what such estimators must pay. Their cost is optimal in the conditioning on the joint support, with square-root factors it does not depend on the size of the purification, and with copies the number needed does not depend on the dimension, while its dependence on conditioning is necessary. The tool is that generalized singular values are principal angles, so QSVT can transform them. For matrix pairs, transforming and estimating the generalized spectrum are optimal up to logarithms for any $B$. One consequence is discriminant analysis with a singular within-class scatter, at $\Ot(\kM)$ queries and with no inverse. The diagnostic tasks and resource estimates show the limits. The generalized spectrum is worth its cost when it is itself the object of interest, and practical use needs fault-tolerant hardware and efficient access to the inputs.

\paragraph{Author contributions.} M.A. is the sole author. The author was responsible for the conception, mathematical development, algorithmic design, theoretical analysis, numerical experiments, and interpretation of the results presented in this work. \emph{Use of AI tools:} an AI assistant (Claude, Anthropic) was used for assistance with language editing, manuscript organization, literature searches and reference checks, for help with code, and to draft parts of the revised text, including Proposition~\ref{prop:sep}.

\paragraph{Funding.} This research received no specific grant from any funding agency in the public, commercial or not-for-profit sectors.

\paragraph{Competing interests.} The author declares no competing interests.

\paragraph{Code availability.} The algorithms of this paper are implemented in the open-source Python package \texttt{qpsvt}~\cite{qpsvt2026software} (version 0.2.0, MIT license), available from the Python Package Index at \url{https://pypi.org/project/qpsvt/} and installable with \texttt{pip install qpsvt}. Its source is developed at \url{https://github.com/ahammadmejbah/qpsvt}. The package source and the research scripts that produce every table and figure, with their outputs and the pre-registration documents, are archived on Zenodo~\cite{qpsvt2026zenodo} under \doi{10.5281/zenodo.25123691}. Appendix~\ref{app:repro} describes the package and how to reproduce the results.


\clearpage
\appendix
\section{Deferred proofs}\label{app:proofs}

This appendix gives the proofs that Section~\ref{sec:methods} only sketches, in the same step-by-step format.

\subsection{Proof of Lemma~\ref{lem:cs}}\label{app:lem-cs}
\begin{proof}[Proof of Lemma~\ref{lem:cs}]
\emph{Strategy:} diagonalize the top block on the row space and show that the bottom block is then automatically diagonal.
\pstep{$Q$ is a partial isometry} Since $R^2=M^*M$,
\[
Q^*Q=R^{+}M^*MR^{+}=R^{+}R^2R^{+}=\Pi_{\rm row},
\]
the projector onto $\range(R)$, which is the row space of $M$. Splitting into blocks,
\begin{equation}\label{eq:cs-sum}
Q_1^*Q_1+Q_2^*Q_2=\Pi_{\rm row},\qquad\text{so}\qquad 0\le Q_1^*Q_1\le\Pi_{\rm row}.
\end{equation}
\pstep{diagonalize the top block} Write $Q_1^*Q_1=\sum_ic_i^2w_iw_i^*$ on the row space, with $c_i\in[0,1]$ and $\{w_i\}$ orthonormal. For $c_i>0$ put $u_i=Q_1w_i/c_i$. Then
\[
\langle u_i,u_j\rangle=\frac{\langle w_i,Q_1^*Q_1w_j\rangle}{c_ic_j}=\delta_{ij}.
\]
\pstep{the bottom block is diagonal too} With $s_i=(1-c_i^2)^{1/2}$, Eq.~\eqref{eq:cs-sum} gives
\[
\langle Q_2w_i,Q_2w_j\rangle=\langle w_i,(\Pi_{\rm row}-Q_1^*Q_1)w_j\rangle=s_i^2\,\delta_{ij},
\]
so $v_i=Q_2w_i/s_i$ are orthonormal for $s_i>0$. This proves Eq.~\eqref{eq:cs-cols}.
\pstep{generalized singular values} Since $M=QR$, we have $A=Q_1R$ and $B=Q_2R$. For $x_i=R^{+}w_i$, using $RR^{+}w_i=w_i$,
\[
A^*Ax_i=RQ_1^*Q_1w_i=c_i^2Rw_i,\qquad B^*Bx_i=RQ_2^*Q_2w_i=s_i^2Rw_i,
\]
hence $s_i^2A^*Ax_i=c_i^2B^*Bx_i$ and $\mu_i=c_i/s_i$.
\end{proof}

\subsection{Proof of Lemma~\ref{lem:angles}}\label{app:lem-angles}
\begin{proof}[Proof of Lemma~\ref{lem:angles}]
\emph{Strategy:} write $\Pitop P$ as a product of three factors and recognize a singular value decomposition.
\pstep{factor the product} By Lemma~\ref{lem:cs}, $Q$ is a partial isometry with $\range(Q)=\range(M)$, so $P=QQ^*$. Since $\Pitop Q=(Q_1;0)=(UCW^*;0)$,
\[
\Pitop P=\Pitop Q\,Q^*=\begin{pmatrix}U\\0\end{pmatrix}C\,W^*Q^*=\begin{pmatrix}U\\0\end{pmatrix}C\,(QW)^* .
\]
\pstep{check orthonormality} The columns of $(U;0)$ are the $e_i$, which are orthonormal. The columns of $QW$ are the $v_i$, and
\[
(QW)^*(QW)=W^*Q^*QW=W^*\Pi_{\rm row}W=I .
\]
\pstep{conclude} $C$ is diagonal and nonnegative, so the factorization is a singular value decomposition, which is Eq.~\eqref{eq:angles}. The singular values of a product of two orthogonal projectors are the cosines of the principal angles between their ranges~\cite{paige1981towards}, and $\mu_i=c_i/s_i=\cot\theta_i$.
\end{proof}

\subsection{Proof of Lemma~\ref{lem:jordan}}\label{app:lem-jordan}
\begin{proof}[Proof of Lemma~\ref{lem:jordan}]
\emph{Strategy:} show that each plane is mapped into itself, write both reflections as $2\times2$ matrices, and multiply.
\pstep{invariance} From Eq.~\eqref{eq:angles}, $\Pitop e_i=e_i$ and $\Pitop v_i=c_ie_i$. For the other projector, $\langle v_j,e_i\rangle=\langle\Pitop v_j,e_i\rangle=c_j\delta_{ij}$, hence
\[
Pe_i=\sum_jv_j\langle v_j,e_i\rangle=c_iv_i,\qquad Pv_i=v_i .
\]
Both projectors map $H_i$ into itself, and $\dim H_i=2$ because $v_i\ne e_i$ when $c_i<1$.
\pstep{the two reflections} In the basis $\{e_i,e_i^\perp\}$, $\Pitop|_{H_i}=\mathrm{diag}(1,0)$, so $\Rtop|_{H_i}=Z$. The coordinates of $v_i$ and of $v_i^\perp=s_ie_i-c_ie_i^\perp$ form the columns of $T_i=R(c_i)$, and $T_i^2=I$. In the basis $\{v_i,v_i^\perp\}$, $R_P|_{H_i}=2v_iv_i^*-I=Z$; changing basis,
\[
R_P|_{H_i}=T_iZT_i .
\]
\pstep{their product} Since $T_iZ=\big(\begin{smallmatrix}c_i&-s_i\\ s_i&c_i\end{smallmatrix}\big)=\mathcal R_{\theta_i}$ is the rotation by $\theta_i$,
\[
R_P\Rtop|_{H_i}=T_iZT_iZ=(T_iZ)^2=\mathcal R_{2\theta_i},
\]
with eigenvalues $e^{\pm2\mathrm{i}\theta_i}$.
\pstep{the complement} Let $K=\big(\bigoplus_iH_i\big)^\perp$. It is invariant under both projectors, and $\Pitop P\Pitop$ has no eigenvalue in $(0,1)$ on it. Hence $K$ is the orthogonal sum of the four intersections of $\range(M)$ or $\range(M)^\perp$ with $\range(\Pitop)$ or $\ker\Pitop$, and on each both reflections act as $\pm1$.
\end{proof}

\subsection{Proof of Corollary~\ref{cor:walk}}\label{app:cor-walk}
\begin{proof}[Proof of Corollary~\ref{cor:walk}]
\emph{Strategy:} read the $(1,1)$ entry of a power of a rotation.
\pstep{planes with $0<c_i<1$} By Lemma~\ref{lem:jordan}, $(R_P\Rtop)^k|_{H_i}=\mathcal R_{2k\theta_i}$, and $e_i=(1,0)$ in the basis $\{e_i,e_i^\perp\}$, so
\[
e_i^*(R_P\Rtop)^ke_i=\cos2k\theta_i=T_{2k}(\cos\theta_i)=T_{2k}(c_i).
\]
\pstep{$c_i=1$} Both reflections fix $e_i$, so the entry is $1=T_{2k}(1)$.
\pstep{$c_i=0$} Here $e_i\in\range(\Pitop)\cap\range(M)^\perp$, so $\Rtop e_i=e_i$ and $R_Pe_i=-e_i$, and the entry is $(-1)^k=\cos k\pi=T_{2k}(0)$.
\end{proof}

\subsection{Proof of Lemma~\ref{lem:qsvt}}\label{app:lem-qsvt}
\begin{proof}[Proof of Lemma~\ref{lem:qsvt}]
\emph{Strategy:} reduce to one plane at a time, where the sequence becomes the $2\times2$ product that defines $P_\psi$.
\pstep{reduce to invariant subspaces} By Lemma~\ref{lem:jordan}, $O(\psi)$ maps each plane $H_i$ and each line of the complement into itself, so $\Pitop O(\psi)P$ is a sum of its restrictions and cross terms vanish. It suffices to compute $e_i^*O(\psi)v_i$.
\pstep{one plane} For any reflection $R$, $e^{\mathrm{i}\psi R}=\cos\psi\,I+\mathrm{i}\sin\psi\,R$. On $H_i$, in the basis $\{e_i,e_i^\perp\}$, this gives $e^{\mathrm{i}\psi\Rtop}=e^{\mathrm{i}\psi Z}$ and $e^{\mathrm{i}\psi R_P}=T_ie^{\mathrm{i}\psi Z}T_i$. For odd $d$ the sequence starts and ends with $\Rtop$, so
\[
O(\psi)|_{H_i}=e^{\mathrm{i}\psi_1Z}\,\big(T_ie^{\mathrm{i}\psi_2Z}T_i\big)\,e^{\mathrm{i}\psi_3Z}\cdots\big(T_ie^{\mathrm{i}\psi_{d-1}Z}T_i\big)\,e^{\mathrm{i}\psi_dZ}.
\]
\pstep{read the entry} In this basis $e_i=|0\rangle$ and $v_i=T_i|0\rangle$, so
\[
e_i^*O(\psi)v_i=\langle0|\,e^{\mathrm{i}\psi_1Z}T_i\,e^{\mathrm{i}\psi_2Z}T_i\cdots e^{\mathrm{i}\psi_dZ}T_i\,|0\rangle=P_\psi(c_i).
\]
\pstep{the lines} For $c_i=1$, $e_i=v_i$ and both reflections act as $+1$, so the entry is $e^{\mathrm{i}\sum_j\psi_j}=P_\psi(1)$, since $R(1)=Z$. For $c_i=0$, $\Pitop v_i=0$ and $P_\psi(0)=0$ for odd $d$. Vectors in $\range(M)^\perp$ are removed by $P$ and vectors in $\ker\Pitop$ by $\Pitop$. Summing over $i$ gives the claim.
\end{proof}

\subsection{Proof of Lemma~\ref{lem:even}}\label{app:lem-even}
\begin{proof}[Proof of Lemma~\ref{lem:even}]
\emph{Strategy:} the same as for odd degree, in the basis adapted to $\range(M)$ instead of to $\Pitop$.
\pstep{one plane} On $H_i$ use the basis $\{v_i,v_i^\perp\}$, in which $R_P=Z$ and $\Rtop=T_iZT_i$ (Lemma~\ref{lem:jordan} with the bases exchanged). The phases about $R_P$ contribute $e^{\mathrm{i}\psi_jZ}$ and those about $\Rtop$ contribute $T_ie^{\mathrm{i}\psi_jZ}T_i$. For even $d$ the sequence starts with $R_P$ and ends with $\Rtop$, so, written out in order,
\[
O'(\psi)|_{H_i}=e^{\mathrm{i}\psi_1Z}T_i\,e^{\mathrm{i}\psi_2Z}T_i\cdots e^{\mathrm{i}\psi_dZ}T_i=\prod_{j=1}^d\big(e^{\mathrm{i}\psi_jZ}T_i\big).
\]
\pstep{read the entry} As $v_i=|0\rangle$ in this basis, $v_i^*O'(\psi)v_i=P_\psi(c_i)$.
\pstep{the lines inside $\range(M)$} For $c_i=1$ both reflections act as $+1$ and the product is $P_\psi(1)$. For $c_i=0$, $R_P=+1$ and $\Rtop=-1$; since $R(0)=X$, $\langle0|\prod_j(e^{\mathrm{i}\psi_jZ}X)|0\rangle$ is the same alternating product of phases, so the entry is $P_\psi(0)$.
\pstep{conclude} Off-diagonal terms vanish because $O'(\psi)$ preserves each invariant subspace, so $PO'(\psi)P=\sum_iP_\psi(c_i)v_iv_i^*$. Finally $Q^*v_i=Q^*Qw_i=w_i$, which gives $Q^*PO'PQ=WP_\psi(C)W^*$.
\end{proof}

\subsection{Proof of Corollary~\ref{cor:real}}\label{app:cor-real}
\begin{proof}[Proof of Corollary~\ref{cor:real}]
\emph{Strategy:} negating the phases conjugates the polynomial, so the average keeps its real part.
\pstep{conjugate phases conjugate the polynomial} $R(x)$ is real for real $x$, and $\overline{e^{\mathrm{i}\psi Z}}=e^{-\mathrm{i}\psi Z}$, so by Eq.~\eqref{eq:Ppsi}
\[
P_{-\psi}(x)=\overline{P_\psi(x)},\qquad\tfrac12\big(P_\psi+P_{-\psi}\big)=\mathrm{Re}\,P_\psi=f .
\]
\pstep{apply to the pair} Lemmas~\ref{lem:qsvt} and~\ref{lem:even} hold for $\psi$ and for $-\psi$; averaging them and using linearity gives the claim.
\pstep{circuit} A Hadamard on an extra qubit, the two sequences controlled on its value, and a second Hadamard produce the average in the block where that qubit is $|0\rangle$.
\end{proof}

\begin{figure}[!htbp]
\centering
\includegraphics{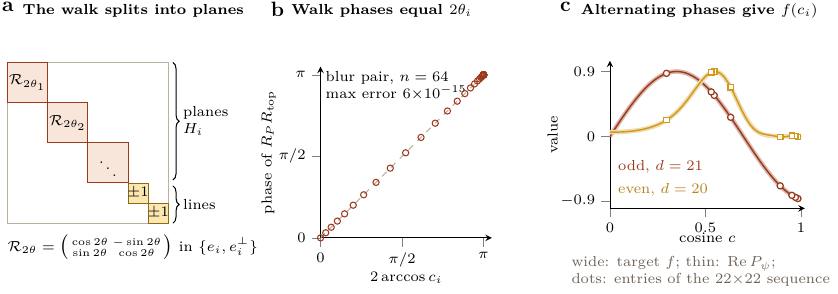}
\caption{Step 2. (a) In a basis adapted to the pair, the walk is block diagonal, a rotation by $2\theta_i$ on each plane (Lemma~\ref{lem:jordan}). (b) Blur pair ($n=64$): the walk's eigenphases agree with $2\arccos c_i$ to $6\times10^{-15}$. (c) Odd (degree 21) and even (degree 20) sequences on a random pair reproduce $\mathrm{Re}\,P_\psi$ to $10^{-14}$ (Lemmas~\ref{lem:qsvt}, \ref{lem:even} and Corollary~\ref{cor:real}).}
\label{fig:step2}
\end{figure}

\subsection{Proof of Lemma~\ref{lem:threshold}}\label{app:lem-threshold}
\begin{proof}[Proof of Lemma~\ref{lem:threshold}]
\emph{Strategy:} turn a rectangle function into a step from $-1$ to $+1$ whose transition lies inside the spectral gap of $M$.
\pstep{choose the polynomial} Let $r$ be an even polynomial approximating the rectangle function equal to $1$ on $|x|\le t-\delta'$ and $0$ on $|x|\ge t+\delta'$, with $t=\delta'=1/(2\kM)$. Lemma~29 of Ref.~\cite{gilyen2019qsvt} gives such an $r$ with $|r|\le1$ on $[-1,1]$, error at most $\delta/8$ outside the window $(0,1/\kM)$, and degree $O(\kM\log(1/\delta))$. Put $q=1-2r^2$. Since $r^2\in[0,1]$, $|q|\le1$ on $[-1,1]$, and $q$ is even of degree $O(\kM\log(1/\delta))$; outside the window $|r^2-\mathbb 1|\le2|r-\mathbb 1|+|r-\mathbb 1|^2\le\delta/2$, with $\mathbb 1$ the rectangle function.
\pstep{evaluate on the spectrum} The singular values of $M$, with the value $0$ on $\range(M)^\perp$, lie in $\{0\}\cup[1/\kM,1]$, outside the window. Hence
\[
|q(0)+1|\le\delta,\qquad |q(\sigma_i)-1|\le\delta\quad(\sigma_i\ge1/\kM).
\]
\pstep{compare with the reflection} Since $2P-I=\sum_iu_iu_i^*-(I-P)$,
\[
q^{(SV)}(M)-(2P-I)=\sum_i\big(q(\sigma_i)-1\big)u_iu_i^*+\big(q(0)+1\big)(I-P),
\]
a diagonal operator with entries of modulus at most $\delta$.
\end{proof}

\subsection{Proof of Lemma~\ref{lem:cp}}\label{app:lem-cp}
\begin{proof}[Proof of Lemma~\ref{lem:cp}]
\emph{Strategy:} check the exact circuit on $\range(P)$ and on its complement, then bound the effect of replacing $R_P$ by $W_q$.
\pstep{on $\range(P)$} Replace $W_q$ by $R_P=2P-I$. For $\psi\in\range(P)$, $R_P\psi=\psi$, so the controlled factor acts as $I$ and
\[
|0\rangle_a\psi\ \xrightarrow{H_a}\ \xrightarrow{I}\ \xrightarrow{H_a}\ |0\rangle_a\psi\ \xrightarrow{X_a}\ |1\rangle_a\psi .
\]
\pstep{on $\range(I-P)$} Here $R_P\psi=-\psi$, so the controlled factor is $Z_a$, and $H_aZ_aH_a=X_a$:
\[
|0\rangle_a\psi\ \xrightarrow{X_a}\ |1\rangle_a\psi\ \xrightarrow{X_a}\ |0\rangle_a\psi .
\]
Hence the exact circuit is $C_P=X\otimes P+I\otimes(I-P)$: it flips $a$ exactly on $\range(P)$.
\pstep{the phase} Conjugating $R_Z(2\phi)_a=e^{-\mathrm{i}\phi Z_a}$ by $C_P$ multiplies $|0\rangle_a\psi$ by $e^{\mathrm{i}\phi}$ on $\range(P)$ and by $e^{-\mathrm{i}\phi}$ on its complement:
\[
C_P^\dagger R_Z(2\phi)_aC_P\,|0\rangle_a\psi=|0\rangle_a\,e^{\mathrm{i}\phi(2P-I)}\psi .
\]
\pstep{approximate reflection} With $W_q$ in place of $R_P$, the block of $\widetilde C_P$ changes by at most $\|q^{(SV)}(M)-R_P\|\le\delta$ (Lemma~\ref{lem:threshold}). The block of the product $\widetilde C_P^\dagger R_Z\widetilde C_P$ is not the product of the blocks: inserting $\Pi_0+\Pi_1$ between the factors, the $\Pi_0$ term is within $2\delta$ of the ideal phase, and the $\Pi_1$ term has norm at most $\|\Pi_1\widetilde C_P\Pi_0\|^2\le2\delta$, as in the first step of the proof of Lemma~\ref{lem:leak}. The total error is at most $4\delta$. The circuit uses $W_q$ once and $W_q^\dagger$ once, that is, $2D$ queries.
\end{proof}

\subsection{Proof of Lemma~\ref{lem:err}}\label{app:lem-err}
\begin{proof}[Proof of Lemma~\ref{lem:err}]
\emph{Strategy:} bound one factor, then telescope.
\pstep{one factor} Since $R^2=I$, $e^{\mathrm{i}\psi R}=\cos\psi\,I+\mathrm{i}\sin\psi\,R$, so
\[
E(\psi)-e^{\mathrm{i}\psi R}=\mathrm{i}\sin\psi\,(\widetilde R-R),\qquad \|E(\psi)-e^{\mathrm{i}\psi R}\|\le\delta,\qquad \|E(\psi)\|\le1+\delta .
\]
\pstep{telescoping} For products of $d$ factors,
\[
\prod_jA_j-\prod_jB_j=\sum_{j=1}^dA_1\cdots A_{j-1}\,(A_j-B_j)\,B_{j+1}\cdots B_d .
\]
\pstep{count} Take $A_j=E_j$ and $B_j=e^{\mathrm{i}\psi_jR_j}$, with $\|B_j\|=1$ and $\|A_j\|\le1+\delta$. Only the $k$ factors that use $\widetilde R$ give nonzero terms, each of norm at most $\delta(1+\delta)^k$, which gives the bound.
\end{proof}

\subsection{Proof of Lemma~\ref{lem:leak}}\label{app:lem-leak}
\begin{figure}[!htbp]
\centering
\includegraphics{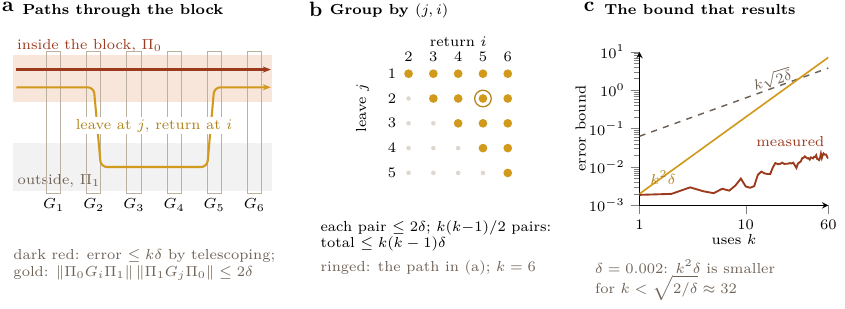}
\caption{Proof of Lemma~\ref{lem:leak}. (a) Paths through the ancilla block: the path that stays inside costs at most $k\delta$; every other path leaves at some $G_j$ and returns at some $G_i$. (b) The $k(k-1)/2$ groups of paths have norm at most $2\delta$ each. (c) For $\delta=0.002$ the bound $k^2\delta$ beats the naive $k\sqrt{2\delta}$ while $k<32$; the measured error is below both.}
\label{fig:leak}
\end{figure}

\begin{proof}[Proof of Lemma~\ref{lem:leak}]
\emph{Strategy:} expand the product into paths through the ancilla block (Fig.~\ref{fig:leak}) and pay only for paths that leave and come back.
\pstep{crossing amplitudes} Let $B_j=\Pi_0G_j\Pi_0$ and $\Pi_1=I-\Pi_0$. For a unit vector $x\in\range(\Pi_0)$, $\|B_jx\|\ge1-\delta$, and since $G_j$ is unitary,
\[
\|\Pi_1G_jx\|^2=1-\|B_jx\|^2\le1-(1-\delta)^2\le2\delta .
\]
Hence $\|\Pi_1G_j\Pi_0\|\le\sqrt{2\delta}$, and in the same way $\|\Pi_0G_j\Pi_1\|\le\sqrt{2\delta}$.
\pstep{expand into paths} Insert $\Pi_0+\Pi_1$ between consecutive factors of $\Pi_0G_1\cdots G_k\Pi_0$. The path with $\Pi_0$ everywhere is $\prod_jB_j$, and by telescoping
\[
\Big\|\prod_jB_j-|0\rangle\langle0|\otimes\prod_j\widehat G_j\Big\|\le k\delta .
\]
\pstep{group the excursions} Every other path leaves $\range(\Pi_0)$ for the first time after some factor $G_j$ and returns for the first time at a later factor $G_i$. Grouped by the pair $(j,i)$, the paths in a group sum to an operator of the form $(\text{contraction})\,\Pi_0G_i\Pi_1\,(\cdots)\,\Pi_1G_j\Pi_0\,(\text{contraction})$, so
\[
\|\text{group }(j,i)\|\le\|\Pi_0G_i\Pi_1\|\,\|\Pi_1G_j\Pi_0\|\le2\delta .
\]
\pstep{count} There are $k(k-1)/2$ pairs $j<i$, so the excursions contribute at most $k(k-1)\delta$. Adding the first step gives the bound. The naive estimate $O(\sqrt\delta)$ per use is improved to $O(\delta)$ per pair of uses.
\end{proof}

\begin{figure}[!htbp]
\centering
\includegraphics{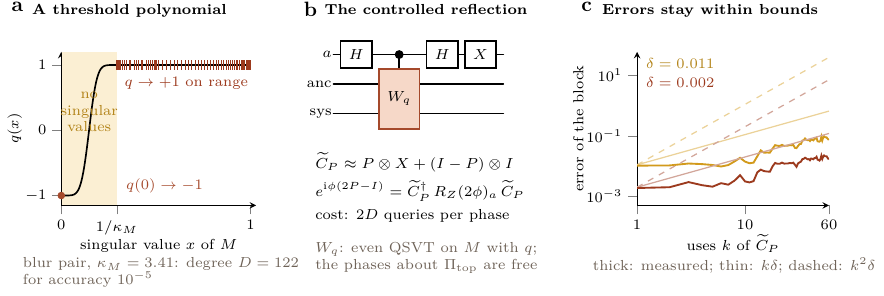}
\caption{Step 3. (a) The threshold polynomial of Lemma~\ref{lem:threshold} for the blur pair ($\kM=3.41$, degree 122): $\approx-1$ at $0$ and $\approx+1$ at every nonzero singular value of $M$ (ticks). (b) The controlled reflection of Lemma~\ref{lem:cp}; only $W_q$ uses queries. (c) For $k$ uses with random phases, the error of the simulated ancilla stack stays below $k\delta$ and $k^2\delta$ ($\delta=0.011$, $0.002$).}
\label{fig:step3}
\end{figure}

\subsection{Proof of Proposition~\ref{prop:inverse}}\label{app:prop-inverse}
\begin{proof}[Proof of Proposition~\ref{prop:inverse}]
\emph{Strategy}\emph{:} count the queries of each stage of the route.
\pstep{block-encode the inverse} QSVT with an odd polynomial that approximates $1/(\kM x)$ on $[1/\kM,1]$, of degree $O(\kM\log(\kM/\epsilon'))$~\cite{gilyen2019qsvt}, block-encodes $R^{+}/\kM$ to accuracy $\epsilon'$.
\pstep{form $Q_1$, scaled down} Multiplying by the block encoding of $A$ gives
\[
A\,R^{+}/\kM=Q_1/\kM,
\]
whose nonzero singular values are the $c_i/\kM$.
\pstep{amplify back} Uniform singular value amplification by the factor $\kM$ uses this block encoding $O(\kM\log(1/\epsilon'))$ times~\cite{gilyen2019qsvt}, so one use of $Q_1$ costs $O(\kM^2\log^2(\kM/\epsilon'))$ queries.
\pstep{total} A degree-$d$ QSVT uses $Q_1$ $d$ times; with $\epsilon'=\epsilon/d$ the total is $O(\kM^2d\log^2(\kM d/\epsilon))$.
\end{proof}

\subsection{Proof of Proposition~\ref{prop:lower}}\label{app:prop-lower}
\begin{proof}[Proof of Proposition~\ref{prop:lower}]
\emph{Strategy} (Fig.~\ref{fig:lower})\emph{:} three instances, one for each factor and one for the product; the first two use the hybrid argument, the third the polynomial method.
\pstep{two tools} \emph{Hybrid argument}~\cite{bennett1997strengths}: if two oracles satisfy $\|O-O'\|\le\eta$, and so do their inverses and controlled versions, the final states of any $T$-query algorithm differ by at most $T\eta$, so distinguishing them with constant bias needs $T=\Omega(1/\eta)$. \emph{Scalar block encodings}: $x\in[-1,1]$ is block-encoded by $R(x)$, and
\[
\|R(x)-R(x')\|\le|x-x'|+\big|\sqrt{1-x^2}-\sqrt{1-x'^2}\big| .
\]
\pstep{$\Omega(\kM)$ for $d=1$} Let $s=1/\kM$, $A=\mathrm{diag}(x,1/\sqrt2)$ and $B=\mathrm{diag}(y,1/\sqrt2)$ with $(x,y)=(s,0)$ or $(0,s)$. In both cases $\|[A;B]\|=1$ and the nonzero singular values are $1$ and $s$. The first generalized cosine is $c=1$ in the first case and $c=0$ in the second, so a transformation with $f(1)=0.9$ separates them, while the block encodings differ by $O(s)$.
\pstep{$\Omega(d)$ for $\kM=1$} Let $A=[x]$, $B=[y]$ with $x^2+y^2=1$, so $\kM=1$ and $c=x$. For $x=1$ or $x=\cos(\pi/d)$, $0.9\,T_d(c)=\pm0.9$, while the block encodings differ by $O(1/d)$.
\pstep{the hard family for $\Omega(\kM d)$} Let $\beta=(\kM^2-1)^{-1/2}$, $\nu=\sqrt{1+\beta^2}$, and for $\sigma\in[0,1]$
\[
A_\sigma=\mathrm{diag}(\sigma,1)/\nu,\qquad B=\beta I_2/\nu .
\]
The columns of $M_\sigma=[A_\sigma;B]$ are orthogonal with norms $\sqrt{\sigma^2+\beta^2}/\nu$ and $1$, so $\|M_\sigma\|=1$ and $\kappa(M_\sigma)\le\nu/\beta=\kM$. The first generalized cosine and the target entry are
\[
c(\sigma)=\frac{\sigma}{\sqrt{\sigma^2+\beta^2}},\qquad T_d\big(c(\sigma)\big),
\]
where the target entry is the fixed $(1,1)$ entry of $Uf(C)W^*$: the instance is diagonal, so $U=W=I$ for every $\sigma$.
\pstep{the output is a low-degree trigonometric polynomial} Block-encode $A_\sigma$ by $O_\vartheta=R(\cos\vartheta)\oplus R(1/\nu)$ with $\cos\vartheta=\sigma/\nu$. The entries of $O_\vartheta$, its inverse and their controlled versions are trigonometric polynomials of degree at most $1$ in $\vartheta$, and nothing else depends on $\vartheta$. So the output entry $t(\vartheta)$ of a $q$-query algorithm is a trigonometric polynomial of degree at most $q$ with $|t|\le1$, and Bernstein's inequality gives $|t'(\vartheta)|\le q$.
\pstep{the target turns fast} $T_d(0)=0$ for odd $d$, and at $\sigma^\star=\beta\tan(\pi/2d)$, $c(\sigma^\star)=\sin(\pi/2d)$ and $T_d(c(\sigma^\star))=\pm1$. Using $\arcsin x\le\pi x/2$ and $\tan x\le4x/\pi$ on $[0,\pi/4]$,
\[
\Delta\vartheta=\arcsin(\sigma^\star/\nu)\le\pi\beta/d .
\]
\pstep{conclude} An $\epsilon$-accurate output changes by at least $1-2\epsilon$ over this interval, so
\[
1-2\epsilon\le q\,\Delta\vartheta\le q\,\pi\beta/d\qquad\Longrightarrow\qquad q\ge(1-2\epsilon)\sqrt{\kM^2-1}\,d/\pi .
\]
\end{proof}

\subsection{Proof of Theorem~\ref{thm:robust}}\label{app:thm-robust}
\begin{proof}[Proof of Theorem~\ref{thm:robust}]
\emph{Strategy:} run the exact analysis of Theorem~\ref{thm:main} on the top singular subspace of $\widetilde M$, then bound how far that subspace and its polar factor are from those of $M$.
\pstep{the spectrum of $\widetilde M$} Let $r=\mathrm{rank}\,M$ and $s_0=1/\kM$. By Weyl's inequality, $\widetilde M$ has $r$ singular values at least $s_0-\eta\ge\frac34s_0$ and all others at most $\eta\le\frac14s_0$. Let $\widetilde P$ be the projector onto the span of its top $r$ left singular vectors and $\widetilde Q=\widetilde U_r\widetilde V_r^*$ its polar factor on that subspace.
\pstep{the algorithm on $\widetilde M$} The proof of Lemma~\ref{lem:threshold} with $t=\frac1{2\kM}$ and $\delta'=\frac1{4\kM}$ gives an even $q$ of degree $O(\kM\log\frac1\delta)$, within $\delta$ of $-1$ on $[0,\frac1{4\kM}]$ and of $1$ on $[\frac3{4\kM},1]$; so $q^{(SV)}(\widetilde M)$ is within $\delta$ of $2\widetilde P-I$. For the map-back, the odd polynomial $p=s\cdot\frac{1+q}2$, with $s$ the sign polynomial of Lemma~25 of Ref.~\cite{gilyen2019qsvt} for the gap $\frac1{4\kM}$, has degree $O(\kM\log\frac1\epsilon)$, $|p|\le1$, and approximates $\widetilde Q$. Lemmas~\ref{lem:cp}--\ref{lem:leak} and Step~5 of the proof of Theorem~\ref{thm:main} then hold with $\widetilde P,\widetilde Q$ in place of $P,Q$: the output is within $\epsilon$ of the ideal output $\widetilde F\widetilde Q$ or $\widetilde Q^*\widetilde F\widetilde Q$, where $\widetilde F$ is the exact sequence with reflections $R_{\widetilde P}=2\widetilde P-I$.
\pstep{the subspace moves little} By Wedin's theorem~\cite{wedin1972perturbation}, with the gap $\sigma_r(\widetilde M)-\sigma_{r+1}(M)\ge s_0-\eta$,
\[
\|\widetilde P-P\|\le\frac{\eta}{s_0-\eta}\le\tfrac43\,\kM\eta .
\]
\pstep{the polar factor moves little} Let $H(X)=\begin{pmatrix}0&X\\X^*&0\end{pmatrix}$ and $\Pi_+(X)$ its spectral projector for eigenvalues above $\frac{s_0}2$. Its eigenvectors there are $(u_i;v_i)/\sqrt2$, so $\Pi_+(M)$ has off-diagonal block $\frac12Q$ and $\Pi_+(\widetilde M)$ has $\frac12\widetilde Q$. The eigenvalues of $H(M)$ on $\Pi_+(M)$ are at least $s_0$, those of $H(\widetilde M)$ off $\Pi_+(\widetilde M)$ are at most $\eta$, and $\|H(\widetilde M)-H(M)\|=\eta$. The $\sin\Theta$ theorem of Davis and Kahan~\cite{davis1970rotation} gives $\|\Pi_+(\widetilde M)-\Pi_+(M)\|\le\eta/(s_0-\eta)$, and an off-diagonal block has norm at most that of the whole, so
\[
\|\widetilde Q-Q\|\le\frac{2\eta}{s_0-\eta}\le\tfrac83\,\kM\eta .
\]
\pstep{the sequence} Each factor $e^{\mathrm{i}\psi R}=\cos\psi\,I+\mathrm{i}\sin\psi\,R$ moves by at most $\|R_{\widetilde P}-R_P\|=2\|\widetilde P-P\|$ when $P$ is replaced by $\widetilde P$, and $\Pitop$ is exact. Errors of products of unitaries add, and projecting onto the ancilla block and averaging the two LCU branches do not increase them, so $\|\widetilde F-F\|\le2\lfloor d/2\rfloor\|\widetilde P-P\|\le\frac43\,d\,\kM\eta$.
\pstep{error budget} As in Step~5 of the proof of Theorem~\ref{thm:main}, the map-back adds $\|\widetilde Q-Q\|$ for odd $d$ and $2\|\widetilde Q-Q\|$ for even $d$. In total the output is within $\epsilon+\frac43d\kM\eta+\frac{16}3\kM\eta=\epsilon+\frac43(d+4)\kM\eta$ of $FQ$ or $Q^*FQ$, the transformation of the exact pair. The reflection degree is that of Lemma~\ref{lem:threshold} for a window half as wide, so the query count is unchanged up to a factor $2$.
\pstep{tightness} On the hard instance $M_\sigma$ of Proposition~\ref{prop:lower}, $\|M_{\eta\nu}-M_0\|=\eta$ and both pairs have condition number at most $\kM$. The first cosine is $c(\sigma)=\sigma/\sqrt{\sigma^2+\beta^2}$ with $\nu/\beta=\kM$, so $c(\eta\nu)\ge\kM\eta/\sqrt2$ when $\kM\eta\le1$. For odd $d$, $|T_d(c)|=|\sin(d\arcsin c)|\ge\frac2\pi d\,c$ while $d\arcsin c\le\frac\pi2$, which holds when $d\kM\eta\le1$. Hence the two values differ by at least $\frac{\sqrt2}\pi d\kM\eta$, and an output accurate to less than half of that for one pair is wrong for the other.
\end{proof}

\subsection{Proof of Theorem~\ref{thm:gsve}}\label{app:thm-gsve}
\begin{figure}[!htbp]
\centering
\includegraphics{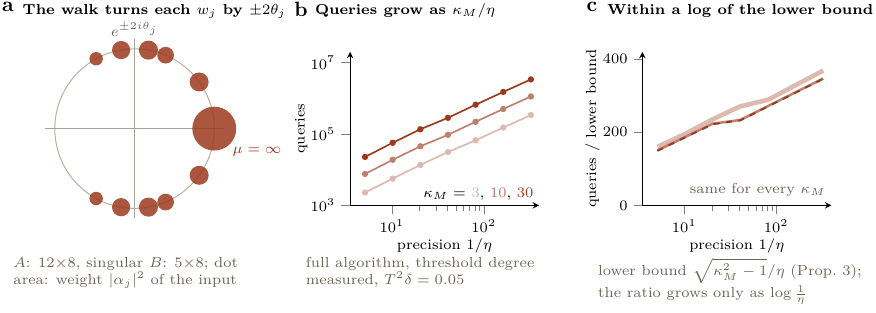}
\caption{Estimation (Theorem~\ref{thm:gsve}). (a) Phases read by phase estimation on a pair with singular $B$ ($\kM=3.13$; area $\propto$ input weight); the kernel of $B$ sits at $\theta=0$ with weight $0.54$. (b) The query count of the full algorithm grows linearly in $1/\eta$ for $\kM=3$, $10$, $30$. (c) Divided by the lower bound of Proposition~\ref{prop:gsvelower}, it is independent of $\kM$ and grows only as $\log\frac1\eta$.}
\label{fig:gsve}
\end{figure}

\begin{proof}[Proof of Theorem~\ref{thm:gsve}]
\emph{Strategy} (Fig.~\ref{fig:gsve})\emph{:} move the input into the invariant planes, where it is an equal mixture of the two walk eigenvectors, run $\ell=O(\log\frac1\gamma)$ coherent copies of constant-confidence phase estimation on the walk, and take the median. The copies share the input register, so in each eigenvector branch they are independent.
\pstep{move into the planes} Apply $\widetilde Q$, the sign-QSVT block encoding of $Q$ from \textsc{MapBack}, with accuracy $\gamma/4$ and $O(\kM\log\frac1\gamma)$ queries. Since $Qw_j=v_j$,
\[
Qx=\sum_j\alpha_j\,v_j .
\]
\pstep{spectral decomposition of the input} For $0<c_j<1$, the walk acts on $H_j$ as $\mathcal R_{2\theta_j}$ (Lemma~\ref{lem:jordan}), with eigenvectors $u_j^\pm=(e_j\mp\mathrm{i}e_j^\perp)/\sqrt2$ and eigenvalues $e^{\pm2\mathrm{i}\theta_j}$. As $v_j=c_je_j+s_je_j^\perp$ is real,
\[
|\langle u_j^+,v_j\rangle|^2=|\langle u_j^-,v_j\rangle|^2=\tfrac12 .
\]
For $c_j=1$ both reflections fix $v_j$, so $\mathcal Wv_j=v_j$ (phase $0$); for $c_j=0$, $v_j\in\range(M)\cap\ker\Pitop$, so $\Rtop v_j=-v_j$, $R_Pv_j=v_j$ and $\mathcal Wv_j=-v_j$ (phase $\pi$). Hence the eigenphase seen by phase estimation is $\varphi=\pm2\theta_J$, with $J$ drawn with probability $|\alpha_J|^2$.
\pstep{one copy} Phase estimation with $T$ controlled uses of the walk $\mathcal W=R_P\Rtop$ returns $\tilde\varphi$ with $|\tilde\varphi-\varphi|\le2\pi k/T$ (on the circle) except with probability $1/(2(k-1))$~\cite{brassard2002amplitude}. With $k=3$ and $T=2\lceil6\pi/\eta\rceil=O(1/\eta)$, the error is at most $\eta$ except with probability $1/4$. The map $\varphi\mapsto|\varphi|/2$ on $(-\pi,\pi]$ is $\frac12$-Lipschitz, so $\tilde\theta=|\tilde\varphi|/2$ satisfies $|\tilde\theta-\theta_J|\le\eta/2$, and both eigenvectors $u_J^\pm$ give the same $\theta_J$.
\pstep{coherent copies} Run $\ell=\lceil8\ln(8/\gamma)\rceil$ copies of this phase estimation, each with its own phase register but all controlled on the same input register, and output the median of the $\ell$ values $\tilde\theta$. Write the input after the first step as $\sum_u\beta_u|u\rangle$ over eigenvectors $u$ of $\mathcal W$. A controlled power of $\mathcal W$ acting on $|u\rangle$ only multiplies the control state by a phase, so the joint state is
\[
\sum_u\beta_u\,|u\rangle\otimes|\psi_{\varphi_u}\rangle^{\otimes\ell},
\]
where $|\psi_\varphi\rangle$ is the output of one phase estimation on eigenphase $\varphi$. Measuring therefore selects a branch $u$ with probability $|\beta_u|^2$, which gives $J$ with probability $|\alpha_J|^2$, and, given the branch, the $\ell$ estimates are independent, each within $\eta/2$ of $\theta_J$ except with probability $1/4$. The median fails only if at least half of them fail, which by Hoeffding's inequality has probability at most $e^{-2\ell(1/4)^2}=e^{-\ell/8}\le\gamma/8$.
\pstep{approximate reflections} Each controlled $\mathcal W$ uses $\Rtop$ (free) and one controlled reflection about $\range(M)$, obtained from Lemma~\ref{lem:cp} with $\phi=\pi/2$, since $e^{\mathrm{i}\frac\pi2(2P-I)}=\mathrm{i}R_P$; the phase $\mathrm{i}$ is removed by a phase gate on the control. By Lemmas~\ref{lem:cp} and~\ref{lem:leak}, $N=\ell T$ uses of the controlled reflection change the final state by at most $4N^2\delta$, which is at most $\gamma/4$ for $\delta=\gamma/(16N^2)$. Then $D=O(\kM\log\frac N\gamma)=O\big(\kM\log\frac{\log(1/\gamma)}{\eta\gamma}\big)$.
\pstep{count} The total is $2DN+O(\kM\log\frac1\gamma)=O\big(\frac{\kM}{\eta}\log\frac1\gamma\log\frac{\log(1/\gamma)}{\eta\gamma}\big)$ queries, and the failure probabilities $\gamma/4$, $\gamma/8$ and $\gamma/4$ add to less than $\gamma$. Each phase register has $O(\log\frac1\eta)$ qubits.
\end{proof}

\subsection{Proof of Proposition~\ref{prop:gsvelower}}\label{app:prop-gsvelower}
\begin{proof}[Proof of Proposition~\ref{prop:gsvelower}]
\emph{Strategy}\emph{:} the hard family of Proposition~\ref{prop:lower} moves the first angle by $3\eta$ while the oracle moves by $O(\eta/\kM)$.
\pstep{the instances} Take $A_\sigma=\mathrm{diag}(\sigma,1)/\nu$ and $B=\beta I_2/\nu$ with $\beta=(\kM^2-1)^{-1/2}$, $\nu=\sqrt{1+\beta^2}$, and input $x=e_1$, which is a generalized direction for every $\sigma$. Its angle satisfies $\cot\theta_1(\sigma)=\sigma/\beta$. Let $\sigma_0=0$ and $\sigma_1=\beta\tan3\eta$, so that
\[
\theta_1(\sigma_0)=\frac\pi2,\qquad \theta_1(\sigma_1)=\frac\pi2-3\eta .
\]
Both pairs have $\kappa(M_\sigma)\le\kM$, and an $\eta$-accurate estimator distinguishes them, because the two angles differ by $3\eta>2\eta$.
\pstep{the oracles are close} With $O_\vartheta=R(\cos\vartheta)\oplus R(1/\nu)$ and $\cos\vartheta=\sigma/\nu$, the oracle angles differ by $\Delta\vartheta=\arcsin(\sigma_1/\nu)$. Using $\arcsin u\le\pi u/2$ and $\tan u\le4u/\pi$ for $u\le\pi/4$,
\[
\|O_{\vartheta_1}-O_{\vartheta_0}\|\le\Delta\vartheta\le\frac\pi2\,\beta\tan3\eta\le6\beta\eta ,
\]
and the same holds for inverses and controlled versions.
\pstep{hybrid argument} Distinguishing with probability $2/3$ needs a constant change of the final state, and $T$ queries change it by at most $6\beta\eta T$~\cite{bennett1997strengths}. Hence $T=\Omega(1/(\beta\eta))=\Omega(\sqrt{\kM^2-1}/\eta)$.
\end{proof}

\subsection{Proof of Corollary~\ref{cor:gsve}}\label{app:cor-gsve}
\begin{proof}[Proof of Corollary~\ref{cor:gsve}]
\pstep{the angles stay away from the ends} $\theta_J\ge\arctan(1/\Lambda)\ge\pi/(4\Lambda)$ and $\frac\pi2-\theta_J\ge\pi/(4\Lambda')$, so $\min(\theta_J,\frac\pi2-\theta_J)\ge\pi/(4L)\ge2\eta$. Every $\xi$ within $\eta$ of $\theta_J$ therefore has $\min(\xi,\frac\pi2-\xi)\ge\pi/(8L)$.
\pstep{part (i)} Since $\frac{d}{d\theta}\log\cot\theta=-\frac{2}{\sin2\theta}$ and $\sin2\xi\ge\frac4\pi\min(\xi,\frac\pi2-\xi)\ge\frac1{2L}$,
\[
|\log\tilde\mu-\log\mu_J|\le4L\,|\tilde\theta-\theta_J|\le4L\eta=\epsilon_r/2 .
\]
\pstep{part (ii)} If $\mu_J=\infty$ then $\theta_J=0$ and $\tilde\theta\le\eta$. If $\mu_J\le\Lambda$ then $\theta_J\ge\pi/(4\Lambda)>2\eta$ and $\tilde\theta>\eta$.
\end{proof}

\subsection{Proof of Lemma~\ref{lem:factor}}\label{app:lem-factor}
\begin{proof}[Proof of Lemma~\ref{lem:factor}]
\emph{Strategy:} follow the state through the circuit and read off the block.
\pstep{prepare} After the Hadamard transform on $E$ and the copy $E\to E'$, the state is $d_E^{-1/2}\sum_e|a\rangle|e\rangle|e\rangle$.
\pstep{project} Since $\langle00|U_\rho^\dagger|ae\rangle=\overline{\psi_{ae}}$, projecting the first two registers onto $|00\rangle$ leaves
\[
d_E^{-1/2}\sum_e\overline{\psi_{ae}}\,|e\rangle ,
\]
so the block is $d_E^{-1/2}\psi^\dagger$.
\pstep{check the factor} $(F_\rho^*F_\rho)_{aa'}=\sum_e\psi_{ae}\overline{\psi_{a'e}}=\rho_{aa'}$, because $\rho$ is the partial trace of the purification.
\end{proof}

\subsection{Proof of Lemma~\ref{lem:reduce}}\label{app:lem-reduce}
\begin{proof}[Proof of Lemma~\ref{lem:reduce}]
\emph{Strategy:} write both states in one congruence with diagonal middle factors, then use that perspectives respect congruence.
\pstep{a common congruence} Work on $\mathcal S=\mathrm{supp}(\rho+\sigma)$, which contains the supports of both states. Let $R=(\rho+\sigma)^{1/2}$ restricted to $\mathcal S$, which is invertible there, and $X=RW$, which is invertible on $\mathcal S$. Since $M^*M=F_\rho^*F_\rho+F_\sigma^*F_\sigma=R^2$, the polar factor of $M=[F_\rho;F_\sigma]$ is $MR^{+}$, and Eq.~\eqref{eq:cs} gives $F_\rho=UCW^*R$ and $F_\sigma=VSW^*R$. Hence
\[
\rho=XC^2X^*,\qquad \sigma=XS^2X^* .
\]
\pstep{parts (i) and (ii)} With $y=X^*x$, the equation $\rho x=\lambda\sigma x$ becomes $C^2y=\lambda S^2y$, so the generalized eigenvalues of $(\rho,\sigma)$ are the $\mu_i^2=c_i^2/s_i^2$. $D_{\max}$ is the logarithm of the largest and the Hilbert metric the logarithm of the ratio of the extreme ones. $\mu_i=\infty$ ($s_i=0$) occurs exactly for a direction of $\rho$ outside $\mathrm{supp}\,\sigma$.
\pstep{part (iii)} Operator perspectives are covariant under congruence, $P_g(XaX^*,XbX^*)=XP_g(a,b)X^*$ for invertible $X$~\cite{hiai2017fdiv}. For the commuting diagonal pair, $P_g(S^2,C^2)=S^2g(C^2S^{-2})=h(C)$. Hence
\[
\widehat D_g(\rho\|\sigma)=\mathrm{Tr}\,P_g(\sigma,\rho)=\mathrm{Tr}\big[X\,h(C)\,X^*\big]=\mathrm{Tr}\big[R^2\,Wh(C)W^*\big],
\]
which is Eq.~\eqref{eq:reduce}.
\pstep{singular $\sigma$} Apply the identity on $\mathcal S$ to $\sigma_\varepsilon=\sigma+\varepsilon\Pi_{\mathcal S}$. Then $R_\varepsilon^{-1}\rho R_\varepsilon^{-1}\to R^{-1}\rho R^{-1}=WC^2W^*$ in operator norm on $\mathcal S$, so the cosines and $W$ converge (the latter on each eigenspace of $C$), and the right side, a continuous function of $WC^2W^*$ and $\rho+\sigma$ because $h$ is continuous on $[0,1]$, converges to the stated value (Fig.~\ref{fig:states}c).
\end{proof}

\subsection{Proof of Lemma~\ref{lem:degree}}\label{app:lem-degree}
\begin{figure}[!htbp]
\centering
\includegraphics{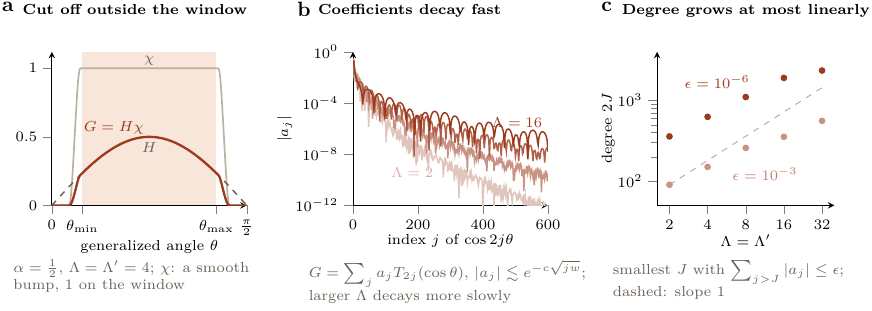}
\caption{Proof of Lemma~\ref{lem:degree} ($\alpha=\frac12$). (a) The target (dashed) times a smooth bump equal to $1$ on the window of possible angles. (b) Its cosine coefficients decay like $e^{-c\sqrt{jw}}$. (c) The degree needed for tail $\epsilon$ grows at most linearly in $\Lambda$ ($\epsilon=10^{-3}$, $10^{-6}$).}
\label{fig:cutoff}
\end{figure}

\begin{proof}[Proof of Lemma~\ref{lem:degree}]
\emph{Strategy:} multiply $H$ by a smooth bump that removes its singular ends, then truncate the cosine series (Fig.~\ref{fig:cutoff}).
\pstep{a Gevrey bump} Let $\varphi(x)=e^{-1/x}$ for $x>0$ and $\varphi=0$ otherwise, and $\Sigma(x)=\varphi(x)/(\varphi(x)+\varphi(1-x))$, a smooth step from $0$ to $1$ on $[0,1]$. There is an absolute $C_0$ with $|\Sigma^{(m)}(x)|\le C_0^{m+1}(m!)^2$. Put
\[
\chi(\theta)=\Sigma\Big(\frac{\theta-\theta_{\min}/2}{\theta_{\min}/2}\Big)\,\Sigma\Big(\frac{(\theta_{\max}+\pi/2)/2-\theta}{(\pi/2-\theta_{\max})/2}\Big),
\]
which is $1$ on $[\theta_{\min},\theta_{\max}]$, $0$ outside $I$, and satisfies $|\chi^{(m)}|\le C_1^{m+1}(m!)^2(2/w)^m$.
\pstep{derivative bounds for $G=H\chi$} By Cauchy's estimate, $|H^{(m)}|\le K_0\,m!\,(4/w)^m$ on $I$. By Leibniz's rule, for an absolute $C$,
\[
|G^{(m)}|\le K_0\,C^{m+1}(m!)^2w^{-m}.
\]
\pstep{cosine series} $G$ vanishes near $0$ and $\pi/2$; extended evenly about both points it is smooth, even and $\pi$-periodic, so $G(\theta)=\sum_{j\ge0}a_j\cos2j\theta$. Integrating by parts $m$ times and choosing $m=\lfloor\sqrt{2jw/(Ce^2)}\rfloor$,
\[
|a_j|\le2K_0C\Big(\frac{Cm^2}{2jw}\Big)^m\le c_1K_0\,e^{-c_2\sqrt{jw}} .
\]
\pstep{truncate} Comparing with an integral,
\[
\sum_{j>J}|a_j|\le\frac{2c_1K_0}{c_2^2w}\big(1+c_2\sqrt{Jw}\big)e^{-c_2\sqrt{Jw}}\le\epsilon\quad\text{once}\quad J=O\big(w^{-1}\log^2(K_0/(w\epsilon))\big).
\]
\pstep{the polynomial} Since $\cos2j\theta=T_{2j}(\cos\theta)$, $p(c)=\sum_{j\le J}a_jT_{2j}(c)$ is even of degree $2J$, within $\epsilon$ of $G(\arccos c)$ for all $c$, and $|p|\le K_0+\epsilon$.
\end{proof}

\subsection{Proof of Theorem~\ref{thm:states}}\label{app:thm-states}
\begin{figure}[!htbp]
\centering
\includegraphics{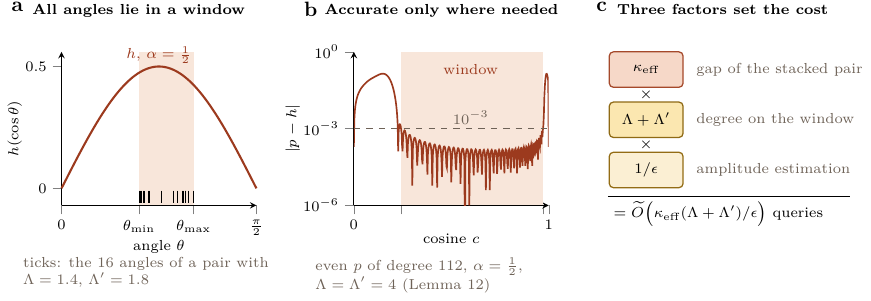}
\caption{Proof map of Theorem~\ref{thm:states}. (a) The generalized angles lie in a window at least $\frac{\pi}{4\Lambda}$ and $\frac{\pi}{4\Lambda'}$ from the ends (ticks: a random $16\times16$ pair). (b) The degree-112 polynomial of Lemma~\ref{lem:degree} is within $10^{-3}$ of $h$ on the window. (c) Cost = gap factor $\times$ degree $\times$ amplitude-estimation factor.}
\label{fig:pm-states}
\end{figure}

\begin{proof}[Proof of Theorem~\ref{thm:states}]
\emph{Strategy} (Fig.~\ref{fig:pm-states})\emph{:} bound the window of angles, approximate $h$ on it, run the even QPSVT on the stacked factors, and estimate a trace.
\pstep{the window} The finite, nonzero $\mu_i$ give $\theta_i=\mathrm{arccot}\,\mu_i\in[\theta_{\min},\theta_{\max}]$ with
\[
\theta_{\min}=\arctan(1/\Lambda)\ge\frac{\pi}{4\Lambda},\qquad \frac\pi2-\theta_{\max}=\arctan(1/\Lambda')\ge\frac{\pi}{4\Lambda'},\qquad w\ge\frac{\pi}{4\max(\Lambda,\Lambda')} .
\]
\pstep{the polynomial} For $g(t)=t^\alpha$, $H(\theta)=\cos^{2\alpha}\theta\,\sin^{2-2\alpha}\theta$ is analytic away from $\theta\in(\pi/2)\mathbb{Z}$ and bounded on the $w/4$-neighbourhood of $I$; it vanishes at $\theta=0$ and $\pi/2$, the values that the maximal divergence assigns to $c=1$ and $c=0$. Lemma~\ref{lem:degree} gives an even $p$ of degree $O((\Lambda+\Lambda')\log^2((\Lambda+\Lambda')/\epsilon))$ within $\epsilon/4$ of $h$ at every cosine; $p/(1+\epsilon)$ is bounded by $1$.
\pstep{the matrix pair} Lemma~\ref{lem:factor} and stacking give a block encoding of $[F_\rho;F_\sigma]$ with normalization $\sqrt{2d_E}$. Its nonzero singular values, relative to this normalization, satisfy
\[
\sqrt{\lambda_i^+(\rho+\sigma)/(2d_E)}\ \ge\ 1/\kappa_{\rm eff}
\]
by Eq.~\eqref{eq:keff}.
\pstep{transform and estimate} The even QPSVT of Theorem~\ref{thm:main} block-encodes $E=Wp(C)W^*$ with $\Ot(\kappa_{\rm eff}\deg p)$ queries, and amplitude estimation~\cite{brassard2002amplitude} of $\mathrm{Tr}[\rho E]+\mathrm{Tr}[\sigma E]$ on the purifications uses it $O(1/\epsilon)$ times. By Lemma~\ref{lem:reduce}(iii) the result is $Q_\alpha(\rho\|\sigma)$ up to error $\epsilon$.
\end{proof}

\subsection{Proof of Proposition~\ref{prop:dmaxub}}\label{app:prop-dmaxub}
\begin{proof}[Proof of Proposition~\ref{prop:dmaxub}]
\emph{Strategy}\emph{:} move the threshold to $\mu=1$, apply a step there, and decide by amplitude estimation.
\pstep{rescale} The pair $(F_\rho,\tau F_\sigma)$ has generalized singular values $\mu_i/\tau$, because $\rho x=\mu^2\sigma x$ if and only if $\rho x=(\mu/\tau)^2(\tau^2\sigma)x$; this multiplies $\kappa_{\rm eff}$ by at most $\max(\tau,1/\tau)$. The threshold moves to $\mu=1$, that is, to $c=1/\sqrt2$.
\pstep{step polynomial} A smoothed even step of width $\delta$ in the angle at $c=1/\sqrt2$ has degree $O(\delta^{-1}\log(1/\epsilon))$~\cite{gilyen2019qsvt}. The even QPSVT of Theorem~\ref{thm:main} with it block-encodes $E=Wp(C)W^*$ with $\Ot(\kappa_{\rm eff}\max(\tau,1/\tau)/\delta)$ queries.
\pstep{separate the cases}
\[
\mathrm{Tr}[(\rho+\sigma)E]\ \ge\ w\quad\text{if }\mu_{\max}\ge\tau e^{\delta},\qquad \mathrm{Tr}[(\rho+\sigma)E]\ \le\ \epsilon\quad\text{if }\mu_{\max}\le\tau e^{-\delta},
\]
and amplitude estimation~\cite{brassard2002amplitude} separates the two cases with $O(w^{-1/2})$ uses of $E$.
\end{proof}

\subsection{Proof of Lemma~\ref{lem:sqrtfactor}}\label{app:lem-sqrtfactor}
\begin{proof}[Proof of Lemma~\ref{lem:sqrtfactor}]
\emph{Strategy:} approximate a smooth odd version of $\sqrt x$, then use functional calculus on $\rho$.
\pstep{a normalization-one encoding of $\rho$} One query each to $U_\rho$ and $U_\rho^\dagger$, a copy of the system register and a swap give a block encoding of $\rho$ itself with normalization $1$~\cite{gilyen2019qsvt}; the purifying register is only an ancilla, and its dimension does not enter the normalization.
\pstep{the polynomial} Let $\Sigma$ be the Gevrey step of Lemma~\ref{lem:degree} and
\[
t(x)=\operatorname{sign}(x)\,\tfrac12\sqrt{|x|}\;\Sigma\Big(\frac{|x|-\lambda_*/2}{\lambda_*/2}\Big),
\]
which is odd, smooth, equal to $\frac12\sqrt x$ on $[\lambda_*,1]$ and $0$ near $0$. As in the proof of Lemma~\ref{lem:degree}, its derivatives satisfy Gevrey-2 bounds on the scale $\lambda_*$, so its Chebyshev coefficients decay like $e^{-c\sqrt{j\lambda_*}}$, and truncation gives an odd $p$ of degree $O(\lambda_*^{-1}\log^2\frac1{\lambda_*\delta})$ with $|p-t|\le\frac\delta2\sqrt{\lambda_*}\le\frac\delta2\sqrt x$ on $[\lambda_*,1]$. This is the relative bound, and $|p|\le\frac12+\frac\delta2\le1$.
\pstep{the factor} $p$ is odd, so $p(0)=0$ and $\ker p(\rho)=\ker\rho$. On each eigenvector of $\rho$ with eigenvalue $x\ge\lambda_*$, $\rho'=4p(\rho)^2$ has eigenvalue $4p(x)^2\in[(1-\delta)^2x,(1+\delta)^2x]$. Since $\rho'$ and $\rho$ commute, this is the operator inequality.
\end{proof}

\subsection{Proof of Lemma~\ref{lem:stab}}\label{app:lem-stab}
\begin{proof}[Proof of Lemma~\ref{lem:stab}]
\pstep{monotonicity and homogeneity} $Q_\alpha(\rho\|\sigma)=\mathrm{Tr}[\sigma\#_\alpha\rho]$ with the weighted geometric mean $\#_\alpha$, which is monotone in each argument and satisfies $(b\sigma)\#_\alpha(a\rho)=a^\alpha b^{1-\alpha}\,\sigma\#_\alpha\rho$~\cite{hiai2017fdiv}. Both properties pass to singular $\sigma$ by continuity.
\pstep{sandwich} Hence
\[
(1-\delta)^2Q_\alpha(\rho\|\sigma)\le Q_\alpha(\rho'\|\sigma')\le(1+\delta)^2Q_\alpha(\rho\|\sigma),
\]
and $(1+\delta)^2-1\le3\delta$ for $\delta\le\frac12$.
\pstep{$D_{\max}$ and the Hilbert metric} $\rho'\le\lambda\sigma'$ holds if $(1+\delta)^2\rho\le\lambda(1-\delta)^2\sigma$, so the largest generalized eigenvalue changes by a factor in $[(\frac{1-\delta}{1+\delta})^2,(\frac{1+\delta}{1-\delta})^2]$, and $2\log\frac{1+\delta}{1-\delta}\le5\delta$. The Hilbert metric is a difference of two such logarithms.
\end{proof}

\subsection{Proof of Theorem~\ref{thm:dimfree}}\label{app:thm-dimfree}
\begin{figure}[!htbp]
\centering
\includegraphics{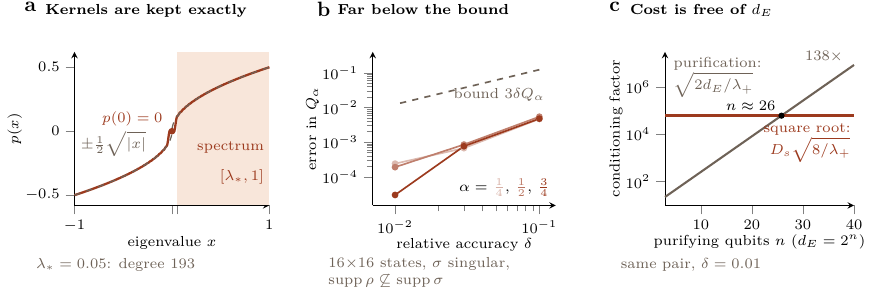}
\caption{Removing the purification dimension (Theorem~\ref{thm:dimfree}). (a) The odd polynomial of Lemma~\ref{lem:sqrtfactor} keeps kernels exactly and approximates $\frac12\sqrt x$ on $[\lambda_*,1]$. (b) With singular $\sigma$ and different supports, the error of $Q_\alpha$ is $23$ to $400$ times below the bound of Lemma~\ref{lem:stab}. (c) The purification route grows as $2^{n/2}$ in the number of purifying qubits; the square-root route does not, and is $138$ times cheaper at $n=40$.}
\label{fig:dimfree}
\end{figure}

\begin{proof}[Proof of Theorem~\ref{thm:dimfree}]
\emph{Strategy} (Fig.~\ref{fig:dimfree})\emph{:} run Algorithm~\ref{alg:states} on the square-root factors instead of the purification factors, and pay for the change of pair with Lemma~\ref{lem:stab}.
\pstep{the pair} Scaling both factors by the same constant leaves the generalized singular values unchanged, so the factor $\frac12$ in $p$ is harmless. By Lemma~\ref{lem:sqrtfactor} with $\delta=\epsilon/18$, $M=[p(\rho);p(\sigma)]/\sqrt2$ is block-encoded with $D_s=O(\lambda_*^{-1}\log^2\frac1{\lambda_*\epsilon})$ queries, and $M^*M=(\rho'+\sigma')/8$. Since $\rho'+\sigma'\ge(1-\delta)^2(\rho+\sigma)$ with the same support, the nonzero singular values of $M$ are at least $(1-\delta)\sqrt{\lambda_+/8}$, so $\kappa_M=O(\lambda_+^{-1/2})$.
\pstep{the transformation} Algorithm~\ref{alg:qpsvt} with the cut-off polynomial of Lemma~\ref{lem:degree} for $(\rho',\sigma')$, whose parameters are within a factor $\frac{1+\delta}{1-\delta}$ of $\Lambda,\Lambda'$, block-encodes $E\approx Wp_h(C)W^*$ with $\Ot(\kappa_M(\Lambda+\Lambda'))$ uses of $M$, that is, $\Ot\big((\Lambda+\Lambda')/(\lambda_*\sqrt{\lambda_+})\big)$ queries. By Lemma~\ref{lem:reduce}, $\mathrm{Tr}[(\rho'+\sigma')E]=Q_\alpha(\rho'\|\sigma')$ up to $\epsilon/4$.
\pstep{estimate against the true states} We can prepare $\rho$ and $\sigma$, not $\rho'$ and $\sigma'$. Since $\|E\|\le1$ and $\|\rho'-\rho\|_1\le((1+\delta)^2-1)\,\mathrm{Tr}\rho\le3\delta$,
\[
\big|\mathrm{Tr}[(\rho+\sigma)E]-\mathrm{Tr}[(\rho'+\sigma')E]\big|\le6\delta .
\]
Amplitude estimation of $\mathrm{Tr}[(\rho+\sigma)E]$ to $\epsilon/4$ uses $E$ $O(1/\epsilon)$ times.
\pstep{error budget} With Lemma~\ref{lem:stab}, the total error is at most $\frac\epsilon4+\frac\epsilon4+6\delta+3\delta\le\epsilon$ for $\delta=\epsilon/18$. For $D_{\max}$ and the Hilbert metric, use the variants of Algorithm~\ref{alg:states} and the second part of Lemma~\ref{lem:stab}.
\end{proof}

\subsection{Proof of Theorem~\ref{thm:tight}}\label{app:thm-tight}
\begin{proof}[Proof of (i)]
\emph{Strategy:} a one-parameter family of qubit pairs whose quantity changes fast while the oracles move slowly (Fig.~\ref{fig:limits}a).
\pstep{the family} Let $\zeta=4/\kappa^2\le1/4$, $\rho=|0\rangle\langle0|$, $\psi_t=\cos t|0\rangle+\sin t|1\rangle$, $\psi_t^\perp=-\sin t|0\rangle+\cos t|1\rangle$ and
\[
\sigma_t=(1-\zeta)|\psi_t\rangle\langle\psi_t|+\zeta|\psi_t^\perp\rangle\langle\psi_t^\perp| .
\]
A purification is $U_t=(R_t\otimes I)V$, where $V$ prepares $\sqrt{1-\zeta}|00\rangle+\sqrt\zeta|11\rangle$ and $R_t|0\rangle=\psi_t$, so $\|U_t-U_{t'}\|\le|t-t'|$, likewise for inverses and controlled versions; $\rho$ has a fixed purification.
\pstep{the quantity in closed form} $X=\sigma_t^{-1/2}\rho\,\sigma_t^{-1/2}$ has rank one with eigenvalue $q=\langle0|\sigma_t^{-1}|0\rangle$, so $X^\alpha=q^{\alpha-1}X$ and, with $s=\sin^2t$,
\[
Q_\alpha(\rho\|\sigma_t)=q^{\alpha-1},\qquad q(s)=\frac{1-s}{1-\zeta}+\frac{s}{\zeta}.
\]
\pstep{sensitivity} For $s\in[\zeta,2\zeta]$, $1\le q\le10/3$ and $dq/ds\ge2/(3\zeta)$, so
\[
\Big|\frac{dQ_\alpha}{ds}\Big|=(1-\alpha)q^{\alpha-2}\frac{dq}{ds}\ge\frac{0.06(1-\alpha)}{\zeta}.
\]
With $s_0=\zeta$ and $s_1=\zeta+34\epsilon\zeta/(1-\alpha)\le2\zeta$, $|Q_\alpha(s_1)-Q_\alpha(s_0)|\ge2.04\,\epsilon$, so an $\epsilon$-accurate estimator distinguishes $t_0=\arcsin\sqrt{s_0}$ from $t_1=\arcsin\sqrt{s_1}$.
\pstep{distance between the oracles} On $[\zeta,2\zeta]$, $dt/ds\le1/\sqrt{2\zeta}$, so
\[
t_1-t_0<\frac{24.1\,\epsilon\sqrt\zeta}{1-\alpha}=\frac{48.2\,\epsilon}{(1-\alpha)\kappa}.
\]
By the hybrid argument~\cite{bennett1997strengths}, $T$ queries move the final state by at most $T(t_1-t_0)$, and success probability $2/3$ needs a constant distance, so $T\ge c(1-\alpha)\kappa/\epsilon$.
\pstep{parameters} $\lambda^+_{\min}(\rho+\sigma_t)\ge\lambda_{\min}(\sigma_t)=\zeta$, so $\kappa_{\rm eff}\le2/\sqrt\zeta=\kappa$. The generalized eigenvalues of $(\rho,\sigma_t)$ are $q$ and $0$, so $\Lambda=\sqrt q<2$ and $\Lambda'=1$.
\end{proof}
\begin{proof}[Proof of (ii)]
\emph{Strategy:} as in (i), with $\sigma$ fixed and $\rho$ varied.
\pstep{the family} Let $\sigma=\mathrm{diag}(1-s,s)$ and $\rho_t=\mathrm{diag}(1-t,t)$ with $t+s=4/\kappa^2$ and $t/s=\Lambda^2$. Then $\kappa_{\rm eff}=\sqrt{4/(t+s)}=\kappa$ with $d_E=2$, and $\mu_{\max}^2=t/s=\Lambda^2$. A purification is $U_t=\mathrm{CNOT}\,(R_y(2\vartheta_t)\otimes I)$ with $\sin\vartheta_t=\sqrt t$.
\pstep{the quantity moves} For $t'=te^{3\delta}$,
\[
D_{\max}(\rho_{t'}\|\sigma)-D_{\max}(\rho_t\|\sigma)=3\delta ,
\]
so a $\delta$-accurate estimator distinguishes the two oracles.
\pstep{the oracles barely move} By the mean-value theorem, $\vartheta_{t'}-\vartheta_t=(t'-t)/(2\sqrt{\xi(1-\xi)})$ for some $\xi\in[t,t']$, and $(e^{3\delta}-1)/(2\sqrt{1-t'})\le3\delta$ for $\delta<1/4$ and $t'\le1/4$, so $\vartheta_{t'}-\vartheta_t\le3\delta\sqrt t$. Hence the oracles, their inverses and controlled versions differ by at most $3\delta\sqrt t$ in norm. By the hybrid argument~\cite{bennett1997strengths},
\[
T\ \ge\ \frac{c'}{\delta\sqrt t}\ \ge\ \frac{c'}{\delta\sqrt{t+s}}=\frac{c'\kappa}{2\delta}.
\]
\end{proof}
\begin{proof}[Proof of (iii)]
\emph{Strategy:} a direction with a large generalized singular value carries a contribution to $Q_\alpha$ that moves $\Lambda^{2\alpha-1}$ times faster than the oracle.
\pstep{the family} Let $\rho=\mathrm{diag}(\frac12,\frac12)$ and $\sigma_b=\mathrm{diag}(1-b,b)$ with $b_0=1/(2\Lambda^2)$ and $b\in[b_0,2b_0]$. The states commute, so
\[
Q_\alpha(\rho\|\sigma_b)=\big(\tfrac12\big)^\alpha(1-b)^{1-\alpha}+\big(\tfrac12\big)^\alpha b^{1-\alpha},\qquad \mu_1^2=\frac{1/2}{b}\le\Lambda^2,\qquad \frac1{\mu_0^2}=\frac{1-b}{1/2}\le2 .
\]
With $d_E=2$ and $\lambda_{\min}(\rho+\sigma_b)\ge\frac12$, $\kappa_{\rm eff}\le2\sqrt2$. A purification is $U_b=\mathrm{CNOT}\,(R_y(2\vartheta_b)\otimes I)$ with $\sin\vartheta_b=\sqrt b$.
\pstep{the quantity moves fast} On $[b_0,2b_0]$, $(\frac12/b)^\alpha\ge\Lambda^{2\alpha}/2$ and $(\frac12)^\alpha(1-b)^{-\alpha}\le1$, so
\[
\frac{dQ_\alpha}{db}=(1-\alpha)\Big[\Big(\frac{1/2}{b}\Big)^{\alpha}-\Big(\frac{1/2}{1-b}\Big)^{\alpha}\Big]\ge\frac{(1-\alpha)\Lambda^{2\alpha}}4 .
\]
For $b_1=b_0(1+t)$ with $t=24\epsilon/((1-\alpha)\Lambda^{2\alpha-2})\le1$, $Q_\alpha$ changes by at least $(1-\alpha)\Lambda^{2\alpha}b_0t/4=3\epsilon$, so an $\epsilon$-accurate estimator distinguishes $b_0$ from $b_1$.
\pstep{the oracle moves slowly} $d\vartheta/db=1/(2\sqrt{b(1-b)})\le1/(\sqrt2\sqrt b)$, so
\[
\vartheta_{b_1}-\vartheta_{b_0}\le\frac{b_0t}{\sqrt2\sqrt{b_0}}=\frac{t}{2\Lambda}=\frac{12\,\epsilon}{(1-\alpha)\Lambda^{2\alpha-1}} .
\]
\pstep{conclude} By the hybrid argument~\cite{bennett1997strengths}, $T\ge c/(\vartheta_{b_1}-\vartheta_{b_0})=\Omega\big((1-\alpha)\Lambda^{2\alpha-1}/\epsilon\big)$.
\end{proof}

\subsection{Proof of Lemma~\ref{lem:copylower}}\label{app:lem-copylower}
\begin{proof}[Proof of Lemma~\ref{lem:copylower}]
\emph{Strategy:} Uhlmann's theorem, multiplicativity of fidelity and the Helstrom bound.
\pstep{fidelity} By Uhlmann's theorem the root fidelity satisfies $F(\tau_0,\tau_1)\ge|\langle a|b\rangle|\ge\cos\Delta$, and $F(\tau_0^{\otimes n},\tau_1^{\otimes n})=F(\tau_0,\tau_1)^n$.
\pstep{Helstrom} The best success probability is $\frac12+\frac12T(\tau_0^{\otimes n},\tau_1^{\otimes n})\le\frac12+\frac12\sqrt{1-F^{2n}}$. Success $2/3$ therefore needs $F^{2n}\le8/9$.
\pstep{count} $F^{2n}\ge\cos^{2n}\Delta\ge(1-\Delta^2/2)^{2n}\ge1-n\Delta^2$ by Bernoulli's inequality, so $1-n\Delta^2\le8/9$, that is $n\ge1/(9\Delta^2)$.
\end{proof}

\subsection{Proof of Theorem~\ref{thm:copies}}\label{app:thm-copies}
\begin{figure}[!htbp]
\centering
\includegraphics{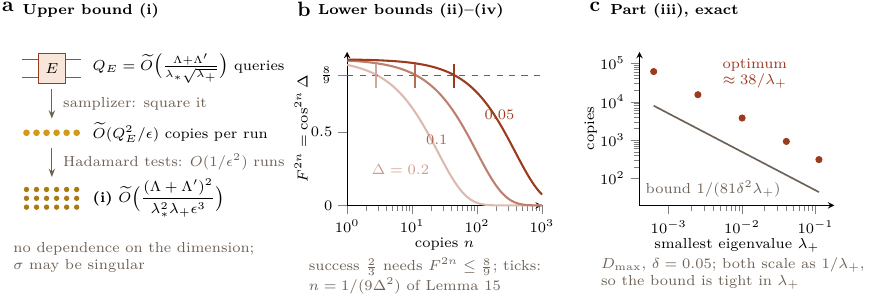}
\caption{Proof map of Theorem~\ref{thm:copies}. (a) Part~(i): samplizing the estimator of Theorem~\ref{thm:dimfree} costs $\widetilde O(Q_E^2/\epsilon)$ copies per run, over $O(1/\epsilon^2)$ runs. (b) Parts (ii)--(iv): $n$ copies keep root fidelity at least $\cos^n\Delta$, so success needs $n\ge1/(9\Delta^2)$ (Lemma~\ref{lem:copylower}). (c) On the $D_{\max}$ instances, the exact optimal copy count and the bound both scale as $1/\lambda_+$.}
\label{fig:pm-copies}
\end{figure}

\begin{proof}[Proof of Theorem~\ref{thm:copies}]
\emph{Strategy} (Fig.~\ref{fig:pm-copies})\emph{:} samplize the purification-independent estimator for (i), and feed the hard families of Theorem~\ref{thm:tight} into Lemma~\ref{lem:copylower} for (ii)--(iv).
\pstep{a query circuit for $E$} Run the construction of Theorem~\ref{thm:dimfree} on block encodings of $\rho/2$ and $\sigma/2$, which is what the samplizer provides. Lemma~\ref{lem:sqrtfactor} is applied on $[\lambda_*/2,\frac12]$; both factors carry the same extra factor $2^{-1/2}$, which leaves the generalized singular values unchanged and changes $\kM$ by a constant. Running that construction with $\delta=\epsilon/72$ in Lemma~\ref{lem:sqrtfactor} and polynomial accuracy $\epsilon/16$ (only logarithmic factors change) gives a circuit that block-encodes $E$ with $\mathrm{Tr}[(\rho+\sigma)E]$ within $\epsilon/16+\epsilon/16+9\delta\le\epsilon/4$ of $Q_\alpha(\rho\|\sigma)$, using
\[
Q_E=\widetilde O\big((\Lambda+\Lambda')/(\lambda_*\sqrt{\lambda_+})\big)
\]
queries.
\pstep{samplize} Replace the queries to $\rho/2$ and then those to $\sigma/2$ by the samplizer with accuracy $\xi=\epsilon/32$ each~\cite{wang2024samplizer,liu2025geomean}. The resulting channel is $\epsilon/16$-close in diamond norm to the circuit for a valid pair of block encodings, and it uses $\widetilde O(Q_E^2/\epsilon)$ copies.
\pstep{read the trace} A Hadamard test on the controlled channel, with a fresh copy of $\rho$ as input, outputs a bit whose mean is within $\epsilon/16$ of $\frac12(1+\mathrm{Re}\,\mathrm{Tr}[\rho E])$; likewise for $\sigma$. This biases the estimate of $\mathrm{Tr}[(\rho+\sigma)E]$ by at most $\epsilon/4$, and averaging $O(1/\epsilon^2)$ runs of each brings the statistical error below $\epsilon/4$ with probability $2/3$; the three errors add to less than $\epsilon$, so the total is $O(\epsilon^{-2})\cdot\widetilde O(Q_E^2/\epsilon)$ copies, which is the bound in (i).
\pstep{part (ii)} Use the family of Theorem~\ref{thm:tight}(i). Its purifications $(R_t\otimes I)V|00\rangle$ for $t_0,t_1$ have overlap $\langle0|R_{t_1-t_0}|0\rangle=\cos(t_1-t_0)$, and $t_1-t_0<24.1\,\epsilon\sqrt\zeta/(1-\alpha)$. Lemma~\ref{lem:copylower} gives $n\ge(1-\alpha)^2/(9\cdot24.1^2\,\epsilon^2\zeta)$. The smallest nonzero eigenvalue of $\sigma_t$ is $\zeta$ and that of $\rho$ is $1$, so $\lambda_*=\zeta$; since $\rho\ge0$, $\lambda_+\ge\lambda_{\min}(\sigma_t)=\zeta$; and $\det(\rho+\sigma_t)=\det\sigma_t+\langle1|\sigma_t|1\rangle\le4\zeta$ with largest eigenvalue at least $1$, so $\lambda_+\le4\zeta$. Hence $n\ge(1-\alpha)^2/(5300\,\lambda_+\epsilon^2)$.
\pstep{part (iii)} Use the family of Theorem~\ref{thm:tight}(ii) with $t+s=\lambda$, which is the smallest eigenvalue of the diagonal matrix $\rho_t+\sigma$; for the second hypothesis $t'+s\le e^{3\delta}\lambda<2.2\lambda$ and $\mu_{\max}=\Lambda e^{3\delta/2}<1.5\Lambda$. The purifications $\cos\vartheta|00\rangle+\sin\vartheta|11\rangle$ have overlap $\cos(\vartheta_{t'}-\vartheta_t)$ with $\vartheta_{t'}-\vartheta_t\le3\delta\sqrt t\le3\delta\sqrt{\lambda}$, so $n\ge1/(81\,\delta^2\lambda)$.
\pstep{part (iv)} Use the family of Theorem~\ref{thm:tight}(iii), whose purifications are of the same form with $\vartheta_{b_1}-\vartheta_{b_0}\le12\epsilon/((1-\alpha)\Lambda^{2\alpha-1})$.
\end{proof}

\section{Discriminant analysis with a singular within-class scatter}\label{app:lda}

Fisher's linear discriminant analysis (LDA) projects labelled data onto directions with large between-class and small within-class scatter. Let $x_1,\dots,x_n\in\mathbb{R}^m$ lie in $k$ classes with sizes $n_j$, centroids $\bar x_j$ and overall centroid $\bar x$. With $H_b=[\sqrt{n_j}(\bar x_j-\bar x)]_j\in\mathbb{R}^{m\times k}$ and $H_w=[x_i-\bar x_{j(i)}]_i\in\mathbb{R}^{m\times n}$, the scatter matrices are $S_b=H_bH_b^*$ and $S_w=H_wH_w^*$, and $S_t=S_b+S_w$. Classical LDA needs $S_w^{-1}$, which does not exist when $n\le m$: in this undersampled regime $S_w$ is always singular. Howland and Park~\cite{howland2004lda} showed that the GSVD of the pair $(H_b^*,H_w^*)$ gives LDA without this assumption (LDA/GSVD). A variational algorithm treats discriminant analysis without complexity guarantees~\cite{liang2020vqdr}. The two quantum LDA algorithms with cost bounds invert $S_w$: Cong and Duan apply $S_w^{-1/2}$ by phase estimation with an eigenvalue cut-off $\kappa_{\rm eff}$, at a cost polynomial in $\kappa_{\rm eff}$ and $1/\epsilon^{3}$~\cite{cong2016lda}, and Yu \emph{et al.} make $S_w$ invertible by adding a small regularization vector to the data~\cite{yu2023lda}. A cut-off discards the null space of $S_w$, which contains the directions of infinite Fisher ratio.

With $A=H_b^*$ and $B=H_w^*$ we have $M^*M=S_t$, so the pair falls under QPSVT. As in Lemma~\ref{lem:cs}, let $w_1,\dots,w_r$ be the right CS vectors, $R=S_t^{1/2}$, and let $G$ be the LDA/GSVD matrix, whose columns are $R^+w_i$ for the $c_i>0$~\cite{howland2004lda}. There are $\mathrm{rank}(S_b)\le k-1$ such columns. We write $\Pi_+=\sum_{c_i>0}w_iw_i^*$ and $c_*=\min\{c_i:c_i>0\}$.

\begin{lemma}[LDA/GSVD as a pair transformation]\label{lem:lda}
\begin{enumerate}
\item[(i)] For all $x,y\in\mathbb{C}^m$, $\langle G^*x,G^*y\rangle=\langle\Pi_+R^+x,\Pi_+R^+y\rangle$. Hence distances in the LDA space, and nearest-centroid classification there, are determined by the operator $\Pi_+R^+$.
\item[(ii)] If $\mathrm{rank}\,S_t=\mathrm{rank}\,S_b+\mathrm{rank}\,S_w$, then $c_*=1$ and $\Pi_+R^+=R^+S_b\,S_t^{+}$. The rank condition holds whenever $n\le m+1$ and the data points are affinely independent.
\end{enumerate}
\end{lemma}
\begin{proof}
\emph{Strategy:} write $G$ through the CS vectors, then count the cosines that equal one.
\pstep{inner products} Let $W_+$ have columns $w_i$ with $c_i>0$. Then $G=R^+W_+$ and, since $R^+$ is Hermitian and $W_+^*W_+=I$,
\[
\langle G^*x,G^*y\rangle=\langle W_+^*R^+x,W_+^*R^+y\rangle=\langle R^+x,W_+W_+^*R^+y\rangle=\langle\Pi_+R^+x,\Pi_+R^+y\rangle .
\]
\pstep{count the cosines} By Lemma~\ref{lem:cs}, $A=Q_1R$ and $B=Q_2R$, and $R$ is invertible on the row space, so $\mathrm{rank}\,Q_1=\mathrm{rank}\,A$ and $\mathrm{rank}\,Q_2=\mathrm{rank}\,B$. The number of $c_i>0$ is $\mathrm{rank}\,Q_1=\mathrm{rank}\,S_b$, and the number of $s_i=0$, that is of $c_i=1$, is $r-\mathrm{rank}\,Q_2=\mathrm{rank}\,S_t-\mathrm{rank}\,S_w$. Under the rank condition the two numbers agree, so every positive cosine equals one.
\pstep{identify the projector} Then $C^2$ has entries $0$ and $1$, and $\Pi_+=WC^2W^*=Q_1^*Q_1=R^+A^*AR^+=R^+S_bR^+$. Multiplying by $R^+$ on the right gives $\Pi_+R^+=R^+S_b(R^+)^2=R^+S_bS_t^+$.
\pstep{rank condition} If the $x_i$ are affinely independent and $n\le m+1$, the vectors $x_i-\bar x$ span a space of dimension $n-1$, the $n-k$ within-class differences that remain after removing one point per class are independent, and the $k$ weighted centroid differences span a space of dimension $k-1$. Hence $\mathrm{rank}\,S_t=n-1=(k-1)+(n-k)$.
\end{proof}

Part~(ii) says that in the undersampled regime LDA/GSVD is null-space LDA: it keeps exactly the directions in which every class collapses to its centroid, and the cosine filter has degree two.

\begin{theorem}[Quantum LDA without inverting the within-class scatter]\label{thm:lda}
Suppose $M=[H_b^*;H_w^*]$ is block-encoded with $\|M\|\le1$, and let $\kM=1/\sigma_{\min}^+(M)$ and $c_*$ be as above. A block encoding of $\Pi_+R^+/\kM$ with accuracy $\epsilon$ can be built with
\[
O\Big(\frac{\kM}{c_*}\log\frac1\epsilon\,\log\frac{1}{c_*\epsilon}+\kM\log\frac{\kM}{\epsilon}\Big)
\]
queries, and with $O(\kM\log(\kM/\epsilon))$ queries when $c_*=1$. No assumption on $S_w$ is needed. Replacing $H_w^*$ by $[H_w^*;\sqrt{\beta}\,I]$ gives regularized LDA with $S_w+\beta I$ at the same cost, with $\kM^2=\kappa(S_t+\beta I)$.
\end{theorem}
\begin{proof}
\emph{Strategy}\emph{:} write $\Pi_+R^+$ as an even pair transformation times a singular-value inverse of $M$.
\pstep{factor the target} Let $M=U\Sigma V^*$ on its row space, so $Q=UV^*$ and $R^+=V\Sigma^{-1}V^*$. Then $Q^*\,(U\Sigma^{-1}V^*)=V\Sigma^{-1}V^*=R^+$, and $\Pi_+=Wf(C)W^*$ for any even $f$ with $f(0)=0$ and $f=1$ on $[c_*,1]$. Hence
\[
\frac{\Pi_+R^+}{\kM}=Wf(C)W^*\;Q^*\;\frac{U\Sigma^{-1}V^*}{\kM} .
\]
\pstep{the filter} An even polynomial that is within $\epsilon$ of $0$ at $c=0$ and of $1$ on $[c_*,1]$, bounded by one on $[-1,1]$, has degree $d=O(c_*^{-1}\log(1/\epsilon))$~\cite{gilyen2019qsvt}. Theorem~\ref{thm:main} block-encodes $Wf(C)W^*$ with $O(\kM d\log(d/\epsilon))$ queries. When $c_*=1$ the cosines are $0$ or $1$ and $f(c)=c^2$ is exact, so $d=2$.
\pstep{the inverse} Odd QSVT with the inversion polynomial of degree $O(\kM\log(\kM/\epsilon))$ block-encodes $U\,p(\Sigma)V^*$ with $|p(\sigma)-1/(\kM\sigma)|\le\epsilon$ on $[1/\kM,1]$~\cite{gilyen2019qsvt,childs2017linear}; since $p$ is odd, it vanishes on $\ker M$. The factor $Q^*$ costs $O(\kM\log(1/\epsilon))$ queries (Theorem~\ref{thm:main}, step~5).
\pstep{errors and the kernel} All three factors have norm at most one, so their errors add. On $\ker M$ the last factor vanishes, and $Wf(C)W^*$ vanishes outside the row space, so no spurious component appears.
\pstep{regularization} With $B=[H_w^*;\sqrt\beta I]$, $M^*M=S_b+S_w+\beta I$, and the same argument applies with $\kM^2=\kappa(S_t+\beta I)$.
\end{proof}

Applied to a state $|x\rangle$, the block encoding prepares $\Pi_+R^+x/\|\Pi_+R^+x\|$ with $O(\kM\|x\|/\|G^*x\|)$ rounds of amplitude amplification, and amplitude estimation of $\|\Pi_+R^+(x-\bar x_j)\|$ gives nearest-centroid classification in the LDA space. The cost involves $\kM=\kappa(S_t)^{1/2}$, which is finite for every data set, and never $\kappa(S_w)$, which is infinite here. The access models differ from those of Refs.~\cite{cong2016lda,yu2023lda}, so we do not claim a like-for-like speedup; and for low-rank data given classically, sampling-based algorithms dequantize LDA~\cite{chia2020sampling}. What is new is that LDA in the undersampled regime, which earlier quantum algorithms exclude, becomes a degree-two pair transformation with a cost set by $\kM$.

\paragraph{Classical data.} Theorem~\ref{thm:lda} counts queries to block encodings of $H_b^*$ and $H_w^*$. When the data are classical, these come from a quantum-accessible data structure~\cite{kerenidis2017recommendation} or from sparse access. The two matrices must share one normalization, because rescaling $A$ and $B$ by different factors rescales every generalized singular value by their ratio.

\begin{lemma}[Block encodings from classical data]\label{lem:data}
Let $A\in\mathbb{C}^{m\times n}$, $B\in\mathbb{C}^{p\times n}$ and $M=[A;B]$, and let $\kappa_F=\|M\|_F/\sigma^+_{\min}(M)$.
\begin{enumerate}
\item[(i)] If $A$ and $B$ are stored in quantum-accessible data structures, then with $\alpha=\max\{\|A\|_F,\|B\|_F\}$ an $\epsilon_0$-accurate block encoding of $A/\alpha$ or $B/\alpha$ takes time $O(\mathrm{poly}(\log(mpn)\log(1/\epsilon_0)))$.
\item[(ii)] If every row and column of $A$ and $B$ has at most $s$ nonzero entries, each of modulus at most $a$, then with sparse-access oracles and $\alpha=sa$ the same block encodings use $O(1)$ oracle queries.
\end{enumerate}
In both cases the pair $(A/\alpha,B/\alpha)$ has the generalized singular values of $(A,B)$, and Theorem~\ref{thm:main} applies with $\kM=\sqrt2\,\alpha/\sigma^+_{\min}(M)$. In case~(i) $\kM\le\sqrt2\,\kappa_F$, and $\sigma_{\max}(M)/\sigma^+_{\min}(M)\le\kappa_F\le\sqrt{\mathrm{rank}\,M}\;\sigma_{\max}(M)/\sigma^+_{\min}(M)$.
\end{lemma}
\begin{proof}
(i) Lemma~50 of Ref.~\cite{gilyen2019qsvt}, from Ref.~\cite{kerenidis2017recommendation}, gives $\epsilon_0$-accurate block encodings of $A/\|A\|_F$ and $B/\|B\|_F$ in this time. Tensoring each with a one-qubit rotation whose top-left entry is $\|A\|_F/\alpha$ or $\|B\|_F/\alpha$ gives $A/\alpha$ and $B/\alpha$. (ii) Lemma~48 of Ref.~\cite{gilyen2019qsvt} gives block encodings of $A/(sa)$ and $B/(sa)$ with $O(1)$ queries. A common factor cancels in $A^*Ax=\mu^2B^*Bx$, so the $\mu_i$ are unchanged. The nonzero singular values of $[A/\alpha;B/\alpha]/\sqrt2$ are at least $\sigma^+_{\min}(M)/(\sqrt2\,\alpha)$, which is the hypothesis of Theorem~\ref{thm:main}. Finally $\alpha\le\|M\|_F$ and $\|M\|\le\|M\|_F\le\sqrt{\mathrm{rank}\,M}\,\|M\|$.
\end{proof}

A run of Theorem~\ref{thm:main} makes $q=O(\kM d\log(d/\epsilon))$ queries. Errors of unitaries add, so $\epsilon_0=\epsilon/(2q)$ suffices, and the total time is $\Ot(\kappa_Fd)$ up to factors polylogarithmic in the dimensions. For LDA, $\|M\|_F^2=\mathrm{Tr}\,S_t$, so $\kappa_F^2=\mathrm{Tr}\,S_t/\lambda^+_{\min}(S_t)$.

\paragraph{Classical cost.} A dense GSVD of $(H_b^*,H_w^*)$ costs $O((k+n)m^2+m^3)$ operations~\cite{golub2013matrix}, and randomized algorithms reduce this for pairs of low numerical rank~\cite{wei2021rgsvd}. QPSVT pays polylogarithmic time in $m$ and $n$ per query (Lemma~\ref{lem:data}), but building the data structure takes time linear in the number of nonzero entries, and for low-rank data given classically, sampling-based algorithms dequantize LDA~\cite{chia2020sampling}. A speedup therefore needs data that are already in quantum-accessible memory or are produced by a quantum process.

\paragraph{Numerical test.} We drew 20 training sets of four images per digit from the digits data~\cite{alpaydin1998digits}, with pixel values scaled to $[0,1]$ ($n=40$ samples, $m=64$ features), so that $S_w$ has rank $30$ and is singular; the remaining $1757$ images are the test set. In every draw $\mathrm{rank}\,S_t=39=9+30$, and every positive cosine equals one, as Lemma~\ref{lem:lda}(ii) predicts. We implemented Theorem~\ref{thm:lda} at the level of polynomials: the cosine filter, and the odd inversion polynomial of $M$, each accurate to $10^{-6}$. Without regularization, $\kM$ has median $44$ (range $33$--$98$), the filter has degree $2$ and the inversion polynomial degree $2784\approx63\kM$; with $S_w+\beta I$ and $\beta=0.1$ and $1$, $\kM=18.5$ and $5.9$, the filters have degrees $119$ and $156$ ($c_*=0.89$ and $0.71$), and the inversion polynomials $58.7\kM$ and $57.3\kM$. In all 60 runs the polynomial route agrees with exact LDA/GSVD to relative error $2.5\times10^{-8}$ and gives identical nearest-centroid predictions. Test accuracies are $0.539\pm0.053$, $0.713\pm0.032$ and $0.797\pm0.028$. LDA/GSVD itself is not the most accurate classifier here: a truncated pseudo-inverse of $S_w$ gives $0.72$--$0.74$. The point of the experiment is algorithmic. Inverting $S_w$ costs $\kappa(S_w)$, which is infinite without regularization and $150$ and $16$ with it, whereas QPSVT costs $\kM$, and in these runs $\kM^2=\kappa(S_t+\beta I)$ stayed within a factor $2.3$ of $\kappa(S_w+\beta I)$, so the cost grows as its square root. With the data in quantum-accessible data structures, Lemma~\ref{lem:data} replaces $\kM$ by $\sqrt2\,\alpha/\sigma^+_{\min}(M)$; in 20 further draws of the same kind this was $2.3$--$3.2$ times $\kM$ (medians $105$, $45$ and $17$ for $\beta=0$, $0.1$ and $1$).

\section{Code, data and reproducibility}\label{app:repro}

\paragraph{The package.} The Python package \texttt{qpsvt}~\cite{qpsvt2026software} is the reference implementation of the algorithms in Section~\ref{sec:methods}. It is installed with \texttt{pip install qpsvt} and needs only NumPy and SciPy; optional extras add the Qiskit circuit backend (\texttt{qpsvt[qiskit]}), trainable phases in PyTorch (\texttt{qpsvt[torch]}) and plotting (\texttt{qpsvt[plot]}). Its central object is a matrix pair, \texttt{qpsvt.Pair(A, B)}, which caches the GSVD through the CS decomposition, rank-deficient pairs included, and exposes $c_i$, $s_i$, $\mu_i$ and $\kM$. A call \texttt{pair.transform(f)} returns $Uf(C)W^*$ for odd $f$ and $Wf(C)W^*$ for even $f$, with the QSP phases of $f$ solved and cached on first use. Interchangeable backends simulate the same transformation at different depths: the classical GSVD (\texttt{exact}); the two-projector sequence of Lemmas~\ref{lem:qsvt} and~\ref{lem:even}, simulated exactly inside $\mathrm{span}(\range(\Pitop)+\range(M))$, of dimension at most $m+n$ (\texttt{reduced}, the default); the same sequence on the full register (\texttt{projector}); the polar route (\texttt{polar}); a Qiskit circuit with projector oracles (\texttt{qiskit}); and every layer of Algorithm~\ref{alg:qpsvt} from a block encoding of $M$ (\texttt{full\_stack}). The module \texttt{qpsvt.divergences} computes $D_{\max}$, the Hilbert metric, the geometric R\'enyi divergences and maximal $f$-divergences through the pair, with singular $\sigma$ allowed, either exactly or through the polynomial route of Algorithm~\ref{alg:states}. The package also provides phase estimation on the walk operator (Theorem~\ref{thm:gsve}), the discriminant analysis of Theorem~\ref{thm:lda} as a scikit-learn style estimator, and trainable QSP phases. As a check, version 0.2.0 reproduces $\kM=3.41$ for the blur pair of Table~\ref{tab:checks}, the values $0.847$ and $0.941$ in the proof of Proposition~\ref{prop:bqp}, and agreement of the \texttt{reduced} and \texttt{exact} backends to $4\times10^{-15}$ for a degree-21 filter.

\paragraph{Research scripts.} The tables and figures were produced with the research version of the code, whose functions remain available in the package under their original names. The scripts, their outputs and the pre-registration documents are in the Zenodo archive~\cite{qpsvt2026zenodo}, together with the source of package version 0.2.0.

\paragraph{Separation check.} The script \texttt{check\_separation.py} computes $Q_{1/2}$, $D_{\max}$ and $\lambda_+$ with \texttt{qpsvt.divergences} for equal and independent Haar-random pure states with $d=4,16,64,256$. It returns $Q_{1/2}=1$ and $D_{\max}=0$ (to $2\times10^{-15}$) for equal states, and $Q_{1/2}=0$, $D_{\max}=\infty$ and $\lambda_+\in[0.79,0.96]$ for independent states, as Proposition~\ref{prop:sep}(i) states.

\paragraph{Environment.} Python 3.10 or later, with NumPy and SciPy; scikit-learn and matplotlib for the experiments; Qiskit only for the circuit backend and its tests.

\paragraph{Determinism.} Every random draw uses a fixed seed. Every check is an exact matrix computation or an exact simulation of an outcome distribution, so it does not depend on sampling noise. A clean rerun reproduces every result file to relative error $10^{-6}$. All checks run on one CPU core; the longest single script takes about 20 minutes.

\paragraph{Data.} The digits data~\cite{alpaydin1998digits} and the PMLB benchmarks~\cite{olson2017pmlb} are public; the PMLB sets are downloaded once by the benchmark script. All quantum data are generated in code: random states and pairs, Gibbs states of the transverse-field Ising model, and cluster-Ising ground states by exact diagonalization.

\paragraph{Pre-registration.} For the phase-recognition task of Table~\ref{tab:tasks}, the hypotheses, the sample sizes and the decision rule were written down before the run. The protocol and the verdict are in the archive. Both pre-registered hypotheses that favoured QPSVT failed, and the paper reports them as such.

\paragraph{Where each result comes from.} The README of the research archive~\cite{qpsvt2026zenodo} maps every table and figure to the script that produces it and to its output file. The main entries are: Table~\ref{tab:checks}, from the test suite and the theory-check scripts; Table~\ref{tab:lda20}, from the 20-dataset benchmark script; Table~\ref{tab:tasks}, from the quantum-data script (support and thermal anomalies) and the phase-recognition script; and the reflection degree of Fig.~\ref{fig:buys}(b), from the numerical-check script.

\end{document}